\documentclass[sigconf]{acmart}

\AtBeginDocument{}

\newcommand{\feature}[1]{\textbf{#1}}
\newcommand{\gesture}[1]{\textsc{#1}}
\newcommand{\voice}[1]{\textit{#1}}

\usepackage{xspace}
\newcommand{\mapflaneur}{Map\-Flâneur\xspace}

\usepackage[disable]{todonotes}

\usepackage{graphicx}
\usepackage{subcaption}

\usepackage{fixltx2e}

\usepackage{enumitem}
\usepackage{array, makecell}

\usepackage{fontawesome5}
\newcommand{\musicicon}{\faMusic\ }
\newcommand{\speechicon}{\faCommentDots\ }

\newlength{\cropL}
\newlength{\cropB}
\newcommand{\topcropimg}[5][0.49\linewidth]{\sbox0{\includegraphics{#5}}\setlength{\cropL}{\dimexpr\wd0 - #2\relax}\setlength{\cropB}{\dimexpr\ht0 - #3 - #4\relax}\edef\cropopt{trim=\the\cropL\space \the\cropB\space 0pt #4}\raisebox{\dimexpr-\height+\ht\strutbox\relax}{\expandafter\includegraphics\expandafter[\cropopt, clip, width=#1]{#5}}}

\AtBeginDocument{}

\setcopyright{acmlicensed}
\copyrightyear{2027}
\acmYear{2027}
\acmDOI{XXXXXXX.XXXXXXX}

\acmConference[CHI '27]{CHI Conference on Human Factors in Computing Systems}{May 10--14, 2027}{Pittsburgh, PA, USA}
\acmISBN{978-1-4503-XXXX-X/2027/05}

\begin{document}

\title{MapFlâneur: Non-Visual Maps for Mental Spatial Modelling and Free Exploration} 

\author{Yichun Zhao}
\email{yichunzhao@uvic.ca}
\affiliation{\institution{University of Victoria}
  \city{Victoria, BC}
  \country{Canada}
}

\author{Miguel A. Nacenta}
\email{nacenta@uvic.ca}
\affiliation{\institution{University of Victoria}
  \city{Victoria, BC}
  \country{Canada}
}

\author{Tait Hoyem}
\email{tait.hoyem@uleth.ca}
\affiliation{\institution{University of Lethbridge}
  \city{Lethbridge, Alberta}
  \country{Canada}
}

\author{Shaun K. Kane}
\email{shaunkane@google.com}
\affiliation{\institution{Google Research}
  \city{Boulder, Colorado}
  \country{United States}
}

\begin{abstract}
Digital maps for blind and low vision (BLV) people are limited by rigid, turn-by-turn navigation, leaving little room for holistic spatial understanding or free exploration. This creates anxiety, dependency, and fragmented understanding of urban environments. 
We designed MapFlâneur, a non-visual map interface supporting BLV people with mental spatial modelling and unconstrained exploration through integrated allocentric and egocentric perspectives. 
MapFlâneur combines touch with progressive audio feedback, auditory icons, and contextual descriptions. 
22 individuals participated in a study, sharing their lived experience with spatial learning, and exploring unfamiliar urban maps using MapFlâneur.  
Qualitative analysis reveals widespread frustration with current map tools and provides partial evidence that MapFlâneur supported participants in constructing integrated, layered spatial models across bird’s-eye and street-level exploration. 
Participants appreciated how MapFlâneur manages cognitive load while preserving exploratory agency, and reported heightened engagement, reduced anxiety, and increased confidence in pre-trip planning.

 \end{abstract}

\ccsdesc[500]{Human-centered computing~Accessibility systems and tools}
\ccsdesc[500]{Human-centered computing~Interactive systems and tools}

\keywords{Non-visual maps; Mental spatial modelling; Allocentric and egocentric; Accessible spatial learning; Exploration}

\maketitle

\section{Introduction}
Maps are representations that allow people to navigate space and acquire knowledge of a specific region~\cite{MacEachren_2004}. Beyond their practical uses, many maps are also beautiful objects in their own right which can be evocative of distant and unknown lands and cities. In a passage in Treasure Island, Stevenson narrates how young Jim, the protagonist, by carefully examining a map of an island experiences that...
\vspace{8mm} \\
\textit{``I approached that island
in my fancy from every possible direction; I explored every acre of its surface; I climbed a thousand times to that tall hill they call the Spy-glass, and from the top enjoyed the most wonderful and changing prospects."}~\cite{treasure}
\vspace{8mm} \\

In digital form, maps can also be beautiful and evocative, yet their interfaces tend to be designed mostly with specific practical tasks in mind such as street and road navigation~\cite{Galvao_Krukar_Schwering} and understanding environmental data~\cite{Schiewe_2018}. For members of the blind and low vision (BLV) community, the interfaces for digital maps that allow non-visual access are, perhaps, even more constrained to narrow tasks such as wayfinding (e.g.,~\cite{Abidi_NoorSiddiquee_Alkhalefah_Srivastava_2024, Dey_Karahalios_Fu_2018, Guerreiro_Sato_Ahmetovic_Ohn-Bar_Kitani_Asakawa_2020}) and route planning (e.g.,~\cite{Aziz_Stockman_Stewart_2022, Ivanchev_Zinke_Lucke_2014, Jiang_Fan_Xie_Kuang_Zhang_Fan_2025}).

These interfaces are undeniably useful and rightfully address the most urgent navigational needs of BLV members, for whom the built environment is often hostile and full of challenges~\cite{Quinones_Greene_Yang_Newman_2011, Koustriava_Chronopoulou_Fountouki_Papadopoulos_2025, Engel_Muller_Constantinescu_Loitsch_Petrausch_Weber_Stiefelhagen_2020}. Yet, we cannot help but wonder whether the narrow and task-oriented nature of most existing interfaces does not also mean that some value is left on the table. For example, there is some indication that BLV people using exclusively turn-by-turn directions fail to build more comprehensive spatial models of their surroundings~\cite{Fenech_ADrews_ZBakdash_PFenech_2010, Connors_Chrastil_Sánchez_Merabet_2014, Dey_Karahalios_Fu_2018}. Moreover, is it possible that designing non-visual map interfaces for more open exploration might result in knowledge, a pleasant experience and an enhanced sense of agency that does not feel rigid or disconnected from lived street experience~\cite{Gleason_Fiannaca_Kneisel_Cutrell_Morris_2018, Jain_Teng_Cho_Xing_Aziz_Smith_2023}?

In this paper we explore this question through the design of \mapflaneur, a non-visual map interface designed with two key goals in mind:

\textbf{DG1:} To support the construction of more holistic spatial mental models---participants should leave the experience with a deeper understanding of the place they explored, not just the user interface, and

\textbf{DG2:} To enable unconstrained and enjoyable exploration of spaces---participants should be in control while remaining susceptible to surprise and discovery.

We envisioned a non-visual map interface that could be used to explore, or even experience cities from afar with a range of different purposes such as planning a visit, learning about a new area and, as suggested by its name, imitating the 19th century urban wanderers (Flâneurs) who roamed in search of surprise and a broader sense of the city~\cite{Moore_2022, Dork_Carpendale_Williamson_2011}.

Our design process, which included designers and iterative evaluations from the BLV community, led us to a design with two global distinctive features: 1) spatial information is represented as two deeply cross-referenced  perspectives (egocentric and allocentric), and 2) a carefully coordinated interaction techniques set leverages GenAI-processed information to provide a multi-layered use of the sound channel for a rich experience that is contextual to the user. All this is provided through an interface that does not require additional hardware.

We contribute:
\begin{itemize}
\item A validation of the need for exploratory map interfaces within the BLV community. 
\item The design of \mapflaneur, a novel interface designed to allow BLV people to develop better spatial mental models and enjoy serendipitous exploration of cities. 
\item The results of an evaluation that examines which elements of \mapflaneur were successful in supporting our design goals.
\end{itemize}

 \section{Background and Related Work}
In this section we first review the state of the art in non-visual spatial cognition, and then review relevant existing systems, organized by spatial reference frames and modality.

\subsection{Non-Visual Spatial Cognition}

A mental cognitive map is an internal representation of an environment’s spatial layout that enables individuals to remember locations, navigate, and plan routes~\cite{Ohuchi_Iwaya_Suzuki_Munekata_2006, Sargsyan_Oriola_Mace_Serrano_Jouffrais_2023}. This type of representation is typically easy for sighted people to construct, but without vision, this blueprint is constructed piece-by-piece through remaining senses like touch, hearing, smell, and proprioception~\cite{Ibrahim_Ali_Mahmoud_2024, Jacobson_Kitchin_1997, Koustriava_Chronopoulou_Fountouki_Papadopoulos_2025, Schinazi_Thrash_Chebat_2016}. 
Neuroscience supports the amodal hypothesis, which posits that once learned, spatial layouts are stored as sensory-independent mental images~\cite{Giudice_2018, Schinazi_Thrash_Chebat_2016}, allowing BLV and sighted individuals to perform spatial tasks with comparable accuracy and speed when they are designed in an accessible manner~\cite{Giudice_2018, Giudice_Guenther_Jensen_Haase_2020, Schinazi_Thrash_Chebat_2016}. Brain imaging confirms this functional equivalence, showing that tactile exploration activates the same para-hippocampal area as visual scene processing~\cite{Giudice_2018}, and suggests that mental maps might be equally robust whether built through visual or touch coordinates~\cite{Giudice_Guenther_Jensen_Haase_2020}. This gives us hope that properly designed accessible spatial interfaces can reduce or remove the performance gap on spatial tasks between BLV and sighted individuals.

The brain organizes these maps through two systems~\cite{Klatzky_1998}: egocentric space, which is self-centered and sequential, making it ideal for route-following but cognitively demanding to integrate~\cite{Corazzini_Tinti_Schmidt_Mirandola_Cornoldi_2010, Dey_Karahalios_Fu_2018, Iachini_Ruggiero_Ruotolo_2014}, and allocentric space, which provides a global, object-to-object, usually top-down view essential for finding shortcuts~\cite{Brayda_Leo_Baccelliere_Vigini_Cocchi_2019, Dey_Karahalios_Fu_2018, Tsoupas}. 
Both operate in parallel and continuously translate between each other~\cite{Burgess_2006, Ducasse_Brock_Jouffrais_2018, Klatzky_1998, Tsoupas}.
It is useful to be able to switch between these perspectives as needed: for example, people living in Colorado may orient themselves outdoors by remembering that the Rocky Mountains are to the west, but when standing at an intersection, it helps to know whether to turn left or right to get to the supermarket. Because touch and hearing are more sequential and less parallel than sight, BLV individuals face a cognitive bottleneck when building allocentric maps~\cite{Afonso-Jaco_Adam_Katz_2024, Corazzini_Tinti_Schmidt_Mirandola_Cornoldi_2010, Iachini_Ruggiero_Ruotolo_2014, Martolini_Cappagli_Luparia_Signorini_Gori_2020, Sargsyan_Oriola_Mace_Serrano_Jouffrais_2023}. Consequently, sighted-blindfolded and late-blind individuals often default to allocentric strategies due to prior visual experience~\cite{Iachini_Ruggiero_Ruotolo_2014, Pasqualotto_Spiller_Jansari_Proulx_2013}, while early-blind individuals frequently rely on egocentric navigation and experience developmental delays in switching between coordinate systems without instant visual feedback~\cite{Iachini_Ruggiero_Ruotolo_2014, Martolini_Cappagli_Luparia_Signorini_Gori_2020, Pasqualotto_Spiller_Jansari_Proulx_2013, Coluccia_Mammarella_Cornoldi_2009, Mou_McNamara_ChristineMValiquette_Rump_2004}.

The size of space also influences spatial performance. BLV individuals excel at tabletop tasks where a stationary body provides a stable egocentric anchor for tracking spatial arrangements~\cite{Iachini_Ruggiero_Ruotolo_2014}, but can find navigating large environmental spaces more demanding because continuous self-motion and turning require integrating sequential cues over time, increasing cognitive load and complicating the formation of global layouts~\cite{Iachini_Ruggiero_Ruotolo_2014, Martolini_Cappagli_Luparia_Signorini_Gori_2020}. 
Recent work also emphasizes that non-visual modalities (auditory, haptic, and multimodal) can effectively scaffold cognitive map formation when properly designed~\cite{Ottink_Buimer_VanRaalte_Doeller_VanDerGeest_VanWezel_2022, Abidi_NoorSiddiquee_Alkhalefah_Srivastava_2024}. 

\subsection{Accessibility for Allocentric Maps}
As noted above, the human brain is capable of processing complex spatial data. However, most maps are designed primarily for visual consumption. Making maps accessible to BLV users typically requires transforming the visual map data into another medium, which is often constrained by the I/O limitations of either the technology (e.g, high resolution dynamic tactile displays are rare and prohibitively expensive) or the specific modality (e.g., touch screen interaction is limited to the resolution provided by a fingertip). Making more accessible mapping systems often involves overcoming these limitations through one of the strategies described in the following subsections.

\subsubsection{Enabling Fine-Grained and Bimanual Interaction through Tactile Maps}
While most touch screens are designed to be operated primarily by a single finger, maps can be designed to enable bimanual interaction, enabling the user to cover more area at the same time, as well as ``anchoring" their hand in one location so as not to lose their place while exploring. These maps are typically made from swell paper or thermo-formed plastic sheets~\cite{Bleau_vanAcker_Martiniello_Nemargut_Ptito_2023, Ducasse_Brock_Jouffrais_2018, Afonso-Jaco_Adam_Katz_2024} or 3D printed~\cite{Bleau_vanAcker_Martiniello_Nemargut_Ptito_2023, Sargsyan_Oriola_Mace_Serrano_Jouffrais_2023,Holloway_Butler_Marriott_2023, Hamid_Razak_Adnan_2017}. Tactile maps are beneficial in that they provide tactile feedback at a much higher resolution than today's computing devices, but are labour-intensive to produce and cannot easily be modified~\cite{Taylor_Dey_Siewiorek_Smailagic_2016, Tran_Bach_Tan_Kamioka_Kanamaru_2024}.

To address limitations of static tactile materials, some tactile maps render through refreshable pin-matrix displays~\cite{Zeng_Weber_2010, Ivanchev_Zinke_Lucke_2014}, which can raise and lower pins in real time and therefore enable interactions such as scrolling, zooming and panning as well as capturing attention (e.g., through blinking pins)~\cite{Zeng_Weber_2010, Zeng_Miao_Weber_2015}. Nonetheless, this technology is generally still constrained by cost, low resolution and low portability~\cite{Giudice_Guenther_Jensen_Haase_2020, Zeng_Miao_Weber_2015, Zeng_Weber_2011} and is not widely used. Despite many advances in tactile sensors and haptic actuators, flat screen touch devices remain the most common and easily acquired technology for representing maps.

\subsubsection{Multimodality}
Making maps multimodal increases accessibility and can provide the benefits of a tactile map without the limitations of embossed paper. Hybrid Interactive Maps (HIMs) combine a tactile map with an underlying touch-sensitive device~\cite{Ducasse_Brock_Jouffrais_2018, Giudice_Guenther_Jensen_Haase_2020}. This can be used to add audio output to a map~\cite{Shimada_Murase_Yamamoto_Uchida_Shimojo_Shimizu_2010,Schmitz_Ertl_2012}, enabling the system to communicate nonverbal output such as environmental sounds~\cite{Jacobson_Kitchin_1997, Brock_Jouffrais_2015, Giudice_Guenther_Jensen_Haase_2020, Fusco_Morash_2015} and provide longer descriptions than can be rendered on the tactile map (usually in Braille at 4mm\times 6.5mm per character). HIMs typically use an underlying touch screen to track users' hands~\cite{Brock_Jouffrais_2015, Brock_Truillet_Oriola_Jouffrais_2014} but may use other sensors such as cameras~\cite{Fusco_Morash_2015,Albouys-Perrois_Laviole_Briant_Brock_2018}.

Systems that do not include tactile overlays or input and, instead use sound or vibration already present in common devices are also possible. These are usually termed Digital Interactive Maps. Early Digital Interactive Maps (DIMs) like the BATS project~\cite{Parente_Bishop} and iSonic~\cite{Zhao_Plaisant_Shneiderman_Lazar_2008} employed spatial audio and haptic feedback. Subsequent systems have developed wayfinding~\cite{Fernandes_Conceicao_Paredes_Pereira_Araujo_Barroso_2011, Giudice_2018, Giudice_Guenther_Jensen_Haase_2020}, path tracing~\cite{Su_Rosenzweig_Goel_DeLara_Truong_2010}, urban layout representations~\cite{Poppinga_Magnusson_Pielot_Rassmus-Grohn_2011}, and more complete sets of touch gestures~\cite{Bahram_2013}.

\subsubsection{Gestural Input}
While tactile interfaces and DIMs are shaped by the affordances of users' hands, non-visual touch UIs may leverage their device's ability to detect gestures to control the system interactively while exploring~\cite{wubalakrishnangestures}. This allows a user to perform multiple actions on the same surface or switch between modes~\cite{kanesliderule}. Multi-finger and multi-hand gestures can also be used on touch screens to support search and other actions~\cite{kaneaccessoverlays,guerreiromontagueblindpeoplelargesurfaces}. 

\subsubsection{Language-assisted Input and Output}
More recently, conversational and multimodal GenAI has been used to support spatial learning in an allocentric way. MapIO pairs a physical paper map with an overhead camera tracking finger touches, using GPT-4o to process coordinates alongside map databases for real-time answers to open-ended queries~\cite{Manzoni_Mascetti_Ahmetovic_Crabb_Coughlan_2025}. 
For screen-reader users, AltGeoViz~\cite{Li_Pang_Sharif_ChhedaKothary_2024} dynamically generates map alt-text, while GeoVisA11y~\cite{Li_chuchulietal_2026} enables AI-based question-answering over map visualizations. Meanwhile, 
the Trip Preview Assistant combines a large-language-model (LLM) voice interface with a finger-worn electrotactile device to guide hands along complex tablet routes via personalized haptic pulses while simultaneously answering detailed questions about route conditions and landmarks~\cite{Jiang_Fan_Xie_Kuang_Zhang_Fan_2025}.

\subsection{Egocentric Map Representations}
Egocentric mapping tools such as Google Street View and Apple Look Around are often used to explore locations and preview routes.  Today these applications typically lack screen-reader support, instead relying on a visual user interface and direct touch or mouse input~\cite{Hennig_Zobl_Wasserburger_2017, Oh_Joh_Lee_2021}. One major challenge is that egocentric data often takes the form of complex images that cannot be succinctly translated into text. Recent advances in multimodal AI models have created new opportunities here, by enabling real-time description generation and visual question answering of complex street scenes~\cite{Froehlich_Fiannaca_Jaber_Tsaran_Kane_2025, Jain_Findlater_Gleason_2025}. 

Systems that provide real-time navigation assistance are designed to guide the user through a space and are, by their nature, egocentric. As with allocentric maps, addressing accessibility often involves innovating on ways to provide information to the user. For example, presenting 3D sound can assist a user in precisely identifying locations, such as in the virtual audio beacons provided by Microsoft SoundScape~\cite{MicrosoftSoundScape}. 

Some researchers have also experimented with virtual and extended reality technologies to help BLV users, mostly for navigation purposes~\cite{Lahav_Schloerb_Kumar_Srinivasan_2011, Guerreiro_Sato_Ahmetovic_Ohn-Bar_Kitani_Asakawa_2020, Coronado_Carvalho_Berretta_2025, McGill_Brewster_McGookin_Wilson_2020}. 

\subsubsection{Pre-planning, Route Representation and Wayfinding}
A particular focus of research that employs almost exclusively egocentric representations aims to support wayfinding and route representation and memorization, which is useful for pre-planning. Previous literature identified that effective direction-finding requires context-aware feedback rather than raw coordinate vocalization~\cite{Paladugu_Wang_Li_2010}, that there is a need to support transitions between pre-journey planning and in-situ execution~\cite{Engel_Muller_Constantinescu_Loitsch_Petrausch_Weber_Stiefelhagen_2020, Quinones_Greene_Yang_Newman_2011}, and that users might need support in structurally mapping areas and building mental representations of the environment~\cite{Biggs_Coughlan_Walker_2025, Giudice_Guenther_Jensen_Haase_2020}. Aziz et al. support pre-journey planning practice through sequential audio icons, earcons and speech brackets~\cite{Aziz_Stockman_Stewart_2019, Aziz_Stockman_Stewart_2022}. 
DATM~\cite{Tran_Bach_Tan_Kamioka_Kanamaru_2024} uses an LLM-based mobility instructor to support spatial cognition training.

\subsection{Allocentric and Egocentric}
A few existing systems have attempted to bridge egocentric and allocentric frames.
Abd Hamid and Edwards~\cite{AbdHamid_Edwards_2013} employed a mechanical turntable to align finger movement with walking direction while users explored an allocentric map; Kaklanis et al.~\cite{Kaklanis_Votis_Tzovaras_2013a, Kaklanis_Votis_Tzovaras_2013b} combined top-down haptic street grids with 3D spatialized audio from an egocentric layout; and recent tools like MapIO~\cite{Manzoni_Mascetti_Ahmetovic_Crabb_Coughlan_2025} pair static tactile layouts with conversational body-relative descriptions. 
It is not clear whether simultaneous exposure to both types of perspective might overload people cognitively~\cite{Iachini_Ruggiero_Ruotolo_2014,Simonnet_Vieilledent_2012,Tsoupas,Heuten_Wichmann_Boll_2006,Ottink_Buimer_VanRaalte_Doeller_VanDerGeest_VanWezel_2022}.

\subsection*{}
Taken together, prior research exposes two key gaps that motivate our design of \mapflaneur. 
First, studies of turn-by-turn navigation demonstrate that step-by-step routing limits incidental spatial learning and leaves users without integrated cognitive maps~\cite{Dey_Karahalios_Fu_2018, Fenech_ADrews_ZBakdash_PFenech_2010}, whereas active, self-directed exploration fosters stronger spatial mental models~\cite{Connors_Chrastil_Sánchez_Merabet_2014}, directly motivating DG1. 
Second, recent work shows that BLV travellers want to independently figure out unfamiliar spaces using both high-level area shape and layout cues~\cite{Jain_Teng_Cho_Xing_Aziz_Smith_2023}, while geo-referenced annotations~\cite{Gleason_Fiannaca_Kneisel_Cutrell_Morris_2018} and curiosity-driven, flâneur-style wandering (\cite{Dork_Carpendale_Williamson_2011} for a data exploration context) support serendipitous discovery and agency, motivating DG2. 
\mapflaneur is a system designed explicitly to leverage better spatial mental models and open-ended discovery. To achieve this, we ended up combining allocentric and egocentric perspectives, unlike recent street-level tools such as StreetViewAI~\cite{Froehlich_Fiannaca_Jaber_Tsaran_Kane_2025} and SceneScout~\cite{Jain_Findlater_Gleason_2025} which remain confined to egocentric panoramic imagery without a top-down spatial overview. Moreover, \mapflaneur leverages proprioception (as in other touch-based systems, e.g.~\cite{TADA}) through direct touch exploration, where such spatial interaction fosters cognitive modelling~\cite{Cipriano_Zhao_Nacenta_Hara_Soh_2026}. 
It also diverges from prior non-visual route pre-planning systems, which either linearize predetermined A-to-B paths~\cite{Aziz_Stockman_Stewart_2019, Aziz_Stockman_Stewart_2022, Guerreiro_Sato_Ahmetovic_Ohn-Bar_Kitani_Asakawa_2020}, or require specialized hardware~\cite{Ivanchev_Zinke_Lucke_2014, Jiang_Fan_Xie_Kuang_Zhang_Fan_2025, Manzoni_Mascetti_Ahmetovic_Crabb_Coughlan_2025}. Instead, \mapflaneur runs on commodity touchscreens and supports destination-free exploration alongside retrospective path inspection. 
Unlike many older systems, \mapflaneur leverages multimodal LLM (MLLM) to control the flow of information and not overwhelm the user.

 \section{Design Process and Principles}
\label{sec:design}
In order to achieve the two main design goals stated in the introduction (DG1-better mental models; DG2-enable unconstrained exploration), we carried out a design process that included people with relevant lived experience. 
The process included an initial stage of research of existing non-visual map interfaces (e.g.,~\cite{Ducasse_Brock_Jouffrais_2018, Erdemli_Collins_2023}) and then an iteration of three design phases. The first phase (all authors, one legally blind) involved fleshing out scenarios through storyboards and producing early prototypes. This phase allowed us to narrow down the objectives and desired features of the system, to assess the feasibility of using different geographic data sets and APIs as well as to test the ability of different MLLMs to provide useful and valuable information. The second phase included the design of the initial set of features of the system (all authors, one legally blind and with lived experience of using maps and navigating cities), aided by frequent testing. The third phase consisted of iterative integration of the different desired features and their activation with gestures, with validation of iterative design decisions (two external users, one with lived experience of blindness, one of low vision---four iterations
). 
Each of these phases took place over four months, with at least weekly design team check-ins. Transitional artifacts of the design process (storyboards, notes) appear in the Supplementary Materials. 

A key element to articulate the design of the system was the design principles (DPs) that we list below. Generally, the DPs emerged when considering design options that address the more abstract design goals. In our process, DPs embody design knowledge from literature research (e.g., on spatial perception of maps~\cite{Brock_Jouffrais_2015, Schinazi_Thrash_Chebat_2016}), our own previous experience of designing for the BLV community, 
and the information gathered from the prototype versions of the system as we tested them on ourselves and external BLV participants during the design process described above. In our process, the DPs are: a) a useful mechanism to guide design choices and achieve consistency; b) an expression of the design process and its priorities; and c) a synthesis and summary of the design aspects that collectively make \mapflaneur a unique exploration in the larger design space of non-visual spatial map UIs. The DPs served as a conceptual bridge between the design goals and the specific design choices. Within Gregor et al.'s framework of design principles~\cite{gregorResearchPerspectivesAnatomy2020} our use of DPs fits van den Akker's closest~\cite{vandenakkerPrinciplesMethodsDevelopment1999}. We also leverage the DPs in Sections 4 and 6 to conceptually connect specific feature decisions with the outcomes of the validation study.

\paragraph{DP1: Leverage and Bridge Multiple Reference Frames} Existing literature for visual and non-visual spatial representations indicates that allocentric representations (e.g., a top-down aerial view) and egocentric representations (e.g., the perspective-based, proximity dependent of Google Street View) contribute to different aspects of spatial cognition~\cite{Burgess_2006, Klatzky_1998} and experience~\cite{Giudice_2018, Iachini_Ruggiero_Ruotolo_2014}. Despite testing first an allocentric-only approach, we realized very soon that constructing better mental models (DG1) required integrating complementary perspectives. Additionally, the user's ability to integrate will depend on how these perspectives are related to each other.

\paragraph{DP2: Contextually Manage Output to Minimize Overload}
The main output channel in a tablet-based non-visual application is audio. Despite its richness and the remarkable bandwidth achievable by some users (e.g., when used interactively in screen readers~\cite{Froehlich_Fiannaca_Jaber_Tsaran_Kane_2025}), too much information can also quickly become overwhelming and difficult to parse. The design paid particular attention to regulating the amount of information provided, leveraging progressive disclosure and adapting information to the particular context of the user (e.g., their preferences and interests). DP2 addresses DG1 indirectly, since cognitively overwhelmed users will probably have difficulty forming mental models~\cite{swellerCognitiveArchitectureInstructional1998} and DG2 because information overload is associated to negative emotions~\cite{epplerConceptInformationOverload2004,davidUnpleasantnessThinkingMetaanalytic2024}.

\paragraph{DP3: Minimize Opportunities for Disorientation with Easy Activation}
Spatial cognition can be challenging in general~\cite{Jacobson_Kitchin_1997, Tsoupas}, and it is often more challenging for BLV individuals~\cite{Bleau_vanAcker_Martiniello_Nemargut_Ptito_2023, Iachini_Ruggiero_Ruotolo_2014}. Because we integrate multiple perspectives (DP1), it is particularly important to prevent disorientation, especially from perspective switches or inadvertent interactions. The system should also create frequent opportunities for the user to re-anchor themselves with respect to some spatial framework (e.g., landmarks~\cite{Ibrahim_Ali_Mahmoud_2024, Biggs_Toth_Stockman_Coughlan_Walker_2022}). DP3 generally supports DG1 because too much disorientation from the interface would likely work against the formation of reliable spatial mental models.

\paragraph{DP4: Leverage People's Lived Experience}
We know that the BLV community is wildly diverse in perceptual and spatial cognitive abilities~\cite{AfonsoJaco_Katz_2022, Setti_Cuturi_Cocchi_Gori_2022} as well as the amount of training received and skill in interpreting spatial representations~\cite{Connors_Chrastil_Sánchez_Merabet_2014, Chebat_Schneider_Ptito_2020}. One way to address the variance is to leverage the common experience of navigating actual spaces (a form of skeuomorphism~\cite{Kim_Lee_2020}). We found DP4 useful as a way to support both DG1 and DG2; the first because enabling exploration modes that are parallel to people's experience in the real world means would require less learning (an argument often used for VR interfaces~\cite{bowman_virtual_2007,marriottImmersiveAnalyticsTime2018}) and the second under the assumption that experiences that are close to the richness of real-life exploration are more enjoyable than terse digital experiences. 

Although the relationship between DGs, DPs and designed features is not always straightforward (e.g., which DPs are selected evolved throughout during storyboarding as we encountered certain types of design decisions more than others), our design process allowed us to use DPs to guide specific design decisions and maintain consistency. For example, when we encountered the choice to retain separate allocentric and egocentric view modes, merge them, or select one of them, we chose based on DP1, which in turn, is informed by literature and our design experience, as described in the DP justifications above. In the system description of the next section we indicate when features were guided by a DP.

\begin{figure*}
    \centering
    \includegraphics[width=\linewidth,trim={12bp 8bp 14bp 8bp},clip]{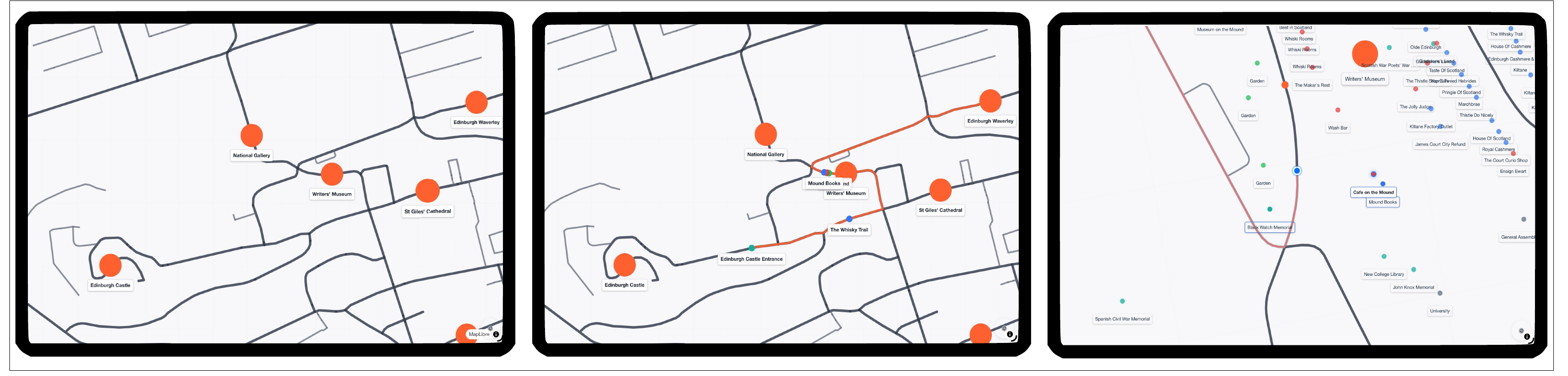}
    \caption{Edinburgh Map Visuals in Bird's-eye mode (left), Bird's-eye mode with walked path (center), and Walk-around mode (right).}
    \Description{This horizontal, wide-format academic figure presents three side-by-side screenshots framed within dark tablet or screen bezels. All three screens share a clean, light off-white background with minimalist cartographic elements, thin dark road lines, and bright orange-red circular markers.

The left screen, showing "Bird's-eye mode," displays a simplified top-down map of central Edinburgh, Scotland. Dark charcoal-grey lines trace the streets, pathways, and the contour outlines of Castle Rock and the Edinburgh Castle grounds on the lower left. Prominent bright orange-red circular markers with small black text labels identify key locations: "Edinburgh Castle" inside the lower-left castle perimeter, "National Gallery" slightly above center-left, "National Museum" in the center, "St Giles' Cathedral" toward the center-right, "Edinburgh Waverley" near the top-right, and a partially visible marker near the bottom-right corner. 

The center screen, "Bird's-eye mode with walked path," retains the same Edinburgh map layout and location markers, while overlaying a highlighted orange walked route. The path begins near the "Edinburgh Waverley" station in the upper right, running south-west toward the "National Gallery" before turning south then east toward "St Giles' Cathedral," then extends to the west through the street network past "The Royal Mile," eventually ending at "Edinburgh Castle Entrance," marked by a small teal dot. Small colored dots along the route indicate waypoints and tracking landmarks explored previously. 

The right screen, "Walk-around mode," shifts to a zoomed-in, localized walking view centered on a street going forward, populated with a denser scatter of points of interest. Numerous small coloured dots—in teal, green, orange, purple, and red—represent localized points of interest across the map. On the right-hand side, a dense cluster of text labels highlights "National Museum," "The Royal Mile," "Edinburgh Waverley," and "St Giles' Cathedral," alongside smaller entries such as "Scotch Whisky Experience," "The Hub," "Edinburgh Castle," and other city landmarks. A small dot labelled "Scottish National Gallery" appears at the bottom-left.}
    \label{fig:threescreens}
\end{figure*}

\section{\mapflaneur}\label{sec:systemdesign}
This section describes our main contribution: the design of \mapflaneur. We first provide a top-down description of its main modes and features. \autoref{tab:birdseye-mode} and \autoref{tab:walkaround-mode} provide a catalogue of features, illustrating the gestures, feedback and connections to DGs and DPs. 
We complement the top-down description of the system with a user walkthrough scenario (Video Figure and \autoref{app:walkthrough}) that shows a plausible sequence of execution of the interface.
\mapflaneur is implemented as a web-application that queries Gemini 3.1 Flash Lite, with data based on OpenStreetMap and Google Search results. \autoref{app:tech} describes the software infrastructure in more detail as well as lessons learned regarding the implementation (including challenges posed by the GenAI-based features).

The application is structured around two modes, an allocentric Bird's-eye mode similar to a map representation, and an egocentric Walk-around mode that allows first-person navigation of the space. In both modes input is through multi-touch finger gestures (highlighted with \textsc{smallcaps} in the descriptions) and occasionally through speech recognition. Output is through dynamically structured audio including speech, realistic sounds and abstract sounds (all highlighted with \textit{italics} in the description below). The system also provides a visual representation on screen (\autoref{fig:threescreens}) that supports low-vision users and is practical for debugging, communication with sighted people and this paper's descriptions, but it is not necessary for proficient operation of the application.

A starting point for operation is a verbal \textbf{prompt} triggered through a \textsc{Triple Tap} on the screen indicating to the system the user's main purpose and initial location of exploration.

\begin{table*}[htp!]
\centering
\footnotesize
\caption{Bird's-eye mode: features and gestures, illustrations, outputs, and alignment with DGs and DPs.}
\label{tab:birdseye-mode}
\begin{tabular}{@{} >{\raggedright\arraybackslash}p{0.18\textwidth} >{\raggedright\arraybackslash}p{0.24\textwidth} >{\raggedright\arraybackslash}p{0.26\textwidth} >{\raggedright\arraybackslash}p{0.26\textwidth} @{}}

\textbf{Explore} \newline \textsc{Single-finger Sweep} &
\topcropimg{220pt}{150pt}{5pt}{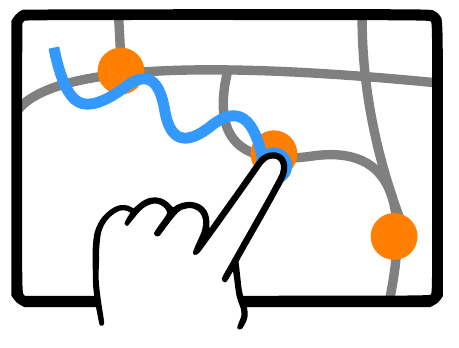} \hfill \topcropimg{220pt}{150pt}{5pt}{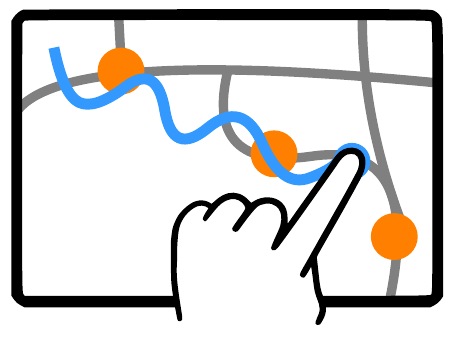}
&
\musicicon Swell, then pop of POI \newline
\musicicon Hum of street &
Provides an overview of POI and street locations to establish a top-down reference frame. \newline \textbf{DG1, DP1} \\
\addlinespace[6pt]

\textbf{Explore Walked Path} \newline \textsc{Single-finger Follow} &
\topcropimg{220pt}{150pt}{5pt}{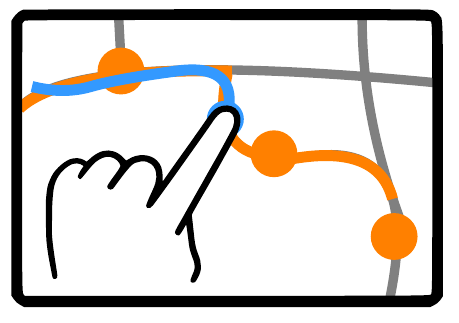}
&
\musicicon Fuzz of path (rising pitch) \newline
\musicicon Beacons of places explored \newline
\speechicon Path start, turns, overlaps, end &
Provides access to the shape of the walked path, bridging street-level exploration with the global layout. \newline \textbf{DG1, DP1} \\
\addlinespace[6pt]

\textbf{Investigate} \newline \textsc{Split Taps} &
\topcropimg{220pt}{150pt}{5pt}{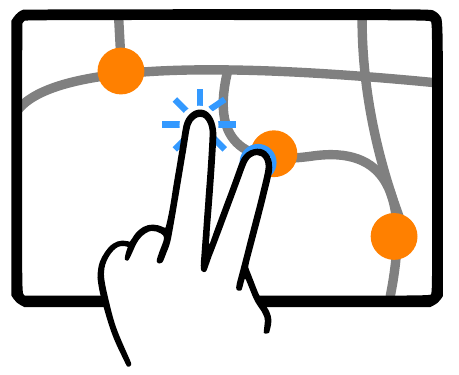}
&
\musicicon Pop of POI / hum of street \newline
\speechicon What the place / street is (1st tap) \newline
\speechicon Where the place / street is (2nd tap) &
Provides progressive semantic and spatial detail on elements of interest without overwhelming the user. \newline \textbf{DG1, DP2} \\
\addlinespace[6pt]

\textbf{Contextualize} \newline \textsc{Double Tap} &
\topcropimg{220pt}{150pt}{5pt}{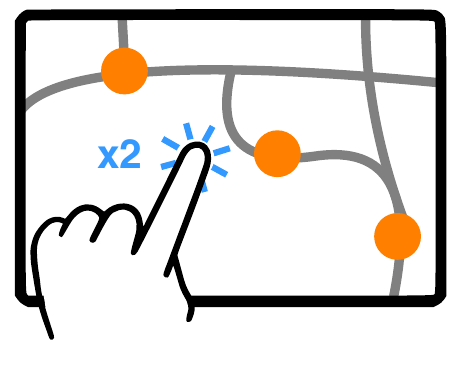}
&
\speechicon Overview of map &
Provides broader context linking spatial layout and non-spatial information for the map view. \newline \textbf{DG1, DP1, DP2} \\
\addlinespace[6pt]

\textbf{Switch (to Walk-around)} \newline \textsc{Two-finger Spread} (with/without anchor) &
\topcropimg{220pt}{150pt}{5pt}{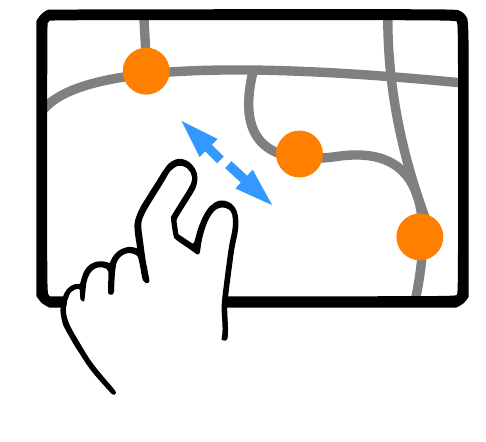} \hfill \topcropimg{220pt}{150pt}{5pt}{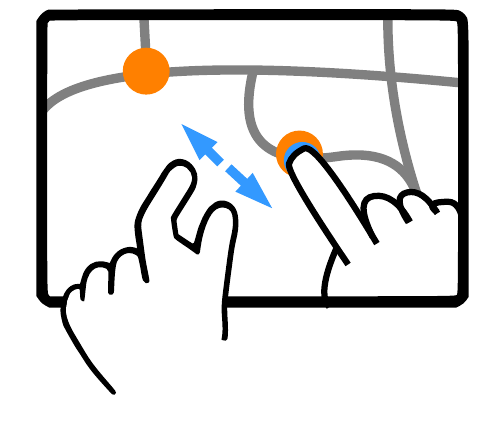}
&
\speechicon ``Walk-around mode'' (male voice) + contextualized orientation &
Transitions to walk-around mode, with/without anchoring on a location. \newline \textbf{DG1, DP1, DP3} \\

\Description{The table details five interaction features in "Bird's-eye mode," laid out horizontally across four unbordered columns: feature and gesture, black-framed line-art illustrations, audio and speech outputs, and functional alignment with Design Guidelines (DG) and Design Principles (DP).

The first row, Explore (triggered by a SINGLE-FINGER SWEEP), is illustrated by two side-by-side panels showing a hand sweeping an index finger across a map with orange circular points of interest. It triggers non-speech audio feedback—specifically a "swell, then pop of POI" and a "hum of street," and aligns with DG1, DP1 by providing an overview of POI and street locations to establish a top-down reference frame.

The second row, Explore Path (using a SINGLE-FINGER FOLLOW gesture), shows a single panel where an index finger traces a blue-and-orange highlighted walking route. It provides audio feedback described as "fuzz of path (rising pitch)" and "beacons of places explored," alongside spoken speech feedback for "path start, turns, overlaps, end." This interaction aligns with DG1, DP1 by providing access to the shape of the walked path, bridging street-level exploration with the global layout.

The third row, Investigate (using a SPLIT TAP gesture), features an illustration of one finger holding onto an orange POI with another finger tapping. Its outputs combine an audio "pop of POI / hum of street" with spoken feedback identifying "what the place / street is" on the first tap and "where the place / street is" on the second tap. Aligned with DG1, DP2, this provides progressive semantic and spatial detail on elements of interest without overwhelming the user. 

The fourth row, Contextualize (using a DOUBLE TAP gesture), depicts a hand double-tapping (anywhere on screen) with a single finger. It triggers a spoken "overview of map", aligning with DG1, DP1, DP2 to offer broader context that links spatial layout with non-spatial information for the map view.

The fifth row, Switch (to Walk-around) (executed via a TWO-FINGER SPREAD, with or without an anchor), displays two panels illustrating a two-finger pinch-out spread gesture, one with another hand holding onto an anchor to indicate the starting walk point. It triggers spoken output saying "Walk-around mode" in a male voice along with contextualized orientation, aligning with DG1, DP1, DP3 to transition the user into walk-around mode with or without anchoring on a specific location.}

\end{tabular}
\end{table*}

\subsection{Bird's-eye Mode}
\label{sec:birds-eye}
The initial prompt starts the interface in Bird's-eye mode: a North-up map-like representation of a location. This start also triggers an \textit{initial overview}, in female voice, introducing \textit{the mode's conventions} (e.g., name of the location, North is up), \textit{lists the main points of interest} (POIs), and provides \textit{a spatial summarization of what appears in the map}. The user can \textsc{Double Tap} at any time to \textbf{Contextualize}, triggering a description similar to the initial one above. 

Dragging a finger around the map (a \textsc{Single-Finger Sweep}) produces a \textit{continuous proximity tone} that increases in volume as the finger approaches a POI, resolving into a \textit{short bright pop} sound when on top of the POI. Streets instead produce a \textit{low-frequency hum}. We refer to this operation as \textbf{Explore}.

If the user has been in walk-around mode (\autoref{sec:walkaround} below), the system automatically records the \textbf{Walked Path}. The path becomes explorable in Bird's-eye mode through the \textsc{Single-finger Sweep} already described, but makes a distinctive \textit{fuzz sound} when the finger is on it, with added \textit{beacons} of visited places and through \textit{speech descriptions of the path shape, turns, overlapping segments, start and end}.

With the finger at any location, the user can \textbf{Investigate} a POI, or a street through \textsc{Split Taps} (a tap with a second finger without releasing the first finger), which provide \textit{additional information about the POI or the street and a description of its spatial features (location, general area, shape and orientation)}.

At any time, the user can perform a \textsc{Two-finger Spread} gesture to \textbf{Switch} between the two perspective modes. If switching from the Bird's-eye mode while holding a finger on a location (an \textbf{Anchored Switch}), the walk-around will start in the pointed location.

\begin{table*}[htp!]
\centering
\footnotesize
\caption{Walk-around mode: features and gestures, illustrations, outputs, and alignment with DGs and DPs.}
\label{tab:walkaround-mode}
\begin{tabular}{@{} >{\raggedright\arraybackslash}p{0.18\textwidth} >{\raggedright\arraybackslash}p{0.24\textwidth} >{\raggedright\arraybackslash}p{0.26\textwidth} >{\raggedright\arraybackslash}p{0.26\textwidth} @{}}

\textbf{Walk} \newline \textsc{Single-finger Hold} &
\noindent
\sbox2{\makebox[\linewidth][s]{\topcropimg{220pt}{150pt}{5pt}{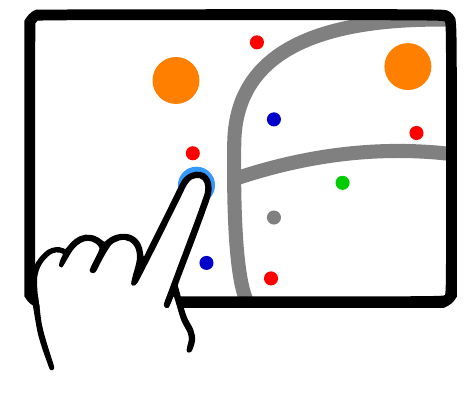}\hfill
  \topcropimg{220pt}{150pt}{5pt}{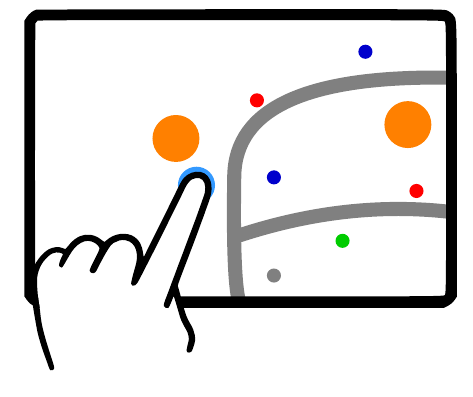}}}\usebox2\llap{\makebox[\linewidth][c]{\raisebox{\dimexpr0.5\ht2-0.5\dp2-0.5\height\relax}[0pt][0pt]{\textcolor[RGB]{46,149,255}{\scalebox{0.8}{$\pmb{\rightarrow}$}}}}\hspace{0.4pt}}
&
\musicicon Steps + beacons of places passed \newline
\speechicon Where I am and facing direction \newline
\speechicon Name of place passed &
Simulates walking with a soundscape of places while keeping speech minimal for enjoyable exploration. \newline \textbf{DG1, DG2, DP1, DP2, DP3, DP4} \\
\addlinespace[6pt]

\textbf{Turn} \newline \textsc{Single-finger Flick Left / Right} &
\noindent
\sbox2{\makebox[\linewidth][s]{\topcropimg{220pt}{150pt}{5pt}{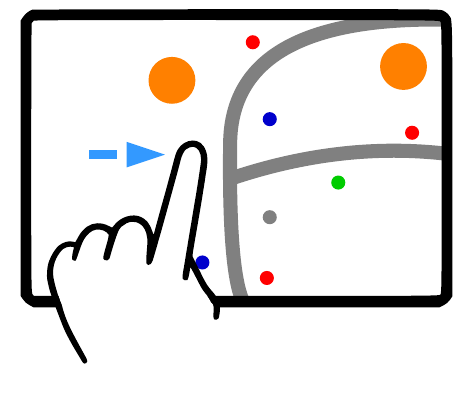}\hfill
  \topcropimg{220pt}{150pt}{5pt}{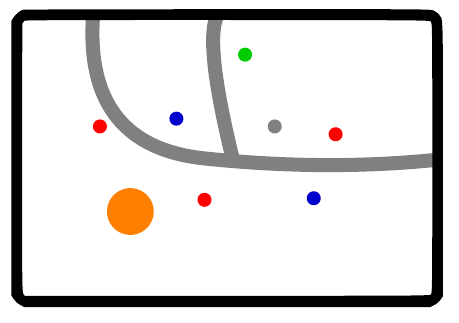}}}\usebox2\llap{\makebox[\linewidth][c]{\raisebox{\dimexpr0.5\ht2-0.5\dp2-0.5\height\relax}[0pt][0pt]{\textcolor[RGB]{46,149,255}{\scalebox{0.8}{$\pmb{\rightarrow}$}}}}\hspace{0.4pt}}
&
\speechicon New facing direction and street &
Rotates the user's egocentric heading onto a chosen street with immediate directional confirmation. \newline \textbf{DG1, DG2, DP1, DP3, DP4} \\
\addlinespace[6pt]

\textbf{Preview Ahead} \newline \textsc{Two-finger Flick Up} &
\topcropimg{220pt}{150pt}{5pt}{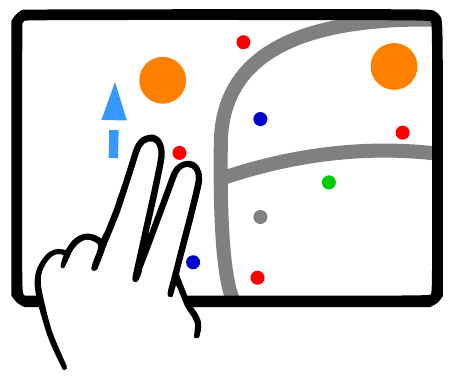}
&
\musicicon Beacons of places ahead \newline
\speechicon Description of way ahead &
Scans way ahead before committing, giving both egocentric and allocentric cues to minimize disorientation. \newline \textbf{DG1, DG2, DP1, DP3} \\
\addlinespace[6pt]

\textbf{Preview Left / Right} \newline \textsc{Two-finger Flick Left / Right} (auto-stopped at intersection) &
\topcropimg{220pt}{150pt}{5pt}{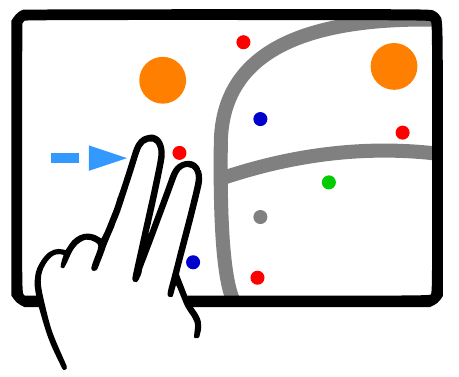}
&
\musicicon Beacons of places from that way \newline
\speechicon Description of that way / available ways &
Compares cross-street alternative ways (with a 180\textdegree{} hard stop) without losing facing direction. \newline \textbf{DG1, DG2, DP1, DP3} \\
\addlinespace[6pt]

\textbf{Investigate} \newline \textsc{Single Taps} &
\topcropimg{220pt}{150pt}{5pt}{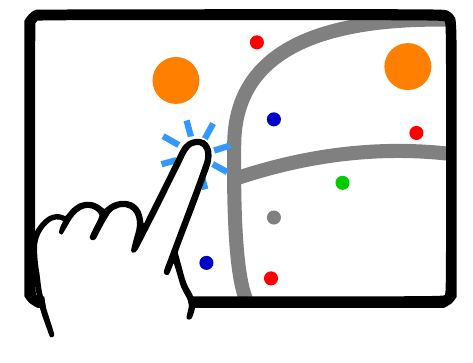}
&
\musicicon Beacon of nearest / next place \newline
\speechicon What the place is about &
Lets users step through recently passed places on demand, managing information load in dense areas. \newline \textbf{DG1, DP2} \\
\addlinespace[6pt]

\textbf{Contextualize} \newline \textsc{Double Tap} &
\topcropimg{220pt}{150pt}{5pt}{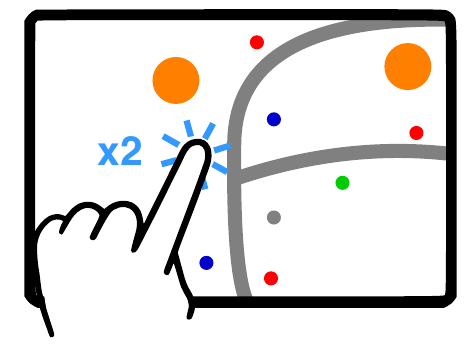}
&
\speechicon Adaptive and broader overview &
Re-anchors users to known landmarks and bridges egocentric position with global spatial and non-spatial context. \newline \textbf{DG1, DP1, DP2} \\
\addlinespace[6pt]

\textbf{Directional scan} \newline \textsc{Two-finger Rotation} &
\noindent
\sbox2{\makebox[\linewidth][s]{\topcropimg{220pt}{150pt}{5pt}{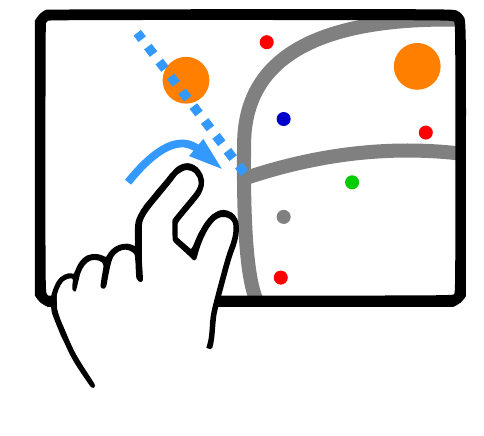}\hfill
  \topcropimg{220pt}{150pt}{5pt}{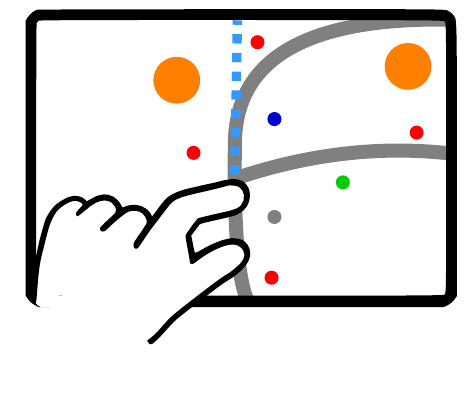}}}\usebox2\llap{\makebox[\linewidth][c]{\raisebox{\dimexpr0.5\ht2-0.5\dp2-0.5\height\relax}[0pt][0pt]{\textcolor[RGB]{46,149,255}{\scalebox{0.8}{$\pmb{\rightarrow}$}}}}\hspace{0.4pt}}
&
\musicicon Beacon of place at that direction \newline
\speechicon Name of that place &
Discovers nearby places on demand in the user's immediate surroundings. \newline \textbf{DG1, DG2, DP2, DP4} \\
\addlinespace[6pt]

\textbf{Switch (to Bird's-eye)} \newline \textsc{Two-finger Pinch} &
\topcropimg{220pt}{150pt}{5pt}{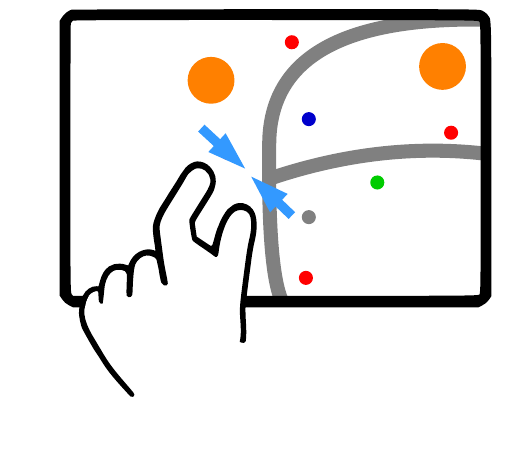}
&
\speechicon ``Bird's-eye mode'' (female voice) + path summary &
Returns to bird's-eye mode and summarizes the walked route to reinforce mental spatial model. \newline \textbf{DG1, DP1} \\

\Description{The table details eight interaction features in "Walk-around mode," organized horizontally across four unbordered columns on a plain white background: feature and gesture, black-framed line-art illustrations, audio and speech outputs, and functional alignment with Design Guidelines (DG) and Design Principles (DP).

The first row, Walk (activated by a SINGLE-FINGER HOLD), features two side-by-side illustration panels showing a hand pressing and holding a finger on a street going vertically across the screen, with various places alongside it indicated by differently coloured dots. It triggers auditory feedback consisting of "Steps + beacons of places passed", accompanied by speech output stating "Where I am and facing direction" and the "Name of place passed." Aligned with DG1, DG2, DP1, DP2, DP3, DP4, this interaction simulates walking with a soundscape of places while keeping speech minimal for enjoyable exploration. 

The second row, Turn (triggered by a SINGLE-FINGER FLICK LEFT / RIGHT), shows two panels: the first depicting an index finger flicking right, and the second showing the rotated viewpoint on the simplified map layout. It triggers speech feedback announcing the "New facing direction and street." Aligned with DG1, DG2, DP1, DP3, DP4, this rotates the user’s egocentric heading onto a chosen street with immediate directional confirmation.

The third row, Preview Ahead (using a TWO-FINGER FLICK UP), is illustrated by two fingers flicking upward. It provides auditory feedback of "Beacons of places ahead" and spoken "Description of way ahead." Aligned with DG1, DG2, DP1, DP3, it scans the street ahead before committing, giving both egocentric and allocentric cues to minimize disorientation. 

The fourth row, Preview Left / Right (executed via a TWO-FINGER FLICK LEFT / RIGHT (auto-stopped at intersection)), shows a panel where two fingers flick horizontally. It triggers non-speech audio "Beacons of places from that way" and speech output with a "Description of that way / available ways." Aligned with DG1, DG2, DP1, DP3, this interaction compares cross-street alternative ways with a 180° hard stop without losing facing direction. 

The fifth row, Investigate (using SINGLE TAPS), shows a hand tapping anywhere on screen. It produces audio feedback of a "Beacon of nearest / next place" and speech explaining "What the place is about." Aligned with DG1, DP2, this allows users to step through recently passed places on demand, managing information load in dense areas.

The sixth row, Contextualize (via a DOUBLE TAP), features a panel where a finger double-taps anywhewre on screen. It triggers speech feedback giving an "Adaptive and broader overview." Aligned with DG1, DP1, DP2, it re-anchors users to known landmarks and bridges egocentric position with global spatial and non-spatial context.

The seventh row, Directional scan (using a TWO-FINGER ROTATION), is illustrated across two panels showing two fingers twisting in a circular rotating gesture. It provides audio feedback for "Beacon of place at that direction" and spoken speech naming "Name of that place." Aligned with DG1, DG2, DP2, DP4, it discovers nearby places on demand in the user’s immediate surroundings.

The eighth row, Switch (to Bird’s-eye) (executed via a TWO-FINGER PINCH), shows a single panel depicting two fingers pinching inward together. It triggers a female voice announcing "Bird’s-eye mode" along with a "path summary." Aligned with DG1, DP1, this returns the user to bird's-eye mode and summarizes the walked route to reinforce their mental spatial model.}

\end{tabular}
\end{table*}

\subsection{Walk-around Mode}
\label{sec:walkaround}

Walk-around mode is distinct from Bird's-eye in that the \textbf{current location and direction} of the user is explicitly represented (i.e., is part of the state of the system). Initial location is determined through the anchored switch from Bird's-eye mode, or a reasonable default location and bearing is automatically selected (e.g., a transit hub). 
Switching to this mode changes the voice to a male voice and triggers a contextual description grounded in the current location and facing direction, including information about \textit{the current street, heading, and nearby landmarks and POIs with their relative and cardinal directions and distances}. In this mode, the display is always oriented toward the direction of movement (ahead is up).

With a \textsc{Single-finger Hold} anywhere on the screen, the user starts to \textbf{Walk} along the current street in the current direction. As the position gradually updates, the user can hear a low-volume \textit{sound of steps} and \textit{beacons} of locations being passed by (e.g., a restaurant plays a clanking plates sound and a shop sounds like a cash register).

If the user stops walking, they can \textbf{Investigate} with a \textsc{Single Tap}, which replays the last few beacons in reverse order (one place per tap), including their \textit{beacon} and speech about \textit{what the place is}. 

As in Bird's-eye mode, a \textsc{Double Tap} anywhere on the screen causes a \textbf{Contextualize} action, which reads a \textit{general overview description}, this time contextualized by the current location and bearing.

When an intersection is reached, the walk stops and the options are verbally described (e.g., \textit{``High street follows ahead to the West; Bank Street crosses North to South''}). At this point, the user can choose to \textbf{Turn} on one of the new alternatives with one or more discrete \textsc{Single-finger Flicks} (left or right), and then walk again in that direction. 

Instead of walking, one can \textbf{Preview Ahead} with a \textsc{Two-finger Flick Up}. This plays the \textit{beacons} of places ahead and a \textit{general description} of what is ahead (combining egocentric and cardinal directions, street name, and street character). This allows the user to decide whether to proceed before changing the state of the system. Similarly, a \textsc{Two-finger Flick Left or Right} gives a \textbf{Preview} of the ways left or right of the current direction.  

Finally, at any location in the Walk-around mode (i.e., mid-street or at an intersection), the user can perform a \textbf{Directional Scan} by doing a \textsc{Two-finger Rotation} which plays \textit{beacons} and \textit{names} of the places from the pointed direction.

\subsection{Global Feature Design}
As indicated in the last column of \autoref{tab:birdseye-mode} and \autoref{tab:walkaround-mode}, features were often designed according to multiple design principles. Moreover, features are designed to work together to achieve the goals through the design principles. 

\paragraph{DP1---Bridging Multiple Reference Frames} Beyond having the two separate modes, several features contribute to connecting the two reference frames. Specifically, \textbf{Explore Walked Path} represents in an allocentric frame the route experienced in the Walk-around mode, highlighting landmarks and locations of interest from the user's actions in the other mode. Conversely, \textbf{Walk}, \textbf{Investigate} and \textbf{Contextualize}, when used in walk-around mode, explicitly mention cardinal directions and landmarks from the Bird's-eye mode. Finally, \textbf{Switch} enables quick mode changes to compare information in the two perspectives, especially when done with anchor.

\paragraph{DP2---Contextually Manage Output} Multiple features are layered to strike a balance between too much information and having to request information too often. \textbf{Switch} automatically triggers \textbf{Contextualize}, but the information provided through \textbf{Explore} and \textbf{Walk} is abstracted (i.e., beacons and tones) so that the user can get a quick overview without detail, which is provided on request through \textbf{Investigate} and \textbf{Contextualize} when appropriate. 

\paragraph{DP3---Minimize Disorientation} \textbf{Walk} and \textbf{Turn} change the state of the interface in similar ways to how people move around the physical world and can similarly result in disorientation. Being able to rely on several perspectives (DP1) might help with this, but the system also enables \textbf{Preview} on straight movement and on turns so that the user does not have to change orientation and position---and hence risk losing track---in order to gather information about the environment. Frequent references to landmarks and cardinal directions in feedback from several features also helps with this.

\paragraph{DP4---Leverage lived experience} The \textbf{Walk}, \textbf{Turn}, \textbf{Preview} and \textbf{Directional Scan} features within the Walk-around are designed to simulate ``being there'' in the physical world. The intent here is that users can leverage their experience in the real world, as well as experience the enjoyment of exploration. Additionally, the feedback provided by the information-centered features (\textbf{Explore}, \textbf{Investigate}, \textbf{Contextualize}) through the beacons and step sounds is designed to be easily interpretable as a result of this connection.

 \section{User Study}

We designed an in-person qualitative user study to examine Map\-Flâneur's potential value to the BLV community.
We set out to assess whether BLV users: a) have cognitive spatial needs not served by existing digital tools; b) can interact with multiple perspective frames effectively and naturally; and, c) can access spatial and non-spatial information effectively through \mapflaneur's audio-tactile UI. We favoured a mainly qualitative approach for initial evaluation because it is better suited to capture the subjective aspects that were central to the design (DG2).

\subsection{Participants}

Through community relationships, accessibility-focused social media and snowball sampling we recruited 22 adult participants who self-identify as blind or having low vision (\autoref{tab:participant_profiles}). Inclusion criteria required comfort using touchscreens and the capacity to provide informed consent; individuals with uncorrected hearing loss were excluded due to the prototype’s reliance on audio feedback. We obtained prior IRB permission. Participants received CAD\$40 compensation for a single individual session lasting 90--120 minutes.

\begin{table*}[htp!]
\centering
\caption{Participant Demographics and Technical Profiles}
\label{tab:participant_profiles}
\resizebox{\textwidth}{!}{\begin{tabular}{|c|c|p{1.5cm}|p{1.8cm}|p{2cm}|p{2cm}|p{1.5cm}|p{3cm}|p{1.8cm}|p{3cm}|}
\hline
\textbf{P\#} & \textbf{Age} & \textbf{Gender} & \textbf{Educational Background} & \textbf{Professional Background} & \textbf{Visual Ability} & \textbf{Onset of Vision Loss} & \textbf{Assistive Technology} & \textbf{Touchscreen Proficiency (1-5)} & \textbf{Map Tools} \\ \hline
P1 & 52 & Female & Post-secondary & Executive director & Totally blind & Birth & JAWS, VoiceOver, White Cane, Braille & 5 & None \\ \hline
P2 & 67 & Male & Post-secondary & Banking, assistive technology & Legally blind & Childhood & Screen-readers, meta glasses & 4.5 & GoodMaps, WayMap, VoiceVista, Accessibuild \\ \hline
P3 & 49 & Female & Post-secondary & Administration/supervisory & Legally blind & Age 21 & Magnifiers, large screens/print, extra keyboard & 3 & Apple Maps, Google Maps \\ \hline
P4 & 38 & Female & Post-secondary & Program coordinator & Legally blind & Birth & VoiceOver iOS, JAWS, Braille & 5 & None \\ \hline
P5 & 65 & Female & Grade 12 / upgrading courses & Program coordinator & Totally blind & 1991 & Screen-reader, some Braille & 5 & None \\ \hline
P6 & 57 & Male & Post-secondary & Administration; accessibility consulting & Legally blind & Birth & Screen reader, braille display, white cane/guide dog & 5 & Google Maps, Apple Maps \\ \hline
P7 & 40 & Male & Post-secondary & Project coordinator & Totally blind & Fluctuated throughout life & VoiceOver, JAWS, cane, guide dog, BeMyEyesAI & 5 & Apple Maps, Google Maps, SoundScape \\ \hline
P8 & 47 & Female & Post-secondary & Receptionist & Totally blind & Age 8 & iPhone/iPad VoiceOver, PC JAWS, Apple Watch & 5 & Apple Maps, Microsoft SoundScape \\ \hline
P9 & 71 & Male & Post-secondary & Financial consultant & Totally blind & 1975 & JAWS (desktop), VoiceOver (iPhone) & 3.5 & Google Maps \\ \hline
P10 & 59 & Female & Post-secondary & Previously musician; Manager & Legally blind & Birth & Screen-readers, meta glasses & 4 & Apple Maps, Google Maps, SoundScape, GoodMaps Explorer, AIRA \\ \hline
P11 & 43 & Male & Post-secondary & Assistive technology specialist & Totally blind & Birth & Screen-readers, meta glasses & 5 & Navigon GPS, GoodMaps, SoundScape \\ \hline
P12 & 35 & Female & Post-secondary & Government employee & Totally blind  & Birth & Screen reader (laptop/phone), braille display & 3 & Google Maps (GPS navigation) \\ \hline
P13 & 46 & Male & Post-secondary & Program manager & Totally blind & Age 20 & Screen-readers, meta glasses & 4 & AI descriptions; infrequent GoodMaps/SoundScape use \\ \hline
P14 & 57 & Female & Post-secondary & Former modelling business; entrepreneur & Legally blind; deafblind with hearing aids & 1992 & VoiceOver, magnification & 3.5 & Apple Maps \\ \hline
P15 & 58 & Male & Diploma & Client scout & Legally blind & 1993-1996 & NVDA, double magnifier, VoiceOver & 5 & Used physical/digital maps when sighted; no maps post-sight loss \\ \hline
P16 & 31 & Male & Post-secondary & Accessible tech program lead & Legally blind & Age 21 & VoiceOver, JAWS & 5 & Apple Maps (transit/navigation while traveling) \\ \hline
P17 & 48 & Male & Post-secondary & Program facilitator & Legally blind & 2003 & JAWS (laptop), VoiceOver (iPhone/iPad) & 4.5 & Google Maps, Apple Maps \\ \hline
P18 & 30 & Female & Post-secondary & Data scientist & Legally blind (fluctuating vision) & Birth & Screen readers, magnification, XR glasses & 4 & Google Maps \\ \hline
P19 & 61 & Male & Post-secondary & Legal profession & Legally blind & Birth & Screen magnifiers, text-only screens & 4.5 & Google or Apple Maps \\ \hline
P20 & 19 & Female & Post-secondary & Athlete; Musician & Totally blind & Birth & VoiceOver, JAWS/NVDA, BrailleSense 6 & 5 & Google Maps, Lazarillo \\ \hline
P21 & 34 & Male & Post-secondary & Former chef; Design engineer & Legally blind & Age 7 & Screen readers, Freedom Scientific magnifiers, Brailler, white cane, Narrator/TalkBack & 4.5 & Google Maps, Lazarillo \\ \hline
P22 & 49 & Non-binary (transgender) & High school & Accessibility consultant & Totally blind & Childhood & ChatGPT, meta glasses NVDA, VoiceOver & 4 & BlindSquare \\ \hline
\end{tabular}}
\end{table*}

\subsection{Apparatus}

\mapflaneur was hosted on an iPad Air (11-inch)
resting flat on a table. The outer perimeter of the
screen is bounded by tactile masking tape to prevent accidental drift of users' fingers off the touchscreen. 
Sessions took place in participant-chosen accessible locations (e.g., private residences). We recorded the iPad screen, audio of the interviews and think-aloud protocol, and video of their hand gestures. 

\subsection{Study Procedure} 

The study 
had four parts. Details and interview questions are in \autoref{app:study}.

\subsubsection{Preamble Interview and Demographics (Part I)}

The researcher first outlined the study’s purpose, obtained consent and administered demographic questions. 
This also established each participant’s baseline familiarity with assistive technologies and digital mapping tools.
Following, a semi-structured interview explored participants’ lived experience with spatial learning, probing their strategies for learning unfamiliar environments, awareness of mental model construction, situations where spatial understanding becomes overwhelming, and pain points with existing map applications. 

\subsubsection{Tutorial and Exercises (Part II)}

Participants tried the prototype’s core interaction techniques through hands-on demonstration. 
To ensure equal grounding, training used a small map from a highly structured, grid-based town in the UK called Winchelsea.
The researcher 
guided participants through structured exercises: querying landmarks, exploring allocentric layouts, switching to egocentric street-level navigation, previewing intersection options, and reviewing travelled paths. After each instructional block, participants performed small exercises (e.g., locating a specific POI).
This hands-on tutorial had five sequential blocks: Initial Bird's-eye Mode, Perspective Transition, Walk-around Mode, Intersection Navigation, and Path Retracing.

\subsubsection{Free Exploration (Part III)}

Participants independently explored an unfamiliar urban environment from a predefined list of cities without interruption for 20 to 25 minutes, as if they were a tourist. The experimenter asked them to think aloud when possible.

\subsubsection{Debrief Interview (Part IV)} 
This semi-structured interview collected verbal descriptions of the explored neighbourhood's layout and queried the participant's ability to form a coherent mental map through a set of questions related to spatial cognition. It also recorded preference for holistic vs.\ sequential navigation, effectiveness of perspective-switching; 
system usability (audio feedback pacing/organization, gesture intuitiveness, cognitive load, control discoverability); 
real-world utility (pre-trip planning value, confidence or safety benefits, comparative advantage over current assistive tools); and 
design preferences (liked or disliked features, requested modifications).

\subsection{Data Collection and Analysis}\label{sec:datacollectionanalysis}

In total, we collected and transcribed 39 hours of video recordings of the study sessions which we analyzed with a 
reflexive thematic analysis process~\cite{braun2022thematic}. We developed a comprehensive preliminary codebook prior to initial analysis so that we could compare our a priori assumptions with the final analysis outcomes. The preliminary codebook considered categories such as: past navigation experiences, mental model construction (egocentric vs.\ allocentric), sensory compensation strategies, cognitive trade-offs, system usability friction points, information filtering behaviours and cross-perspective integration patterns.

The first author then independently open-coded~\cite{Adams_Lunt_Cairns_2008} three divergent transcripts representing varying levels of vision loss and spatial exploration strategies. This showed that several codes from the preliminary codebook were redundant or too granular and revealed or refined underrepresented themes related to spontaneous exploration, auditory cue interpretation, and route verification. 
Consequently, we transitioned to a hybrid open-deductive coding approach. Through weekly peer debriefings with our research collaborators, we iteratively refined the codebook. 
Discrepancies among the team were resolved through consensus meetings, where we provided rationale for code inclusion or exclusion and further discussed the themes~\cite{spall1998peer}. 
This iterative process ensured that our findings remained grounded in participant experiences while maintaining analytical coherence suitable for our evaluation objectives. 
Once the codebook was established, the first author proceeded to code the remaining transcripts.

The final codebook consists of 54 codes (included in the Supplementary Materials). The coding process yielded five cohesive themes~\cite{charmaz2006constructing}: 1) mental model integration and spatial cognition; 2) information structuring and management; 3) immersion and contextual grounding; 4) exploratory agency and autonomy; and 5) confidence and less uncertainty. They map to the headings in the Study Findings Section. 

Additionally, we conducted a targeted evaluation of the spatial recall data collected during Part IV to assess whether \mapflaneur supported the construction of spatial mental models. We coded participants' utterances based on the landmark-route-survey ontology~\cite{Siegel_White_1975, Ishikawa_Montello_2006}. 
We identified explicit references to: a) specific landmarks or streets; b) connections or routes between areas; c) directional attributes of paths; d) positional attributes of locations; e) spatial relations between landmarks or routes; and f) overarching shapes of routes or areas. 
a) reflects baseline landmark recall, b–c) capture sequential route knowledge, and d–f) indicate higher-order survey knowledge. 
Finally, we verified each statement against the map data, classifying each as correct (falsifiable and accurate), incorrect (factually wrong), or neutral (insufficiently detailed to verify). 

 \section{Study Findings}
\label{sec:results}
We describe first the participants' experiences with the state of the art. These were collected before they had any knowledge of \mapflaneur, hence they validate the need for the system. The remaining five subsections describe aspects of their experience with \mapflaneur.

\subsection{Pre-Interview Findings: Existing Experiences and Challenges}

When asked about map UIs that they currently know or use, many participants (\textit{n}=20) remarked that existing digital map UIs often focus on providing BLV users with turn-by-turn directions for wayfinding that are rigid and offer no broader context. P21 noted this \textit{“creates a sense of suffocation”}.
Many participants (\textit{n}=18) also complained that it was difficult to gain a \textit{``broader spatial awareness [... of] the layout of the land and how the different neighbourhoods or areas are connected, what flows into what"} (P17) or a \textit{``cognitive grasp of your surroundings"} (P2).
They are stuck in a cycle where \textit{``all you can do is just try to regurgitate the route that was told to you"} (P7). 

Lack of a strong spatial understanding contributes to anxiety, especially in unfamiliar areas (\textit{n}=16). P19 recalled a real world experience where they: \textit{``got turned around and lost [...] It caused a lot of anxiety [... without] the mental reassurance."}
To work around this issue participants resorted to juggling multi-application workflows (\textit{n}=9): P6 outlined the hassle of running multiple apps just to get \textit{``more precise [...] blindness-specific friendly directions,"} leading P10 to plead, \textit{``What we’re looking for is one app that does it all.” }

When tools fail, participants often depend on sighted helpers (\textit{n}=19) who can be very unhelpful: \textit{``people just say `it's over there' ''} (P21; consistent with~\cite{Engel_Muller_Constantinescu_Loitsch_Petrausch_Weber_Stiefelhagen_2020, Quinones_Greene_Yang_Newman_2011}). P19 described using a map just to find the general area of a park, but then having to leave it to companions to actually \textit{``walk there with me."} 

All participants agreed they need maps that help them build a strong mental model or mental map, which brings \textit{“a sense of being at home in your environment”} (P10). P22 elaborated that a mental map gives you a firm grip on reality: \textit{``I know where I am; I know where the church is [...] So I get a feel that I can do something independently [... with] reassurance that you are somewhere, you know where you are, you’re safe."} This understanding gives users the freedom to explore spontaneously, rather than just marching from point A to point B (\textit{n}=9). Having a strong spatial model motivates users to \textit{``go out more"} (P15) and \textit{``wander around and figure it out myself"} (P20). 
Furthermore, participants emphasized the potential value of pre-trip map previews for building these mental models (\textit{n}=20; consistent with~\cite{Aziz_Stockman_Stewart_2022, Ivanchev_Zinke_Lucke_2014}):  P22 explained that map preparation \textit{``would give me a chance to [...] build up the [...] picture of the space in my head [...] before I get there.''} 
However, as maps add these features, they must be careful because excessive detail can cause information overload (\textit{n}=8). 
P1 cautioned that maps can quickly become \textit{``too complex"}, and P13 stressed the need to actively filter out non-essential details to prevent their mental map from becoming cluttered.

\subsection{Spatial Cognition (Mental Models)} \label{sec:spatialcognition}
DG1 is centered around supporting mental model formation. Our classification of the participant map descriptions (\autoref{sec:datacollectionanalysis}) yielded a substantial number of spatial statements (see \autoref{tab:spatial_statement_results}). While landmark naming (a) accounted for 22.4\% of statements, 28.5\% reflected route knowledge (b-c) and 49.1\% demonstrated higher-order survey knowledge (d-f). Although there is large variance between participants, we observed a high proportion of statement of types b) and above (e.g., \textit{``I know that McLeod Trail goes north [...] I can decide to go this way [or] come down that street [...] start going to the arts district to check it out [...] and then afterwards I had to compensate for going west by going up''} [P7]), which we take as evidence that participants engaged actively with spatial mental model construction, making a relatively small number of mistakes (2.7\%).

Further analysis of observations and debrief interviews reveals \emph{how} participants achieved this understanding: combining perspectives, through spatial framing and chunking strategies, and by leveraging embodied touch, previewing, and path-retracing features.

\begin{table*}[htbp]
\centering
\caption{Participant map choices and counts of spatial statements categorized in a) landmarks or streets, b) connections or paths, c) path directions, d) positional attributes, e) spatial relation, and f) shapes of route or area. They are either spatially correct, neutral, or incorrect. }
\label{tab:spatial_statement_results}
\begin{tabular}{|l|l|c c c c c c|c c c|c|}
\hline
\textbf{P\#} & \textbf{Map Chosen} & \textbf{a} & \textbf{b} & \textbf{c} & \textbf{d} & \textbf{e} & \textbf{f} & \textbf{Correct} & \textbf{Neutral} & \textbf{Incorrect} & \textbf{Total Statements} \\ \hline
P1 & Chinatown, Singapore & 6 & 4 & 1 & 7 & 4 & 5 & 18 & 8 & 1 & 27 \\ 
P2 & Chinatown, Singapore & 3 & 5 & 2 & 3 & 3 & 4 & 16 & 3 & 1 & 20 \\ 
P3 & Mount Gambier, Australia & 4 & 1 & 1 & 2 & 3 & 2 & 7 & 6 & 0 & 13 \\ 
P4 & Calgary, Canada & 2 & 1 & 0 & 3 & 4 & 3 & 10 & 2 & 1 & 13 \\ 
P5 & St Andrews, UK & 3 & 6 & 5 & 6 & 6 & 1 & 22 & 5 & 0 & 27 \\ 
P6 & St Andrews, UK & 5 & 2 & 0 & 6 & 3 & 3 & 13 & 5 & 1 & 19 \\ 
P7 & Calgary, Canada & 5 & 9 & 5 & 4 & 2 & 2 & 16 & 10 & 1 & 27 \\ 
P8 & St Andrews, UK & 2 & 2 & 4 & 1 & 4 & 1 & 6 & 8 & 0 & 14 \\ 
P9 & Chinatown, Singapore & 9 & 2 & 2 & 5 & 4 & 2 & 9 & 15 & 0 & 24 \\ 
P10 & Chinatown, Singapore & 3 & 3 & 4 & 5 & 4 & 2 & 19 & 2 & 0 & 21 \\ 
P11 & Mount Gambier, Australia & 0 & 0 & 4 & 3 & 2 & 0 & 5 & 3 & 1 & 9 \\ 
P12 & Chinatown, Singapore & 5 & 4 & 2 & 4 & 2 & 2 & 12 & 5 & 2 & 19 \\ 
P13 & Calgary, Canada & 8 & 4 & 2 & 6 & 2 & 2 & 17 & 7 & 0 & 24 \\ 
P14 & Chinatown, Singapore & 3 & 3 & 1 & 2 & 2 & 1 & 5 & 7 & 0 & 12 \\ 
P15 & Chinatown, Singapore & 3 & 3 & 3 & 3 & 4 & 1 & 14 & 3 & 0 & 17 \\ 
P16 & Calgary, Canada & 5 & 2 & 2 & 4 & 5 & 1 & 15 & 3 & 1 & 19 \\ 
P17 & Chinatown, Singapore & 7 & 3 & 4 & 6 & 3 & 2 & 19 & 4 & 2 & 25 \\ 
P18 & Chinatown, Singapore & 5 & 3 & 3 & 3 & 3 & 4 & 14 & 7 & 0 & 21 \\ 
P19 & Chinatown, Singapore & 2 & 2 & 2 & 4 & 2 & 1 & 8 & 5 & 0 & 13 \\ 
P20 & Chinatown, Singapore & 2 & 3 & 2 & 4 & 2 & 2 & 12 & 3 & 0 & 15 \\ 
P21 & Chinatown, Singapore & 9 & 3 & 2 & 3 & 2 & 2 & 21 & 0 & 0 & 21 \\ 
P22 & Mount Gambier, Australia & 7 & 5 & 4 & 9 & 9 & 4 & 35 & 2 & 1 & 38 \\ \hline
Total & & 98&70&55&93&75&47&313&113&12&438 \\ \hline
\end{tabular}
\end{table*}

\subsubsection{Combining Allocentric and Egocentric Perspectives}

16 participants first used the bird's-eye mode to localize points of interest and for an overview. \textit{``The bird's eye view, it's like a map so you can actually you know get a visual orientation of a place and then when you do the walk-around view it's like you're actually there walking around.''} (P15) and  \textit{``I would explore the bird's-eye view first. Just to kind of know the layout. Then I would start just walking.''} (P4). 
P2 noted that the bird's-eye view \textit{``makes cognitive sense to me, of how things are spatially laid out,''} while P19 found its psychological value, \textit{``using it just to reassure myself as to the general situation.''} 
Nevertheless, we did observe six participants bypassing this initial top-down scanning altogether, immediately switching into walk-around mode from a transit hub or landmark. P13, a route-oriented navigator, explained the abstract top-down layout is \textit{``a little bit overwhelming.''}
Each perspective is not constrained to specific functions, since several participants leveraged street-level walking as their primary mechanism to assemble a global overview (route-to-survey progression). P9 methodically walked sequential blocks to gauge street geometry and then attempted survey integration and P4 noted that grounding the space through walk-around made the other view interpretable: \textit{``I felt [the walk-around] was more reality even though it was virtual [...] then going back to the bird's-eye view to [map out the surrounding layout]''}.

17 participants reported that the system supported their ability to build mental maps by effectively combining the two perspectives; 14 explicitly remarked that both views are complementary and best used together: \textit{``the bird's eye view gives you a general layout, but the walk around mode gets you a feel for what's really on the ground,''} (P17); \textit{``[without the bird's-eye, you] wouldn't have the sense of the whole place''} (P22). P15 located points in bird's-eye and then switched to walk-around to see \textit{``what else is out there,''} while P21 praised the ability to \textit{``zoom back out and just go completely somewhere else.''} P22 summarized that they \textit{``understand the whole area from the bird's eye point of view and use the walking view for the quality of the street, the shape of the shops, the height of the buildings.''} 
P20 added that \textit{``the walk-around mode really allows you to build a spatial model that is relative to you in a way that other maps don't.''} 
P17 found combining the views \textit{``adds to the spatial awareness''} to \textit{``form a picture in your mind''}. P20 noted that it helps \textit{``make your mental map line up with what the actual thing looks like,''} and P12 described \textit{``trying to construct that mental map''} by \textit{``tracing''} in bird-eye and adding granular details in walk-around. P18 found the bird's-eye mode a safeguard for disorientation in the walk-around mode: \textit{“[If] I'm lost, I know I can always zoom out [from walk-around] and then retrace and get my bearings [in bird's-eye].''}
When successful, participants were able to attribute value to the mental map. For instance P10 described her ability to plan based on her perceived mental model: \textit{``knowing that two streets over, it's that street; and to get there, I would need to go right... so having a sense of where I am relative to other landmarks near and far."} She also remembered a dense touristy area from the bird's-eye mode and in walk-around mode, she realized: \textit{``if I continued on in the path that I had taken, it would have gotten even more dense and busy."}
Similarly, P17 showed evidence of awareness of the value of their spatial model: \textit{``if you knew you were gonna be able to access that train station, you would know that you would need to walk to the southeast to go to a visit towards the mosque." }

Notwithstanding the value of dual views, participants also recognized the cognitive effort of switching between views (\textit{n}=13; confirms~\cite{Afonso-Jaco_Adam_Katz_2024, Iachini_Ruggiero_Ruotolo_2014, Martolini_Cappagli_Luparia_Signorini_Gori_2020, Pasqualotto_Spiller_Jansari_Proulx_2013}). P2 explained that the \textit{``mental leap''} makes it hard to \textit{``keep track of where everything's lined''} because the orientation is \textit{``constantly changing.''} This forced users like P11 to use mental workarounds, reminding themselves to \textit{``rotate it''} and \textit{``mentally creating that picture.''} Some participants associate the value of the multi-perspective approach to the additional effort, such as P10 who argued that the \textit{``final step of going back [to bird's-eye mode] and reinforcing your memory,"} gave her a \textit{``confirmation of my sense of where I started versus where I went."  }

\subsubsection{Spatial Cognition Strategies}
The system was flexible enough to support a range of different spatial strategies which 11 participants made explicit. 
P2 and P17's orientation relied on compass points with P2 viewing wayfinding as \textit{``railroad tracks, north, south, east, west.''} 
On the contrary, P3, P11, P19, and P20 found cardinal directions confusing; P20 prefers directions that are \textit{``relative to me,"} and P19 relies on \textit{``proximity and [...] general direction."}
P4, P17 and P22 mentioned using both views together in a mixture of both approaches, reminiscent of the view-integration value reported in the previous section.

Beyond sense of direction, 11 participants explicitly described breaking down large maps into easier-to-handle pieces to organize the space in their minds. Many started by finding the edges, with P7 \textit{``establishing a perimeter"} before moving inwards. 
Several participants used grids, like P10 who took it \textit{``quadrant by quadrant"} and P2 who had mentally \textit{``broken [the surface] into a grid [...] where it sort of comes together and makes cognitive sense to me of how things are spatially laid out."} 
Another common approach was exploring one city block at a time; P2 would \textit{``walk around a block"} to learn it before expanding outward.
Some used streets to group nearby places together, like P12, who tracked locations by \textit{``knowing what street they are on at least"} while other built spatial understanding based on cues and memory. For instance, \textit{``I count my steps from here to get to the corner,"} (P5) and P18 \textit{``memorized turns and the vibes of the distance"} instead of exact measurements. 
Keeping track of major landmarks (e.g., P15 knowing a temple is nearby even when walking in the opposite direction) also helped anchor the exploration experience.

As expected, denser and more organic maps like Singapore's Chinatown did create challenges in aligning cardinal directions with angled and disconnected streets (P2, P14, P18, P20). In visual maps, density is often addressed by scaling, which some participants found difficult. P10 noted, \textit{``I discovered certainly the density of the area [... but] as far as I can tell, I don't really know what the scale of the map is."}
They also struggled to match finger movements to distances: \textit{``I moved my finger a couple inches here. I don't know what that translates into in the actual place."} (P19) and \textit{``[The bird's-eye mode] shrinks the path [...] It seemed long [in walk-around mode...]"} (P12).
Measurements might not help users feel the distance: \textit{``I don't know what 200 meters actually means [...] it doesn't do anything for me."} (P4). 
Nevertheless, participants compensated for these limitations by devising embodied heuristics such as grounding distance in walk-around hold-to-walk durations with rhythmic audio footsteps, and sequential units such as city blocks and storefronts (P5, P9, P15, P16, P21, P22). 
Moreover, switching back to bird's-eye mode to retrace their exploration path helped contextualize the relations in scale, as P22 realized: \textit{``My path is actually fairly small"} compared to the broader map.

\subsubsection{Spatial Cognition through Other Features}
15 participants explained that moving their finger on the screen acts as a physical reference of where things are relative to the user, which helps \textit{``give me a sense of direction''} (P21) and build a mental picture of directions and distances. 
P18 elaborated that this creates a \textit{``tactile sense,''} adding that it is like \textit{``a visual form of motion. The motion gives a sense of the physical.''} 
P15 also commented on swipes in walk-around mode: \textit{“when you're swiping right or to the left [...] it gives you that kind of reinforcement.''}
P12 explained the cognitive construction during interaction: \textit{“I guess with the bird['s-eye], because I was already tracing my finger around, I was trying to construct that mental map in my mind as I was doing that.''}
21 participants noted that the preview feature lets them look ahead to what is down a street without having to virtually walk there first. 
People can \textit{``preempt that [...] ahead of time''} (P3) to make informed choices. For instance, P15 realized they could avoid difficult routes safely, stating, \textit{``I now know I don't want to go down that street. There's a lot of traffic and no sidewalk.''} Ultimately, it saves time and effort, as P18 noted they could get a sense of a street \textit{``just straight there''} without having to \textit{``walk down the whole street.''}

18 participants explicitly identified or re-encountered previously visited landmarks, through three primary mechanisms: the spatial description of the path providing structural anchors (\textit{n}=15), recognizing dynamic earcons while tracing (\textit{n}=12), or via second-finger split-tap investigating and probing on the path (\textit{n}=9). 
Recognizing previously explored places helped them enhance their spatial memory (\textit{n}=7). When places from the walk-around mode show up on the bird's-eye map, users verify their understanding of walks. For example, P15 describes how seeing passed points of interest on the map helps confirm \textit{``this is where I was''} and \textit{``cements"} the route in their mind. 

Tracing over a route explored from the walk-around mode in bird's-eye mode also helped connect the step-by-step walk to the bigger picture (\textit{n}=21) with \textit{``the overall shape''} (P22) of the journey, and allowed P2 to check \textit{``whether I've just gone in a circle or whether I've gone up to the northeast,''} helping \textit{``make your mental map line up with what the actual thing looks like''} (P20). 
However, tracing a complex path introduced interaction challenges; 12 participants experienced off-path interruptions when moving their finger slightly away to investigate landmarks, triggering system feedback aiming to guide them back on path but cutting off information about the landmarks. 
Six participants pointed out that while tracing a complex path can be hard, practicing through the struggle is still highly beneficial. P10 acknowledged that \textit{``there's definitely a learning curve here,''} but even when making mistakes, the active process forces users to learn and adapt, as P6 explained: \textit{``that gave a better sense of where that was in relation to everything else on the map as well too. When we did this, I didn't realize the area I chose until we were in bird-eye mode was basically down to the far south of the map.''}

\subsection{Information Structuring and Management}
\label{sec:infomanagement}
Participants appreciated the system's information output consistency across modes. They learned how to reinvoke the information: \textit{``if you tap once you're gonna get a description; you tap twice, you're gonna get a broader description''} (P5). 
Six participants explicitly appreciated how the system dynamically updates spatial descriptions based on their location in the walk-around mode.
15 participants emphasized the benefits of the reminder spatial information snippets that the system interleaves (e.g., current location or relative/cardinal facing direction). P15 explained: \textit{“with the audio letting you know where you are and how far it is to the next thing [...] I was able to build a mental picture of it.'' }
Real-time feedback allowed users to self-correct during navigation; P11 noted: \textit{“Sometimes I'm thinking I'm walking in the right direction, and sometimes I'm not. Until I have to look [...] and tell me what's ahead of me or behind me, then I know which way to go back towards.''}

The system helps users filter information to consume it at their own pace. P20 explained: \textit{“there's all these different [locations]. I can listen for the plate [sound] or [other sounds...] then I can kind of choose what of those things I'm more interested in and tap on that. It allows me to kind of like skimming through like street signs as you're walking down the road [...] I can know that these things are around while also just not wanting to [precisely move] to them.''}

\subsection{Immersion and Engagement}

Participants noted that the system went beyond functional utility and introduced a sense of immersion and adventure. 
13 participants explicitly commented on how the walk-around mode simulated walking through a physical environment, 
and the contextual information about locations (e.g., shop names) helped them ground and strengthen their spatial understanding (\textit{n}=10). 
Participants used such details as landmarks 
but non-spatial landmark information also allowed for spontaneous choices and better travel planning. P14 pointed out that standard apps make you miss opportunities, whereas \mapflaneur let them discover an ice cream shop to stop at along their route. 
Furthermore, this supported deeper exploration. P10 enjoyed discovering unexpected cultural spots. 
P8 stressed that knowing what a location is matters just as much as its name.

Other than landmarks, spatially contextualized information about the streets was valued. P10 stressed that knowing about traffic and pedestrian-friendliness is \textit{``very important,"} while P22 appreciated getting a \textit{``grittier sense"} of the sidewalk's physical characteristics. 
P4 also valued knowing beforehand whether an area was heavily industrial or lacked paved paths, such as needing to walk on grass in a medieval town. 

Beyond practical safety, participants enjoyed experiencing the aesthetic atmosphere and character of an area (\textit{n}=8). 
P20 explained that learning about visual facades gave them the \textit{``general vibe"} of a location. Hearing descriptions of \textit{``Georgian houses"} (P1), \textit{``historic stone cottages"} (P10), and a \textit{``peaceful village vibe"} (P14, P18) allowed them to connect with the charm and mood of the streets around them.

Participants found the system's auditory cues (e.g., plate sounds to indicate a restaurant) distinctly meaningful and made the experience engaging (\textit{n}=13). For example, P1 highlighted the system's audio \textit{``brought it to life"}.
These earcons were 
also a \textit{``very quick cue"} (P21) to skim a street without having to listen to every single word, allowing users to quickly gauge the density of an area (P10) and scan for specific categories.

\subsection{Discovery, Agency and Goal-less Exploration}

19 participants emphasized how the system provided a sense of open exploration and self-directed goal setting. 
P20 contrasted \mapflaneur with existing maps, noting that other maps are often \textit{``super boring"} without the ability to look around and spontaneously discover a \textit{``neat restaurant."} 
Instead of being forced down a predetermined route, participants previewed areas to make informed choices. As P12 and P9 pointed out, the preview feature lets you figure out if a street is actually worth your time, granting users \textit{``agency in how you get there"} (P7). 
This flexibility allowed participants to define their own unique journeys; for example, P15 valued the ability to \textit{``move away from the crowd"} to find non-touristy areas and experience true "self-discovery." 
P22 similarly felt a \textit{``sense of discovery,"} while P21 described the system as bringing a \textit{``sense of wonder,"} likening its flexibility to opening a door to \textit{``bring the breeze in"} 
and how it provides \textit{``freedom of deciding where I want to go"} (P6).

Some participants described approaching the system with no predefined goals (\textit{n}=10), engaging in curiosity-driven exploration. P22 \textit{``definitely enjoyed the open mind aspect,"} getting delightfully distracted by various streets of different nature. 
This goal-free wandering allowed people to organically stumble upon interesting locations
and find paths between \textit{``cool things"} (P20), sometimes adjusting their goals on the fly based on real-time feedback (\textit{n}=10).

This does not mean the guidance is not structured meaningfully, giving people aimless freedom; 19 participants highlighted how it provides reassuring spatial guidance without the rigidness of standard turn-by-turn directions. 
Participants found it struck a good balance: it focused on \textit{``spatial understanding"} rather than just moving people from point A to B (P2), allowing them to get \textit{``more structure if you want it"} (P1) while preserving their independence.

\subsection{More Confidence, Autonomy, Independence and Less Anxiety}

The system helped users feel safe and less uncertain when understanding new spaces (\textit{n}=6): 
it \textit{``allows me to be able to see a city without actually having to go to that city and give me the confidence to want to even go to that city''} (P15). 
Participants also appreciated the ability to explore and plan a trip before physically going out (\textit{n}=10): \textit{``almost pre-game yourself; take the proverbial swig of [a place] before you start"} (P21). 
The street infrastructure output also helped people to make more informed choices (\textit{n}=7). P15 said, \textit{``It tells me if there's a sidewalk, if there's not a sidewalk, if it's a busy road, that to me is like gold."}
P10 compared it to how sighted people look around: \textit{``It's the same as if you're walking around on the street and you just kind of take a glance over [...] knowing if it's a busy street or not a busy street."} 

P7 broke down how \mapflaneur replaces old, difficult methods of route learning: 
\textit{``It is a lot of work to build up your list of [route steps], then build up the map and then build up the direction [...] It takes months [...] Here you get all of them all simultaneously.''}

Overall, the system was able to provide participants with a sense of personal autonomy and independence (\textit{n}=9). 
P14 valued not needing a sighted guide and P20 noted that map instructions in legacy applications would \textit{``force your hand''} but \mapflaneur means \textit{``you look at a map, you decide,''} enabling agency over their decisions without feeling forced. 
P13 valued the ability to \textit{``explore on my own''}, and P17 described this as gaining \textit{``a little virtual independence.''}

 \section{Discussion}
In this section we first interpret the results from \autoref{sec:results} in light of the design principles from \autoref{sec:design} to assess whether we achieved the research goals stated in the introduction. Then we connect what we learned to previous literature and attempt to generalize lessons learned beyond the specific interface of \mapflaneur. Finally, we address the limitations of the current design and the methodology of the assessment.

\subsection{\mapflaneur Addresses and Meets Real Needs}
Participant answers from the pre-interview, which were collected before participants knew about \mapflaneur, show evidence that the design goals that we set out to achieve correspond to real needs from the community. More specifically, participants readily brought up---unprompted---that the tools that they use are often not conducive to the development of spatial awareness (DG1: supporting holistic spatial mental models) and that they often feel constrained by applications that might focus too much on taking them from A to B, without much joy or serendipity (DG2: enabling unconstrained, enjoyable exploration). We speculate that this is partly because many spatial interfaces for BLV users (or adapted) are focused on in-situ use and guidance. Hence our design addresses an under-explored gap in supported activities, a domain that only a few existing pieces of work have tackled (e.g., \cite{Aziz_Stockman_Stewart_2022} and \cite{Ivanchev_Zinke_Lucke_2014} address pre-trip preparation and \cite{Connors_Chrastil_Sánchez_Merabet_2014} and \cite{Lahav_Schloerb_Kumar_Srinivasan_2011} are designed to teach spatial orientation). We also provide confirmatory interview evidence to Dey et al.'s findings about the shortcomings of the current landscape of turn-by-turn map applications for BLV users~\cite{Dey_Karahalios_Fu_2018}.

Our design process, combining literature review, iterative design with members of the community and our own previous experience, led us to prioritize design principles that a majority of participants identified as properties of the interface. Specifically, participants valued the multi-perspective approach (DP1: bridging multiple reference frames) as a helpful way to build richer spatial understanding, despite the additional cognitive effort involved. 
This involved several design rounds of trial and error and a conscious effort to introduce references that would be recognizable across the two perspectives while ameliorating the costs of having to combine multiple perspectives (DP3: minimizing disorientation). Our design is, to our knowledge, the first to explicitly connect the egocentric and allocentric perspectives in such intentional way, which is partly enabled by newly available GenAI capabilities.

Notably, we did not observe a rigid separation of functions across views: while bird's-eye mode naturally supported macro-structuring and walk-around mode supported street-level assessment, many used walk-around mode to assemble overviews and bird's-eye mode to obtain detail. Overview-first, then details-on-demand~\cite{Zhao_Plaisant_Shneiderman_Lazar_2008} is valid for many, but our observations suggest that order might often need to be flexible and that there is not a strict correspondence between overview-allocentric and detail-egocentric. We are the first to highlight this opportunity explicitly in the context of a spatial interface design.

An orthogonal challenge was managing the main output mechanism (the audio channel---addressed by DP2: contextually managing output). On one side, we know that it is easy to overwhelm users with verbal information~\cite{Walker_Lindsay_Nance_Nakano_Palladino_Dingler_Jeon_2013}. On the other, the information processing capacity in the BLV community is highly variable~\cite{Schinazi_Thrash_Chebat_2016}. DG2 meant that we needed to enrich the output to convey other aspects and ``vibes'' of the represented spaces which, in turn, would allow \mapflaneur to connect with the user's lived experience (DP4: leveraging lived experience). We achieved a reasonable balance through iteration, finally settling on a combination of sound output layering (earcons for quick awareness, and different levels of detail in the voice descriptions) and judicious use of gestures for interaction that allow the user to remain in control. MLLMs were instrumental in managing information, since they make it possible to customize verbal output and synthesize relevant contextual information. 

\subsection{\mapflaneur and Other Maps}\label{sec:competitors}
We found it surprising that most designs in the literature do not consider multiple perspectives (with notable exceptions~\cite{AbdHamid_Edwards_2013, Kaklanis_Votis_Tzovaras_2013a, Kaklanis_Votis_Tzovaras_2013b, Manzoni_Mascetti_Ahmetovic_Crabb_Coughlan_2025}), since existing spatial perception knowledge seems clear about the value of integrating different types of spatial information~\cite{Ottink_Buimer_VanRaalte_Doeller_VanDerGeest_VanWezel_2022, Giudice_Guenther_Jensen_Haase_2020, Bleau_vanAcker_Martiniello_Nemargut_Ptito_2023}.
As participants P2, P11, P16-18, and P21-22 recognized, noticing apparent discrepancies between one's understanding through the two perspectives might be precisely what solidifies the model (this is consistent with multi-representational theories of learning~\cite{Parnafes_Disessa_2004, Binks_Toniolo_Nacenta_2022, PhysRev}).

Many participants (P6, P8, P12, P14-16 and P22) also commented, after having experienced \mapflaneur, how it helps them beyond mainstream navigation apps (Google Maps, Apple Maps) and specialized BLV tools (BlindSquare, GoodMaps, Sendero) which do not support global layout awareness and street-level discovery at the same time.

Nevertheless, we acknowledge that there are multiple alternative and complementary approaches to support a broader set of activities with non-visual maps. Specifically, it is possible to provide pre-journey support through tactile maps~\cite{Giudice_Guenther_Jensen_Haase_2020} and audio descriptions~\cite{Aziz_Stockman_Stewart_2019}. More recently, it has become possible to leverage LLMs and Question-and-Answer (Q\&A) interfaces to make street level information more accessible~\cite{Froehlich_Fiannaca_Jaber_Tsaran_Kane_2025}. Q\&A-only interfaces might have their own drawbacks such as the difficulty involved in writing prompts~\cite{Coronado_Carvalho_Berretta_2025}, how they might impede the formation of global models~\cite{Cipriano_Zhao_Nacenta_Hara_Soh_2026}, and the risk of giving a false sense of understanding~\cite{Messeri_Crockett_2024,Cipriano_Zhao_Nacenta_Hara_Soh_2026,Yong_etal}. Comparison of these approaches is worthy of future investigation.

\subsection{Spatial UIs for BLV People: Lessons Learned and Implications}
Beyond the specific design of \mapflaneur, its design process and the comments from our participants offered a set of lessons that, despite being difficult to validate generally, might offer value to future designers of spatial UIs for the BLV community and beyond.

\paragraph{Information Triangulation is Important.} We know from the interviews and previous work (e.g.~\cite{zhao_rep, zhao_transform}) that BLV individuals are often forced to use multiple sources of information (e.g., multiple apps or web pages) to compose the mental models that they need. Despite the additional effort, this process might result in valuable epistemic confidence. Our design leveraged this by providing two perspectives and integrating different sources of spatial and non-spatial information, but there might be other ways to approach it, such as streamlining the combination of multiple apps for the same task. We also learned that this multi-representational approach requires two important ingredients: careful and frequent cross-perspective referencing (otherwise it is difficult to learn how the two perspectives relate to each other) and designing interaction that ameliorates opportunities for error and disorientation (otherwise users have to be too careful and remember too much).

\paragraph{Human Variability favours Rich Interfaces.} A constant in accessibility research is the diversity in people's perceptual, motor and cognitive abilities (e.g.,~\cite{Abidi_NoorSiddiquee_Alkhalefah_Srivastava_2024}) and needs (e.g.,~\cite{Li_Pang_Labbe_Eisenberg_Hosseini_Froehlich_2025}). Even in our relatively small sample, we observed a range of behaviours and strategies in the use of \mapflaneur. We believe that UIs that enable multiple ways to access information and to perform tasks, despite of the added complexity, might end up being more useful. Additionally, we can design features so that they are functionally useful to gather only partial information, even when the user might not be able to fully leverage their design (for us, this was the case in the route tracing feature, which was difficult to follow in detail for many, nevertheless useful to get general awareness). 
More broadly, it might be beneficial for non-visual spatial interfaces to decouple different information layers, using low-bandwidth non-speech cues to convey environmental density during motion while buffering detailed descriptions for user-paced retrieval. 

\paragraph{Aesthetics, Engagement, and Task Openness support functional and non-functional outcomes.} Maps are often beautiful objects, yet the interfaces available to access spatial information for BLV people are often reduced to their bare functionality in the name of usability. The design of \mapflaneur ended up diverging from this approach in two ways: it includes earcons, offering a somewhat enriched soundscape, and it provides contextual information beyond the immediate need of navigation. This resulted in better engagement, but also in strictly functional benefits. For example, it is easier to remember a quirky fact about a location, and then use it to orient yourself, than a dry description of a turn or a location. Similarly, participants seem to appreciate the openness of the interface, which allowed them to get distracted or find unexpected bits of information and gain a sense of agency. This argument has already been made in other domains (e.g.~\cite{Dork_Carpendale_Williamson_2011, Jain_Teng_Cho_Xing_Aziz_Smith_2023}) and can be taken further than we did in our design.   

\paragraph{Proprioceptive Consistency and Scale.} 

An interaction challenge that we have not been able to solve is the scale-panning issue. On start, \mapflaneur selects an appropriate scale that would allow representing, on a single screen, the main points of interest of a destination (this is based on the interest and the purpose, as indicated in the initial prompt). However, certain locations (e.g., very large cities) might result in scales that are not practical (e.g., POIs are too dense, or the distribution is awkwardly shaped). Moreover, we found it difficult to convey the scale in either of the two perspectives. We refrained from allowing panning and zooming, which are a natural solution for maps for sighted people, but which might create significant disorientation and additional cognitive load to BLV individuals (DP3). Some non-visual interfaces include zooming or panning (e.g.,~\cite{Bahram_2013}) but we believe that more research is necessary to enable more flexible levels of focus and to preserve the proprioceptive link between fingertip position and screen boundaries in non-visual interfaces. Additionally, abstract metric units (e.g., meters) can fail to convey felt distance (P4, P10, P19). Non-visual spatial UIs should preserve a stable and bounded space for overview orientation and anchor scale in relatable human referents (P7, P10, P2), such as walking time, city-block counts, or stride pacing, rather than raw metric distances alone.

\subsection{Limitations and Future Work}

Despite the positive reception of \mapflaneur that we observed, there are several qualifications and caveats that should inform future research.

Our evaluation design and analysis are largely qualitative. We think this is appropriate as a first approach to assess the value of such tool and to capture insights into how spatial mental models are constructed and can be supported. Specifically, we assessed whether the tool supports spatial mental model forming through participants' direct comments about whether they did, and by analyzing how they remembered the spaces that they visited (\autoref{tab:spatial_statement_results} and its associated analysis). This provides initial supportive evidence. Nevertheless, in the future, we will require tests designed to quantitatively assess the accuracy of the spatial mental model (e.g.,~\cite{Wen_Ishikawa_Sato_2014}), especially if we want to compare the quality of the models formed with different approaches (\autoref{sec:competitors}). 
The data also likely reflect a bias in which participants potentially reported spatial relationships that they felt confident about. 

We also acknowledge that the pre-interview question on the importance of spatial modelling was designed with the assumption that participants would be aware of the concept, which we see as central to our understanding of maps and spatial cognition. This question was formulated to elicit their explanations of how they conceptualize space, not to demonstrate the value of the concept, yet we recognize that the question might have predisposed participants to pay attention to this aspect and might have resulted in participants emphasizing mental modelling aspects of their experience. 

MapFlâneur relies on a multimodal LLM to synthesize contextual descriptions, but we did not observe any hallucinations during our study sessions. This may be due to how we structured and grounded our queries using few shot prompting, map screenshots and Google Search results as extra context, and restricted formatting of LLM responses (elaborated in Appendix~\ref{app:techChallenges}). However, because generative models remain inherently probabilistic, we cannot guarantee that hallucinations will never occur. 

Finally, participants did find parts of the interface improvable. They recommended explicit levels of verbosity (P18), customizable category filters (P7), and exportable turn-by-turn routing for real-world travel execution (P10, P13, P16).

\section{Conclusion}

We introduced MapFlâneur, a non-visual map interface that shifts spatial mapping from rigid turn-by-turn guidance toward open-ended exploration and mental model construction. A preliminary interview justifies BLV users’ needs for spatial representation tools that support richer environmental awareness. Our work directly addresses this need. 
In a study with 22 participants, we found that MapFlâneur’s blend of bird’s-eye explorations, street-level walkthroughs, and context-aware audio feedback supported users in constructing integrated spatial understanding. 
The system allowed users to explore at their own pace, preview routes, and cross-reference global and personal perspectives. 
Ultimately, MapFlâneur demonstrates that non-visual maps can move beyond passive guidance to become tools for spatial discovery, empowering BLV users to understand their environments more deeply and explore with greater independence.


\section*{LLM Use Disclosure}

Google Gemini was used to improve language and readability in a few places in the manuscript, and to help find literature. GitHub Copilot was used to support programming for parts of the prototyping process. All outputs were reviewed and verified by the authors.

\begin{acks}
This research is supported by the University of Victoria, NSERC DG 2020-04401, NSERC Canada Graduate Research Scholarship---Doctoral 588775-2024, and the Google PhD Fellowship. 
\end{acks}

\bibliographystyle{ACM-Reference-Format}
\bibliography{0-main-base}


\begin{thebibliography}{113}


\ifx \showCODEN    \undefined \def \showCODEN     #1{\unskip}     \fi
\ifx \showISBNx    \undefined \def \showISBNx     #1{\unskip}     \fi
\ifx \showISBNxiii \undefined \def \showISBNxiii  #1{\unskip}     \fi
\ifx \showISSN     \undefined \def \showISSN      #1{\unskip}     \fi
\ifx \showLCCN     \undefined \def \showLCCN      #1{\unskip}     \fi
\ifx \shownote     \undefined \def \shownote      #1{#1}          \fi
\ifx \showarticletitle \undefined \def \showarticletitle #1{#1}   \fi
\ifx \showURL      \undefined \def \showURL       {\relax}        \fi
\providecommand\bibfield[2]{#2}
\providecommand\bibinfo[2]{#2}
\providecommand\natexlab[1]{#1}
\providecommand\showeprint[2][]{arXiv:#2}

\bibitem[Abd~Hamid and Edwards(2013)]%
        {AbdHamid_Edwards_2013}
\bibfield{author}{\bibinfo{person}{Nazatul~Naquiah Abd~Hamid} {and} \bibinfo{person}{Alistair~D.N. Edwards}.} \bibinfo{year}{2013}\natexlab{}.
\newblock \showarticletitle{Facilitating route learning using interactive audio-tactile maps for blind and visually impaired people}. In \bibinfo{booktitle}{\emph{CHI ’13 Extended Abstracts on Human Factors in Computing Systems}}. \bibinfo{publisher}{ACM}, \bibinfo{address}{Paris France}, \bibinfo{pages}{37–42}.
\newblock
\showISBNx{978-1-4503-1952-2}
\href{https://doi.org/10.1145/2468356.2468364}{doi:\nolinkurl{10.1145/2468356.2468364}}


\bibitem[Abidi et~al\mbox{.}(2024)]%
        {Abidi_NoorSiddiquee_Alkhalefah_Srivastava_2024}
\bibfield{author}{\bibinfo{person}{Mustufa~Haider Abidi}, \bibinfo{person}{Arshad Noor~Siddiquee}, \bibinfo{person}{Hisham Alkhalefah}, {and} \bibinfo{person}{Vishwaraj Srivastava}.} \bibinfo{year}{2024}\natexlab{}.
\newblock \showarticletitle{A comprehensive review of navigation systems for visually impaired individuals}.
\newblock \bibinfo{journal}{\emph{Heliyon}} \bibinfo{volume}{10}, \bibinfo{number}{11} (\bibinfo{date}{June} \bibinfo{year}{2024}), \bibinfo{pages}{e31825}.
\newblock
\showISSN{24058440}
\href{https://doi.org/10.1016/j.heliyon.2024.e31825}{doi:\nolinkurl{10.1016/j.heliyon.2024.e31825}}


\bibitem[Adams et~al\mbox{.}(2008)]%
        {Adams_Lunt_Cairns_2008}
\bibfield{author}{\bibinfo{person}{Anne Adams}, \bibinfo{person}{Peter Lunt}, {and} \bibinfo{person}{Paul Cairns}.} \bibinfo{year}{2008}\natexlab{}.
\newblock \bibinfo{booktitle}{\emph{A qualitative approach to HCI research}}.
\newblock \bibinfo{publisher}{Cambridge University Press}, \bibinfo{pages}{138–157}.
\newblock


\bibitem[Afonso-Jaco et~al\mbox{.}(2024)]%
        {Afonso-Jaco_Adam_Katz_2024}
\bibfield{author}{\bibinfo{person}{Amandine Afonso-Jaco}, \bibinfo{person}{Emma Adam}, {and} \bibinfo{person}{Brian~F.G. Katz}.} \bibinfo{year}{2024}\natexlab{}.
\newblock \showarticletitle{On prior visual experience in mental map navigation using allocentric and egocentric perspectives in the visually impaired}.
\newblock \bibinfo{journal}{\emph{Quarterly Journal of Experimental Psychology}} (\bibinfo{date}{Sept.} \bibinfo{year}{2024}), \bibinfo{pages}{17470218241286704}.
\newblock
\showISSN{1747-0218}
\href{https://doi.org/10.1177/17470218241286704}{doi:\nolinkurl{10.1177/17470218241286704}}


\bibitem[Afonso-Jaco and Katz(2022)]%
        {AfonsoJaco_Katz_2022}
\bibfield{author}{\bibinfo{person}{Amandine Afonso-Jaco} {and} \bibinfo{person}{Brian F.~G. Katz}.} \bibinfo{year}{2022}\natexlab{}.
\newblock \showarticletitle{Spatial Knowledge via Auditory Information for Blind Individuals: Spatial Cognition Studies and the Use of Audio-VR}.
\newblock \bibinfo{journal}{\emph{Sensors}} \bibinfo{volume}{22}, \bibinfo{number}{13} (\bibinfo{date}{Jan.} \bibinfo{year}{2022}), \bibinfo{pages}{4794}.
\newblock
\showISSN{1424-8220}
\href{https://doi.org/10.3390/s22134794}{doi:\nolinkurl{10.3390/s22134794}}


\bibitem[Albouys-Perrois et~al\mbox{.}(2018)]%
        {Albouys-Perrois_Laviole_Briant_Brock_2018}
\bibfield{author}{\bibinfo{person}{Jérémy Albouys-Perrois}, \bibinfo{person}{Jérémy Laviole}, \bibinfo{person}{Carine Briant}, {and} \bibinfo{person}{Anke~M. Brock}.} \bibinfo{year}{2018}\natexlab{}.
\newblock \showarticletitle{Towards a Multisensory Augmented Reality Map for Blind and Low Vision People: a Participatory Design Approach}. In \bibinfo{booktitle}{\emph{Proceedings of the 2018 CHI Conference on Human Factors in Computing Systems}}. \bibinfo{publisher}{ACM}, \bibinfo{address}{Montreal QC Canada}, \bibinfo{pages}{1–14}.
\newblock
\showISBNx{978-1-4503-5620-6}
\href{https://doi.org/10.1145/3173574.3174203}{doi:\nolinkurl{10.1145/3173574.3174203}}


\bibitem[Aziz et~al\mbox{.}(2019)]%
        {Aziz_Stockman_Stewart_2019}
\bibfield{author}{\bibinfo{person}{Nida Aziz}, \bibinfo{person}{Tony Stockman}, {and} \bibinfo{person}{Rebecca Stewart}.} \bibinfo{year}{2019}\natexlab{}.
\newblock \showarticletitle{An Investigation Into Customisable Automatically Generated Auditory Route Overviews for Pre-navigation}.
\newblock \bibinfo{journal}{\emph{Proceedings of the 25th International Conference on Auditory Display (ICAD 2019)}} (\bibinfo{date}{June} \bibinfo{year}{2019}), \bibinfo{pages}{12–19}.
\newblock
\showISBNx{9780967090467}
\href{https://doi.org/10.21785/icad2019.029}{doi:\nolinkurl{10.21785/icad2019.029}}


\bibitem[Aziz et~al\mbox{.}(2022)]%
        {Aziz_Stockman_Stewart_2022}
\bibfield{author}{\bibinfo{person}{Nida Aziz}, \bibinfo{person}{Tony Stockman}, {and} \bibinfo{person}{Rebecca Stewart}.} \bibinfo{year}{2022}\natexlab{}.
\newblock \showarticletitle{Planning Your Journey in Audio: Design and Evaluation of Auditory Route Overviews}.
\newblock \bibinfo{journal}{\emph{ACM Trans. Access. Comput.}} \bibinfo{volume}{15}, \bibinfo{number}{4} (\bibinfo{date}{Oct.} \bibinfo{year}{2022}), \bibinfo{pages}{28:1--28:48}.
\newblock
\showISSN{1936-7228}
\href{https://doi.org/10.1145/3531529}{doi:\nolinkurl{10.1145/3531529}}


\bibitem[Bahram(2013)]%
        {Bahram_2013}
\bibfield{author}{\bibinfo{person}{Sina Bahram}.} \bibinfo{year}{2013}\natexlab{}.
\newblock \showarticletitle{Multimodal eyes-free exploration of maps: TIKISI for maps}.
\newblock \bibinfo{journal}{\emph{ACM SIGACCESS Accessibility and Computing}} \bibinfo{number}{106} (\bibinfo{date}{June} \bibinfo{year}{2013}), \bibinfo{pages}{3–11}.
\newblock
\showISSN{1558-2337}
\href{https://doi.org/10.1145/2505401.2505402}{doi:\nolinkurl{10.1145/2505401.2505402}}


\bibitem[Bakdash et~al\mbox{.}(2010)]%
        {Fenech_ADrews_ZBakdash_PFenech_2010}
\bibfield{author}{\bibinfo{person}{Jonathan~Z. Bakdash}, \bibinfo{person}{Frank~A. Drews}, {and} \bibinfo{person}{Elliot~P. Fenech}.} \bibinfo{year}{2010}\natexlab{}.
\newblock \bibinfo{title}{The Effects of Acoustic Turn-by-turn Navigation on Wayfinding}.
\newblock
\href{https://doi.org/10.7910/DVN/46M1PD}{doi:\nolinkurl{10.7910/DVN/46M1PD}}


\bibitem[Biggs et~al\mbox{.}(2025)]%
        {Biggs_Coughlan_Walker_2025}
\bibfield{author}{\bibinfo{person}{Brandon Biggs}, \bibinfo{person}{James~M. Coughlan}, {and} \bibinfo{person}{Bruce~N. Walker}.} \bibinfo{year}{2025}\natexlab{}.
\newblock \showarticletitle{Systematically Evaluating Digital Map Tools Based on the WCAG}.
\newblock \bibinfo{journal}{\emph{Journal on Technology and Persons with Disabilities}}  \bibinfo{volume}{13} (\bibinfo{date}{May} \bibinfo{year}{2025}), \bibinfo{pages}{145–168}.
\newblock
\showISSN{2330-4219}


\bibitem[Biggs et~al\mbox{.}(2022)]%
        {Biggs_Toth_Stockman_Coughlan_Walker_2022}
\bibfield{author}{\bibinfo{person}{Brandon Biggs}, \bibinfo{person}{Christopher Toth}, \bibinfo{person}{Tony Stockman}, \bibinfo{person}{James~M. Coughlan}, {and} \bibinfo{person}{Bruce~N. Walker}.} \bibinfo{year}{2022}\natexlab{}.
\newblock \showarticletitle{Evaluation of a Non-Visual Auditory Choropleth and Travel Map Viewer}. In \bibinfo{booktitle}{\emph{Proceedings of the 27th International Conference on Auditory Display (ICAD 2022)}}. \bibinfo{publisher}{International Community for Auditory Display}, \bibinfo{address}{Virtual Conference}, \bibinfo{pages}{82–90}.
\newblock
\showISBNx{978-0-9670904-8-1}
\href{https://doi.org/10.21785/icad2022.027}{doi:\nolinkurl{10.21785/icad2022.027}}


\bibitem[Binks et~al\mbox{.}(2022)]%
        {Binks_Toniolo_Nacenta_2022}
\bibfield{author}{\bibinfo{person}{Adam Binks}, \bibinfo{person}{Alice Toniolo}, {and} \bibinfo{person}{Miguel~A. Nacenta}.} \bibinfo{year}{2022}\natexlab{}.
\newblock \showarticletitle{Representational transformations: Using maps to write essays}.
\newblock \bibinfo{journal}{\emph{International Journal of Human-Computer Studies}}  \bibinfo{volume}{165} (\bibinfo{year}{2022}), \bibinfo{pages}{102851}.
\newblock
\showISSN{1071-5819}
\href{https://doi.org/10.1016/j.ijhcs.2022.102851}{doi:\nolinkurl{10.1016/j.ijhcs.2022.102851}}


\bibitem[Bleau et~al\mbox{.}(2023)]%
        {Bleau_vanAcker_Martiniello_Nemargut_Ptito_2023}
\bibfield{author}{\bibinfo{person}{Maxime Bleau}, \bibinfo{person}{Camille van Acker}, \bibinfo{person}{Natalina Martiniello}, \bibinfo{person}{Joseph~Paul Nemargut}, {and} \bibinfo{person}{Maurice Ptito}.} \bibinfo{year}{2023}\natexlab{}.
\newblock \showarticletitle{Cognitive map formation in the blind is enhanced by three-dimensional tactile information}.
\newblock \bibinfo{journal}{\emph{Scientific Reports}} \bibinfo{volume}{13}, \bibinfo{number}{1} (\bibinfo{date}{June} \bibinfo{year}{2023}), \bibinfo{pages}{9736}.
\newblock
\showISSN{2045-2322}
\href{https://doi.org/10.1038/s41598-023-36578-3}{doi:\nolinkurl{10.1038/s41598-023-36578-3}}


\bibitem[Bowman and McMahan(2007)]%
        {bowman_virtual_2007}
\bibfield{author}{\bibinfo{person}{Doug~A. Bowman} {and} \bibinfo{person}{Ryan~P. McMahan}.} \bibinfo{year}{2007}\natexlab{}.
\newblock \showarticletitle{Virtual {Reality}: {How} {Much} {Immersion} {Is} {Enough}?}
\newblock \bibinfo{journal}{\emph{Computer}} \bibinfo{volume}{40}, \bibinfo{number}{7} (\bibinfo{date}{Jul.} \bibinfo{year}{2007}), \bibinfo{pages}{36--43}.
\newblock
\showISSN{1558-0814}
\href{https://doi.org/10.1109/MC.2007.257}{doi:\nolinkurl{10.1109/MC.2007.257}}


\bibitem[Braun and Clarke(2022)]%
        {braun2022thematic}
\bibfield{author}{\bibinfo{person}{Virginia Braun} {and} \bibinfo{person}{Victoria Clarke}.} \bibinfo{year}{2022}\natexlab{}.
\newblock \bibinfo{booktitle}{\emph{Thematic Analysis: A Practical Guide}}.
\newblock \bibinfo{publisher}{SAGE}, \bibinfo{address}{Los Angeles, London, New Delhi, Singapore, Washington DC, Melbourne}.
\newblock
\showISBNx{9781473953246}


\bibitem[Brayda et~al\mbox{.}(2019)]%
        {Brayda_Leo_Baccelliere_Vigini_Cocchi_2019}
\bibfield{author}{\bibinfo{person}{Luca Brayda}, \bibinfo{person}{Fabrizio Leo}, \bibinfo{person}{Caterina Baccelliere}, \bibinfo{person}{Claudia Vigini}, {and} \bibinfo{person}{Elena Cocchi}.} \bibinfo{year}{2019}\natexlab{}.
\newblock \showarticletitle{A Refreshable Tactile Display Effectively Supports Cognitive Mapping Followed by Orientation and Mobility Tasks: A Comparative Multi-modal Study Involving Blind and Low-vision Participants}. In \bibinfo{booktitle}{\emph{Proceedings of the 2nd Workshop on Multimedia for Accessible Human Computer Interfaces}} \emph{(\bibinfo{series}{MAHCI ’19})}. \bibinfo{publisher}{Association for Computing Machinery}, \bibinfo{address}{New York, NY, USA}, \bibinfo{pages}{9–15}.
\newblock
\showISBNx{978-1-4503-6912-1}
\href{https://doi.org/10.1145/3347319.3356840}{doi:\nolinkurl{10.1145/3347319.3356840}}


\bibitem[Brock and Jouffrais(2015)]%
        {Brock_Jouffrais_2015}
\bibfield{author}{\bibinfo{person}{Anke Brock} {and} \bibinfo{person}{Christophe Jouffrais}.} \bibinfo{year}{2015}\natexlab{}.
\newblock \showarticletitle{Interactive audio-tactile maps for visually impaired people}.
\newblock \bibinfo{journal}{\emph{ACM SIGACCESS Accessibility and Computing}} \bibinfo{number}{113} (\bibinfo{date}{Nov.} \bibinfo{year}{2015}), \bibinfo{pages}{3–12}.
\newblock
\showISSN{1558-2337}
\href{https://doi.org/10.1145/2850440.2850441}{doi:\nolinkurl{10.1145/2850440.2850441}}


\bibitem[Brock et~al\mbox{.}(2014)]%
        {Brock_Truillet_Oriola_Jouffrais_2014}
\bibfield{author}{\bibinfo{person}{Anke Brock}, \bibinfo{person}{Philippe Truillet}, \bibinfo{person}{Bernard Oriola}, {and} \bibinfo{person}{Christophe Jouffrais}.} \bibinfo{year}{2014}\natexlab{}.
\newblock \showarticletitle{Making Gestural Interaction Accessible to Visually Impaired People}. In \bibinfo{booktitle}{\emph{Haptics: Neuroscience, Devices, Modeling, and Applications}} \emph{(\bibinfo{series}{Lecture Notes in Computer Science})}, \bibfield{editor}{\bibinfo{person}{Malika Auvray} {and} \bibinfo{person}{Christian Duriez}} (Eds.). \bibinfo{publisher}{Springer}, \bibinfo{address}{Berlin, Heidelberg}, \bibinfo{pages}{41–48}.
\newblock
\showISBNx{978-3-662-44196-1}
\href{https://doi.org/10.1007/978-3-662-44196-1_6}{doi:\nolinkurl{10.1007/978-3-662-44196-1_6}}


\bibitem[Burgess(2006)]%
        {Burgess_2006}
\bibfield{author}{\bibinfo{person}{Neil Burgess}.} \bibinfo{year}{2006}\natexlab{}.
\newblock \showarticletitle{Spatial memory: how egocentric and allocentric combine}.
\newblock \bibinfo{journal}{\emph{Trends in Cognitive Sciences}} \bibinfo{volume}{10}, \bibinfo{number}{12} (\bibinfo{date}{Dec.} \bibinfo{year}{2006}), \bibinfo{pages}{551–557}.
\newblock
\showISSN{13646613}
\href{https://doi.org/10.1016/j.tics.2006.10.005}{doi:\nolinkurl{10.1016/j.tics.2006.10.005}}


\bibitem[Charmaz(2006)]%
        {charmaz2006constructing}
\bibfield{author}{\bibinfo{person}{Kathy Charmaz}.} \bibinfo{year}{2006}\natexlab{}.
\newblock \bibinfo{booktitle}{\emph{Constructing Grounded Theory: A Practical Guide Through Qualitative Analysis}}.
\newblock \bibinfo{publisher}{SAGE Publications}, \bibinfo{address}{London; Thousand Oaks, CA}.
\newblock
\showISBNx{978-0761973539}


\bibitem[Chebat et~al\mbox{.}(2020)]%
        {Chebat_Schneider_Ptito_2020}
\bibfield{author}{\bibinfo{person}{Daniel-Robert Chebat}, \bibinfo{person}{Fabien~C. Schneider}, {and} \bibinfo{person}{Maurice Ptito}.} \bibinfo{year}{2020}\natexlab{}.
\newblock \showarticletitle{Spatial Competence and Brain Plasticity in Congenital Blindness via Sensory Substitution Devices}.
\newblock \bibinfo{journal}{\emph{Frontiers in Neuroscience}}  \bibinfo{volume}{14} (\bibinfo{date}{July} \bibinfo{year}{2020}).
\newblock
\showISSN{1662-453X}
\href{https://doi.org/10.3389/fnins.2020.00815}{doi:\nolinkurl{10.3389/fnins.2020.00815}}


\bibitem[Cipriano et~al\mbox{.}(2026)]%
        {Cipriano_Zhao_Nacenta_Hara_Soh_2026}
\bibfield{author}{\bibinfo{person}{Colleen~F. Cipriano}, \bibinfo{person}{Yichun Zhao}, \bibinfo{person}{Miguel~A. Nacenta}, \bibinfo{person}{Kotaro Hara}, {and} \bibinfo{person}{Jaylee Soh}.} \bibinfo{year}{2026}\natexlab{}.
\newblock \showarticletitle{Q\&A or Document-Based? The Effects of Interface Type on How Screen Reader Users Access Interconnected Documents}.
\newblock \bibinfo{journal}{\emph{In The 28th International ACM SIGACCESS Conference on Computers and Accessibility (ASSETS ’26), October 25–28, 2026, Vila Nova de Gaia, Portugal.}} (\bibinfo{date}{Aug.} \bibinfo{year}{2026}).
\newblock
\href{https://doi.org/10.1145/3797867.3829036}{doi:\nolinkurl{10.1145/3797867.3829036}}
\newblock
\shownote{arXiv:2608.25382 [cs.HC]}.


\bibitem[Coluccia et~al\mbox{.}(2009)]%
        {Coluccia_Mammarella_Cornoldi_2009}
\bibfield{author}{\bibinfo{person}{Emanuele Coluccia}, \bibinfo{person}{Irene~C Mammarella}, {and} \bibinfo{person}{Cesare Cornoldi}.} \bibinfo{year}{2009}\natexlab{}.
\newblock \showarticletitle{Centred Egocentric, Decentred Egocentric, and Allocentric Spatial Representations in the Peripersonal Space of Congenital Total Blindness}.
\newblock \bibinfo{journal}{\emph{Perception}} \bibinfo{volume}{38}, \bibinfo{number}{5} (\bibinfo{date}{May} \bibinfo{year}{2009}), \bibinfo{pages}{679–693}.
\newblock
\showISSN{0301-0066}
\href{https://doi.org/10.1068/p5942}{doi:\nolinkurl{10.1068/p5942}}


\bibitem[Connors et~al\mbox{.}(2014)]%
        {Connors_Chrastil_Sánchez_Merabet_2014}
\bibfield{author}{\bibinfo{person}{Erin~C. Connors}, \bibinfo{person}{Elizabeth~R. Chrastil}, \bibinfo{person}{Jaime Sánchez}, {and} \bibinfo{person}{Lotfi~B. Merabet}.} \bibinfo{year}{2014}\natexlab{}.
\newblock \showarticletitle{Virtual environments for the transfer of navigation skills in the blind: a comparison of directed instruction vs. video game based learning approaches}.
\newblock \bibinfo{journal}{\emph{Frontiers in Human Neuroscience}}  \bibinfo{volume}{8} (\bibinfo{date}{May} \bibinfo{year}{2014}).
\newblock
\showISSN{1662-5161}
\href{https://doi.org/10.3389/fnhum.2014.00223}{doi:\nolinkurl{10.3389/fnhum.2014.00223}}


\bibitem[Corazzini et~al\mbox{.}(2010)]%
        {Corazzini_Tinti_Schmidt_Mirandola_Cornoldi_2010}
\bibfield{author}{\bibinfo{person}{Luca Corazzini}, \bibinfo{person}{Carla Tinti}, \bibinfo{person}{Susanna Schmidt}, \bibinfo{person}{Chiara Mirandola}, {and} \bibinfo{person}{Cesare Cornoldi}.} \bibinfo{year}{2010}\natexlab{}.
\newblock \showarticletitle{Developing Spatial Knowledge in the Absence of Vision: Allocentric and Egocentric Representations Generated by Blind People When Supported by Auditory Cues}.
\newblock \bibinfo{journal}{\emph{Psychologica Belgica}}  \bibinfo{volume}{50} (\bibinfo{date}{Dec.} \bibinfo{year}{2010}), \bibinfo{pages}{327–334}.
\newblock
\href{https://doi.org/10.5334/pb-50-3-4-327}{doi:\nolinkurl{10.5334/pb-50-3-4-327}}


\bibitem[Coronado et~al\mbox{.}(2025)]%
        {Coronado_Carvalho_Berretta_2025}
\bibfield{author}{\bibinfo{person}{Angelo Coronado}, \bibinfo{person}{Sergio~T Carvalho}, {and} \bibinfo{person}{Luciana Berretta}.} \bibinfo{year}{2025}\natexlab{}.
\newblock \showarticletitle{See Through My Eyes: Using Multimodal Large Language Model for Describing Rendered Environments to Blind People}. In \bibinfo{booktitle}{\emph{Proceedings of the 2025 ACM International Conference on Interactive Media Experiences}} \emph{(\bibinfo{series}{IMX ’25})}. \bibinfo{publisher}{Association for Computing Machinery}, \bibinfo{address}{New York, NY, USA}, \bibinfo{pages}{451–457}.
\newblock
\showISBNx{979-8-4007-1391-0}
\href{https://doi.org/10.1145/3706370.3731641}{doi:\nolinkurl{10.1145/3706370.3731641}}


\bibitem[David et~al\mbox{.}(2024)]%
        {davidUnpleasantnessThinkingMetaanalytic2024}
\bibfield{author}{\bibinfo{person}{Louise David}, \bibinfo{person}{Eliana Vassena}, {and} \bibinfo{person}{Erik Bijleveld}.} \bibinfo{year}{2024}\natexlab{}.
\newblock \showarticletitle{The unpleasantness of thinking: {A} meta-analytic review of the association between mental effort and negative affect.}
\newblock \bibinfo{journal}{\emph{Psychological Bulletin}} (\bibinfo{date}{Aug.} \bibinfo{year}{2024}).
\newblock
\showISSN{1939-1455, 0033-2909}
\href{https://doi.org/10.1037/bul0000443}{doi:\nolinkurl{10.1037/bul0000443}}


\bibitem[Dey et~al\mbox{.}(2018)]%
        {Dey_Karahalios_Fu_2018}
\bibfield{author}{\bibinfo{person}{Sanorita Dey}, \bibinfo{person}{Karrie Karahalios}, {and} \bibinfo{person}{Wai-Tat Fu}.} \bibinfo{year}{2018}\natexlab{}.
\newblock \showarticletitle{Getting There and Beyond: Incidental Learning of Spatial Knowledge with Turn-by-Turn Directions and Location Updates in Navigation Interfaces}. In \bibinfo{booktitle}{\emph{Proceedings of the 2018 ACM Symposium on Spatial User Interaction}} \emph{(\bibinfo{series}{SUI ’18})}. \bibinfo{publisher}{Association for Computing Machinery}, \bibinfo{address}{New York, NY, USA}, \bibinfo{pages}{100–110}.
\newblock
\showISBNx{978-1-4503-5708-1}
\href{https://doi.org/10.1145/3267782.3267783}{doi:\nolinkurl{10.1145/3267782.3267783}}


\bibitem[Ducasse et~al\mbox{.}(2018)]%
        {Ducasse_Brock_Jouffrais_2018}
\bibfield{author}{\bibinfo{person}{Julie Ducasse}, \bibinfo{person}{Anke~M. Brock}, {and} \bibinfo{person}{Christophe Jouffrais}.} \bibinfo{year}{2018}\natexlab{}.
\newblock \bibinfo{booktitle}{\emph{Accessible Interactive Maps for Visually Impaired Users}}.
\newblock \bibinfo{publisher}{Springer International Publishing}, \bibinfo{address}{Cham}, \bibinfo{pages}{537–584}.
\newblock
\showISBNx{978-3-319-54446-5}
\href{https://doi.org/10.1007/978-3-319-54446-5_17}{doi:\nolinkurl{10.1007/978-3-319-54446-5_17}}


\bibitem[Dörk et~al\mbox{.}(2011)]%
        {Dork_Carpendale_Williamson_2011}
\bibfield{author}{\bibinfo{person}{Marian Dörk}, \bibinfo{person}{Sheelagh Carpendale}, {and} \bibinfo{person}{Carey Williamson}.} \bibinfo{year}{2011}\natexlab{}.
\newblock \showarticletitle{The information flaneur: a fresh look at information seeking}. In \bibinfo{booktitle}{\emph{Proceedings of the SIGCHI Conference on Human Factors in Computing Systems}}. \bibinfo{publisher}{ACM}, \bibinfo{address}{Vancouver BC Canada}, \bibinfo{pages}{1215–1224}.
\newblock
\showISBNx{978-1-4503-0228-9}
\href{https://doi.org/10.1145/1978942.1979124}{doi:\nolinkurl{10.1145/1978942.1979124}}


\bibitem[Engel et~al\mbox{.}(2020)]%
        {Engel_Muller_Constantinescu_Loitsch_Petrausch_Weber_Stiefelhagen_2020}
\bibfield{author}{\bibinfo{person}{Christin Engel}, \bibinfo{person}{Karin Müller}, \bibinfo{person}{Angela Constantinescu}, \bibinfo{person}{Claudia Loitsch}, \bibinfo{person}{Vanessa Petrausch}, \bibinfo{person}{Gerhard Weber}, {and} \bibinfo{person}{Rainer Stiefelhagen}.} \bibinfo{year}{2020}\natexlab{}.
\newblock \showarticletitle{Travelling more independently: A Requirements Analysis for Accessible Journeys to Unknown Buildings for People with Visual Impairments}. In \bibinfo{booktitle}{\emph{Proceedings of the 22nd International ACM SIGACCESS Conference on Computers and Accessibility}} \emph{(\bibinfo{series}{ASSETS ’20})}. \bibinfo{publisher}{Association for Computing Machinery}, \bibinfo{address}{New York, NY, USA}, \bibinfo{pages}{1–11}.
\newblock
\showISBNx{978-1-4503-7103-2}
\href{https://doi.org/10.1145/3373625.3417022}{doi:\nolinkurl{10.1145/3373625.3417022}}


\bibitem[Eppler and Mengis(2004)]%
        {epplerConceptInformationOverload2004}
\bibfield{author}{\bibinfo{person}{Martin~J. Eppler} {and} \bibinfo{person}{Jeanne Mengis}.} \bibinfo{year}{2004}\natexlab{}.
\newblock \showarticletitle{The {Concept} of {Information} {Overload}: {A} {Review} of {Literature} from {Organization} {Science}, {Accounting}, {Marketing}, {MIS}, and {Related} {Disciplines}}.
\newblock \bibinfo{journal}{\emph{The Information Society}} \bibinfo{volume}{20}, \bibinfo{number}{5} (\bibinfo{date}{Nov.} \bibinfo{year}{2004}), \bibinfo{pages}{325--344}.
\newblock
\showISSN{0197-2243}
\href{https://doi.org/10.1080/01972240490507974}{doi:\nolinkurl{10.1080/01972240490507974}}


\bibitem[Erdemli and Collins(2023)]%
        {Erdemli_Collins_2023}
\bibfield{author}{\bibinfo{person}{Mahmut Erdemli} {and} \bibinfo{person}{K.~C. Collins}.} \bibinfo{year}{2023}\natexlab{}.
\newblock \showarticletitle{Uses of Wayfinding Tools by People Who Are Blind and Low Vision}.
\newblock \bibinfo{journal}{\emph{Studies in Health Technology and Informatics}}  \bibinfo{volume}{306} (\bibinfo{date}{Aug.} \bibinfo{year}{2023}), \bibinfo{pages}{389–396}.
\newblock
\showISSN{1879-8365}
\href{https://doi.org/10.3233/SHTI230649}{doi:\nolinkurl{10.3233/SHTI230649}}


\bibitem[Fernandes et~al\mbox{.}(2011)]%
        {Fernandes_Conceicao_Paredes_Pereira_Araujo_Barroso_2011}
\bibfield{author}{\bibinfo{person}{Hugo Fernandes}, \bibinfo{person}{N. Conceição}, \bibinfo{person}{Hugo Paredes}, \bibinfo{person}{António Pereira}, \bibinfo{person}{Pedro Araújo}, {and} \bibinfo{person}{Joao Barroso}.} \bibinfo{year}{2011}\natexlab{}.
\newblock \showarticletitle{Providing accessibility to blind people using GIS}.
\newblock \bibinfo{journal}{\emph{Universal Access in the Information Society}}  \bibinfo{volume}{11} (\bibinfo{date}{Nov.} \bibinfo{year}{2011}), \bibinfo{pages}{1–9}.
\newblock
\href{https://doi.org/10.1007/s10209-011-0255-7}{doi:\nolinkurl{10.1007/s10209-011-0255-7}}


\bibitem[Froehlich et~al\mbox{.}(2025)]%
        {Froehlich_Fiannaca_Jaber_Tsaran_Kane_2025}
\bibfield{author}{\bibinfo{person}{Jon~E. Froehlich}, \bibinfo{person}{Alexander~J. Fiannaca}, \bibinfo{person}{Nimer~M Jaber}, \bibinfo{person}{Victor Tsaran}, {and} \bibinfo{person}{Shaun~K. Kane}.} \bibinfo{year}{2025}\natexlab{}.
\newblock \showarticletitle{StreetViewAI: Making Street View Accessible Using Context-Aware Multimodal AI}. In \bibinfo{booktitle}{\emph{Proceedings of the 38th Annual ACM Symposium on User Interface Software and Technology}} (Busan, Republic of Korea) \emph{(\bibinfo{series}{UIST '25})}. \bibinfo{publisher}{Association for Computing Machinery}, \bibinfo{address}{New York, NY, USA}, Article \bibinfo{articleno}{43}, \bibinfo{numpages}{22}~pages.
\newblock
\showISBNx{9798400720376}
\href{https://doi.org/10.1145/3746059.3747756}{doi:\nolinkurl{10.1145/3746059.3747756}}


\bibitem[Fusco and Morash(2015)]%
        {Fusco_Morash_2015}
\bibfield{author}{\bibinfo{person}{Giovanni Fusco} {and} \bibinfo{person}{Valerie~S. Morash}.} \bibinfo{year}{2015}\natexlab{}.
\newblock \showarticletitle{The Tactile Graphics Helper: Providing Audio Clarification for Tactile Graphics Using Machine Vision}. In \bibinfo{booktitle}{\emph{Proceedings of the 17th International ACM SIGACCESS Conference on Computers \& Accessibility - ASSETS ’15}}. \bibinfo{publisher}{ACM Press}, \bibinfo{address}{Lisbon, Portugal}, \bibinfo{pages}{97–106}.
\newblock
\showISBNx{978-1-4503-3400-6}
\href{https://doi.org/10.1145/2700648.2809868}{doi:\nolinkurl{10.1145/2700648.2809868}}


\bibitem[Galvão et~al\mbox{.}(2021)]%
        {Galvao_Krukar_Schwering}
\bibfield{author}{\bibinfo{person}{Marcelo~L. Galvão}, \bibinfo{person}{Jakub Krukar}, {and} \bibinfo{person}{Angela Schwering}.} \bibinfo{year}{2021}\natexlab{}.
\newblock \showarticletitle{Evaluating schematic route maps in wayfinding tasks for in-car navigation}.
\newblock \bibinfo{journal}{\emph{Cartography and Geographic Information Science}} \bibinfo{volume}{48}, \bibinfo{number}{5} (\bibinfo{year}{2021}), \bibinfo{pages}{449–469}.
\newblock
\showISSN{1523-0406}
\href{https://doi.org/10.1080/15230406.2021.1943531}{doi:\nolinkurl{10.1080/15230406.2021.1943531}}


\bibitem[Giudice(2018)]%
        {Giudice_2018}
\bibfield{author}{\bibinfo{person}{Nicholas~A. Giudice}.} \bibinfo{year}{2018}\natexlab{}.
\newblock \bibinfo{booktitle}{\emph{Navigating without vision: principles of blind spatial cognition}}.
\newblock \bibinfo{publisher}{Edward Elgar Publishing}.
\newblock
\showISBNx{978-1-78471-754-4}
\href{https://doi.org/10.4337/9781784717544.00024}{doi:\nolinkurl{10.4337/9781784717544.00024}}


\bibitem[Giudice et~al\mbox{.}(2020)]%
        {Giudice_Guenther_Jensen_Haase_2020}
\bibfield{author}{\bibinfo{person}{Nicholas~A. Giudice}, \bibinfo{person}{Benjamin~A. Guenther}, \bibinfo{person}{Nicholas~A. Jensen}, {and} \bibinfo{person}{Kaitlyn~N. Haase}.} \bibinfo{year}{2020}\natexlab{}.
\newblock \showarticletitle{Cognitive Mapping Without Vision: Comparing Wayfinding Performance After Learning From Digital Touchscreen-Based Multimodal Maps vs. Embossed Tactile Overlays}.
\newblock \bibinfo{journal}{\emph{Frontiers in Human Neuroscience}}  \bibinfo{volume}{14} (\bibinfo{date}{Mar.} \bibinfo{year}{2020}), \bibinfo{pages}{87}.
\newblock
\showISSN{1662-5161}
\href{https://doi.org/10.3389/fnhum.2020.00087}{doi:\nolinkurl{10.3389/fnhum.2020.00087}}


\bibitem[Gleason et~al\mbox{.}(2018)]%
        {Gleason_Fiannaca_Kneisel_Cutrell_Morris_2018}
\bibfield{author}{\bibinfo{person}{Cole Gleason}, \bibinfo{person}{Alexander~J. Fiannaca}, \bibinfo{person}{Melanie Kneisel}, \bibinfo{person}{Edward Cutrell}, {and} \bibinfo{person}{Meredith~Ringel Morris}.} \bibinfo{year}{2018}\natexlab{}.
\newblock \showarticletitle{FootNotes: Geo-referenced Audio Annotations for Nonvisual Exploration}.
\newblock \bibinfo{journal}{\emph{Proc. ACM Interact. Mob. Wearable Ubiquitous Technol.}} \bibinfo{volume}{2}, \bibinfo{number}{3} (\bibinfo{date}{Sept.} \bibinfo{year}{2018}), \bibinfo{pages}{109:1--109:24}.
\newblock
\href{https://doi.org/10.1145/3264919}{doi:\nolinkurl{10.1145/3264919}}


\bibitem[Gregor et~al\mbox{.}(2020)]%
        {gregorResearchPerspectivesAnatomy2020}
\bibfield{author}{\bibinfo{person}{Shirley Gregor}, \bibinfo{person}{Leona~Chandra Kruse}, {and} \bibinfo{person}{Stefan Seidel}.} \bibinfo{year}{2020}\natexlab{}.
\newblock \showarticletitle{Research {Perspectives}: {The} {Anatomy} of a {Design} {Principle}}.
\newblock \bibinfo{journal}{\emph{Journal of the Association for Information Systems}} \bibinfo{volume}{21}, \bibinfo{number}{6} (\bibinfo{date}{Nov.} \bibinfo{year}{2020}).
\newblock
\showISSN{1536-9323}
\href{https://doi.org/10.17705/1jais.00649}{doi:\nolinkurl{10.17705/1jais.00649}}


\bibitem[Guerreiro et~al\mbox{.}(2020)]%
        {Guerreiro_Sato_Ahmetovic_Ohn-Bar_Kitani_Asakawa_2020}
\bibfield{author}{\bibinfo{person}{João Guerreiro}, \bibinfo{person}{Daisuke Sato}, \bibinfo{person}{Dragan Ahmetovic}, \bibinfo{person}{Eshed Ohn-Bar}, \bibinfo{person}{Kris~M. Kitani}, {and} \bibinfo{person}{Chieko Asakawa}.} \bibinfo{year}{2020}\natexlab{}.
\newblock \showarticletitle{Virtual navigation for blind people: Transferring route knowledge to the real-World}.
\newblock \bibinfo{journal}{\emph{International Journal of Human-Computer Studies}}  \bibinfo{volume}{135} (\bibinfo{date}{Mar.} \bibinfo{year}{2020}), \bibinfo{pages}{102369}.
\newblock
\showISSN{10715819}
\href{https://doi.org/10.1016/j.ijhcs.2019.102369}{doi:\nolinkurl{10.1016/j.ijhcs.2019.102369}}


\bibitem[Guerreiro et~al\mbox{.}(2015)]%
        {guerreiromontagueblindpeoplelargesurfaces}
\bibfield{author}{\bibinfo{person}{Tiago Guerreiro}, \bibinfo{person}{Kyle Montague}, \bibinfo{person}{Jo{\~a}o Guerreiro}, \bibinfo{person}{Rafael Nunes}, \bibinfo{person}{Hugo Nicolau}, {and} \bibinfo{person}{Daniel~J.V. Gon{\c c}alves}.} \bibinfo{year}{2015}\natexlab{}.
\newblock \showarticletitle{Blind People Interacting with Large Touch Surfaces: Strategies for One-handed and Two-handed Exploration}. In \bibinfo{booktitle}{\emph{Proceedings of the 2015 International Conference on Interactive Tabletops \& Surfaces}} (Madeira, Portugal) \emph{(\bibinfo{series}{ITS '15})}. \bibinfo{publisher}{Association for Computing Machinery}, \bibinfo{address}{New York, NY, USA}, \bibinfo{pages}{25–34}.
\newblock
\showISBNx{9781450338998}
\href{https://doi.org/10.1145/2817721.2817743}{doi:\nolinkurl{10.1145/2817721.2817743}}


\bibitem[Hamid et~al\mbox{.}(2017)]%
        {Hamid_Razak_Adnan_2017}
\bibfield{author}{\bibinfo{person}{Nazatul Naquiah Ahba~Abd Hamid}, \bibinfo{person}{Fariza Hanis~Abdul Razak}, {and} \bibinfo{person}{Wan Adilah~Wan Adnan}.} \bibinfo{year}{2017}\natexlab{}.
\newblock \showarticletitle{Investigating Blind User Preference on Tactile Symbols for Landmarks on Audio-Tactile Map}. In \bibinfo{booktitle}{\emph{Advances in Visual Informatics}}. \bibinfo{publisher}{Springer, Cham}, \bibinfo{pages}{690–701}.
\newblock
\showISBNx{978-3-319-70010-6}
\showISSN{1611-3349}
\href{https://doi.org/10.1007/978-3-319-70010-6_64}{doi:\nolinkurl{10.1007/978-3-319-70010-6_64}}


\bibitem[Hennig et~al\mbox{.}(2017)]%
        {Hennig_Zobl_Wasserburger_2017}
\bibfield{author}{\bibinfo{person}{Sabine Hennig}, \bibinfo{person}{Fritz Zobl}, {and} \bibinfo{person}{Wolfgang~W. Wasserburger}.} \bibinfo{year}{2017}\natexlab{}.
\newblock \showarticletitle{Accessible Web Maps for Visually Impaired Users: Recommendations and Example Solutions}.
\newblock \bibinfo{journal}{\emph{Cartographic Perspectives}} \bibinfo{number}{88} (\bibinfo{date}{Nov.} \bibinfo{year}{2017}), \bibinfo{pages}{6–27}.
\newblock
\showISSN{1048-9053}
\href{https://doi.org/10.14714/CP88.1391}{doi:\nolinkurl{10.14714/CP88.1391}}


\bibitem[Heuten et~al\mbox{.}(2006)]%
        {Heuten_Wichmann_Boll_2006}
\bibfield{author}{\bibinfo{person}{Wilko Heuten}, \bibinfo{person}{Daniel Wichmann}, {and} \bibinfo{person}{Susanne Boll}.} \bibinfo{year}{2006}\natexlab{}.
\newblock \showarticletitle{Interactive 3D sonification for the exploration of city maps}. In \bibinfo{booktitle}{\emph{Proceedings of the 4th Nordic conference on Human-computer interaction: changing roles}}. \bibinfo{publisher}{ACM}, \bibinfo{address}{Oslo Norway}, \bibinfo{pages}{155–164}.
\newblock
\showISBNx{978-1-59593-325-6}
\href{https://doi.org/10.1145/1182475.1182492}{doi:\nolinkurl{10.1145/1182475.1182492}}


\bibitem[Holloway et~al\mbox{.}(2023)]%
        {Holloway_Butler_Marriott_2023}
\bibfield{author}{\bibinfo{person}{Leona Holloway}, \bibinfo{person}{Matthew Butler}, {and} \bibinfo{person}{Kim Marriott}.} \bibinfo{year}{2023}\natexlab{}.
\newblock \showarticletitle{TactIcons: Designing 3D Printed Map Icons for People who are Blind or have Low Vision}. In \bibinfo{booktitle}{\emph{Proceedings of the 2023 CHI Conference on Human Factors in Computing Systems}} \emph{(\bibinfo{series}{CHI ’23})}. \bibinfo{publisher}{Association for Computing Machinery}, \bibinfo{address}{New York, NY, USA}, \bibinfo{pages}{1–18}.
\newblock
\showISBNx{978-1-4503-9421-5}
\href{https://doi.org/10.1145/3544548.3581359}{doi:\nolinkurl{10.1145/3544548.3581359}}


\bibitem[Iachini et~al\mbox{.}(2014)]%
        {Iachini_Ruggiero_Ruotolo_2014}
\bibfield{author}{\bibinfo{person}{Tina Iachini}, \bibinfo{person}{Gennaro Ruggiero}, {and} \bibinfo{person}{Francesco Ruotolo}.} \bibinfo{year}{2014}\natexlab{}.
\newblock \showarticletitle{Does blindness affect egocentric and allocentric frames of reference in small and large scale spaces?}
\newblock \bibinfo{journal}{\emph{Behavioural Brain Research}}  \bibinfo{volume}{273} (\bibinfo{date}{Oct.} \bibinfo{year}{2014}), \bibinfo{pages}{73–81}.
\newblock
\showISSN{01664328}
\href{https://doi.org/10.1016/j.bbr.2014.07.032}{doi:\nolinkurl{10.1016/j.bbr.2014.07.032}}


\bibitem[Ibrahim et~al\mbox{.}(2024)]%
        {Ibrahim_Ali_Mahmoud_2024}
\bibfield{author}{\bibinfo{person}{Anwar Ibrahim}, \bibinfo{person}{Hikmat~H. Ali}, {and} \bibinfo{person}{Zainab Mahmoud}.} \bibinfo{year}{2024}\natexlab{}.
\newblock \showarticletitle{Perception beyond sight: Investigating the cognitive maps of congenitally blind individuals in urban environments}.
\newblock \bibinfo{journal}{\emph{Frontiers of Architectural Research}} \bibinfo{volume}{13}, \bibinfo{number}{4} (\bibinfo{date}{Aug.} \bibinfo{year}{2024}), \bibinfo{pages}{809–821}.
\newblock
\showISSN{20952635}
\href{https://doi.org/10.1016/j.foar.2024.02.009}{doi:\nolinkurl{10.1016/j.foar.2024.02.009}}


\bibitem[Ishikawa and Montello(2006)]%
        {Ishikawa_Montello_2006}
\bibfield{author}{\bibinfo{person}{Toru Ishikawa} {and} \bibinfo{person}{Daniel~R. Montello}.} \bibinfo{year}{2006}\natexlab{}.
\newblock \showarticletitle{Spatial knowledge acquisition from direct experience in the environment: Individual differences in the development of metric knowledge and the integration of separately learned places}.
\newblock \bibinfo{journal}{\emph{Cognitive Psychology}} \bibinfo{volume}{52}, \bibinfo{number}{2} (\bibinfo{year}{2006}), \bibinfo{pages}{93–129}.
\newblock
\showISSN{0010-0285}
\href{https://doi.org/10.1016/j.cogpsych.2005.08.003}{doi:\nolinkurl{10.1016/j.cogpsych.2005.08.003}}


\bibitem[Ivanchev et~al\mbox{.}(2014)]%
        {Ivanchev_Zinke_Lucke_2014}
\bibfield{author}{\bibinfo{person}{Mihail Ivanchev}, \bibinfo{person}{Francis Zinke}, {and} \bibinfo{person}{Ulrike Lucke}.} \bibinfo{year}{2014}\natexlab{}.
\newblock \bibinfo{booktitle}{\emph{Pre-journey Visualization of Travel Routes for the Blind on Refreshable Interactive Tactile Displays}}. \bibinfo{series}{Lecture Notes in Computer Science}, Vol.~\bibinfo{volume}{8548}.
\newblock \bibinfo{publisher}{Springer International Publishing}, \bibinfo{address}{Cham}, \bibinfo{pages}{81–88}.
\newblock
\showISBNx{978-3-319-08598-2}
\href{https://doi.org/10.1007/978-3-319-08599-9_13}{doi:\nolinkurl{10.1007/978-3-319-08599-9_13}}


\bibitem[Jacobson and Kitchin(1997)]%
        {Jacobson_Kitchin_1997}
\bibfield{author}{\bibinfo{person}{R~Dan Jacobson} {and} \bibinfo{person}{Robert~M Kitchin}.} \bibinfo{year}{1997}\natexlab{}.
\newblock \showarticletitle{GIS and people with visual impairments or blindness: Exploring the potential for education, orientation, and navigation}.
\newblock \bibinfo{journal}{\emph{Transactions in GIS}} \bibinfo{volume}{2}, \bibinfo{number}{4} (\bibinfo{date}{Dec.} \bibinfo{year}{1997}), \bibinfo{pages}{315–332}.
\newblock
\showISSN{13611682}
\href{https://doi.org/10.1111/j.1467-9671.1997.tb00060.x}{doi:\nolinkurl{10.1111/j.1467-9671.1997.tb00060.x}}


\bibitem[Jain et~al\mbox{.}(2026)]%
        {Jain_Findlater_Gleason_2025}
\bibfield{author}{\bibinfo{person}{Gaurav Jain}, \bibinfo{person}{Leah Findlater}, {and} \bibinfo{person}{Cole Gleason}.} \bibinfo{year}{2026}\natexlab{}.
\newblock \showarticletitle{SceneScout: Towards AI-Driven Access to Street Level Imagery for Blind Users}. In \bibinfo{booktitle}{\emph{Proceedings of the 2026 CHI Conference on Human Factors in Computing Systems}} \emph{(\bibinfo{series}{CHI '26})}. \bibinfo{publisher}{Association for Computing Machinery}, \bibinfo{address}{New York, NY, USA}, Article \bibinfo{articleno}{1415}, \bibinfo{numpages}{22}~pages.
\newblock
\showISBNx{9798400722783}
\href{https://doi.org/10.1145/3772318.3790449}{doi:\nolinkurl{10.1145/3772318.3790449}}


\bibitem[Jain et~al\mbox{.}(2023)]%
        {Jain_Teng_Cho_Xing_Aziz_Smith_2023}
\bibfield{author}{\bibinfo{person}{Gaurav Jain}, \bibinfo{person}{Yuanyang Teng}, \bibinfo{person}{Dong~Heon Cho}, \bibinfo{person}{Yunhao Xing}, \bibinfo{person}{Maryam Aziz}, {and} \bibinfo{person}{Brian~A. Smith}.} \bibinfo{year}{2023}\natexlab{}.
\newblock \showarticletitle{“I Want to Figure Things Out”: Supporting Exploration in Navigation for People with Visual Impairments}.
\newblock \bibinfo{journal}{\emph{Proceedings of the ACM on Human-Computer Interaction}} \bibinfo{volume}{7}, \bibinfo{number}{CSCW1} (\bibinfo{date}{Apr.} \bibinfo{year}{2023}), \bibinfo{pages}{1–28}.
\newblock
\showISSN{2573-0142}
\href{https://doi.org/10.1145/3579496}{doi:\nolinkurl{10.1145/3579496}}


\bibitem[Jiang et~al\mbox{.}(2025)]%
        {Jiang_Fan_Xie_Kuang_Zhang_Fan_2025}
\bibfield{author}{\bibinfo{person}{Chutian Jiang}, \bibinfo{person}{Yinan Fan}, \bibinfo{person}{Junan Xie}, \bibinfo{person}{Emily Kuang}, \bibinfo{person}{Kaihao Zhang}, {and} \bibinfo{person}{Mingming Fan}.} \bibinfo{year}{2025}\natexlab{}.
\newblock \showarticletitle{LLM-powered assistant with electrotactile feedback to assist blind and low vision people with maps and routes preview}.
\newblock \bibinfo{journal}{\emph{International Journal of Human-Computer Studies}} (\bibinfo{date}{Nov.} \bibinfo{year}{2025}), \bibinfo{pages}{103682}.
\newblock
\showISSN{1071-5819}
\href{https://doi.org/10.1016/j.ijhcs.2025.103682}{doi:\nolinkurl{10.1016/j.ijhcs.2025.103682}}


\bibitem[Kaklanis et~al\mbox{.}(2013a)]%
        {Kaklanis_Votis_Tzovaras_2013a}
\bibfield{author}{\bibinfo{person}{Nikolaos Kaklanis}, \bibinfo{person}{Konstantinos Votis}, {and} \bibinfo{person}{Dimitrios Tzovaras}.} \bibinfo{year}{2013}\natexlab{a}.
\newblock \showarticletitle{A mobile interactive maps application for a visually impaired audience}. In \bibinfo{booktitle}{\emph{Proceedings of the 10th International Cross-Disciplinary Conference on Web Accessibility}} \emph{(\bibinfo{series}{W4A ’13})}. \bibinfo{publisher}{Association for Computing Machinery}, \bibinfo{address}{New York, NY, USA}, \bibinfo{pages}{1–2}.
\newblock
\showISBNx{978-1-4503-1844-0}
\href{https://doi.org/10.1145/2461121.2461152}{doi:\nolinkurl{10.1145/2461121.2461152}}


\bibitem[Kaklanis et~al\mbox{.}(2013b)]%
        {Kaklanis_Votis_Tzovaras_2013b}
\bibfield{author}{\bibinfo{person}{Nikolaos Kaklanis}, \bibinfo{person}{Konstantinos Votis}, {and} \bibinfo{person}{Dimitrios Tzovaras}.} \bibinfo{year}{2013}\natexlab{b}.
\newblock \showarticletitle{Open Touch/Sound Maps: A system to convey street data through haptic and auditory feedback}.
\newblock \bibinfo{journal}{\emph{Computers \& Geosciences}}  \bibinfo{volume}{57} (\bibinfo{date}{Aug.} \bibinfo{year}{2013}), \bibinfo{pages}{59–67}.
\newblock
\showISSN{00983004}
\href{https://doi.org/10.1016/j.cageo.2013.03.005}{doi:\nolinkurl{10.1016/j.cageo.2013.03.005}}


\bibitem[Kane et~al\mbox{.}(2008)]%
        {kanesliderule}
\bibfield{author}{\bibinfo{person}{Shaun~K. Kane}, \bibinfo{person}{Jeffrey~P. Bigham}, {and} \bibinfo{person}{Jacob~O. Wobbrock}.} \bibinfo{year}{2008}\natexlab{}.
\newblock \showarticletitle{Slide rule: making mobile touch screens accessible to blind people using multi-touch interaction techniques}. In \bibinfo{booktitle}{\emph{Proceedings of the 10th International ACM SIGACCESS Conference on Computers and Accessibility}} (Halifax, Nova Scotia, Canada) \emph{(\bibinfo{series}{Assets '08})}. \bibinfo{publisher}{Association for Computing Machinery}, \bibinfo{address}{New York, NY, USA}, \bibinfo{pages}{73–80}.
\newblock
\showISBNx{9781595939760}
\href{https://doi.org/10.1145/1414471.1414487}{doi:\nolinkurl{10.1145/1414471.1414487}}


\bibitem[Kane et~al\mbox{.}(2011)]%
        {kaneaccessoverlays}
\bibfield{author}{\bibinfo{person}{Shaun~K. Kane}, \bibinfo{person}{Meredith~Ringel Morris}, \bibinfo{person}{Annuska~Z. Perkins}, \bibinfo{person}{Daniel Wigdor}, \bibinfo{person}{Richard~E. Ladner}, {and} \bibinfo{person}{Jacob~O. Wobbrock}.} \bibinfo{year}{2011}\natexlab{}.
\newblock \showarticletitle{Access overlays: improving non-visual access to large touch screens for blind users}. In \bibinfo{booktitle}{\emph{Proceedings of the 24th Annual ACM Symposium on User Interface Software and Technology}} (Santa Barbara, California, USA) \emph{(\bibinfo{series}{UIST '11})}. \bibinfo{publisher}{Association for Computing Machinery}, \bibinfo{address}{New York, NY, USA}, \bibinfo{pages}{273–282}.
\newblock
\showISBNx{9781450307161}
\href{https://doi.org/10.1145/2047196.2047232}{doi:\nolinkurl{10.1145/2047196.2047232}}


\bibitem[Kim and Lee(2020)]%
        {Kim_Lee_2020}
\bibfield{author}{\bibinfo{person}{Sangyeon Kim} {and} \bibinfo{person}{Sangwon Lee}.} \bibinfo{year}{2020}\natexlab{}.
\newblock \showarticletitle{Smash the dichotomy of Skeuomorphism and flat design: Designing an affordable interface to correspond with the human perceptuomotor process}.
\newblock \bibinfo{journal}{\emph{International Journal of Human-Computer Studies}}  \bibinfo{volume}{141} (\bibinfo{date}{Sept.} \bibinfo{year}{2020}), \bibinfo{pages}{102435}.
\newblock
\showISSN{1071-5819}
\href{https://doi.org/10.1016/j.ijhcs.2020.102435}{doi:\nolinkurl{10.1016/j.ijhcs.2020.102435}}


\bibitem[Klatzky(1998)]%
        {Klatzky_1998}
\bibfield{author}{\bibinfo{person}{Roberta~L. Klatzky}.} \bibinfo{year}{1998}\natexlab{}.
\newblock \bibinfo{booktitle}{\emph{Allocentric and Egocentric Spatial Representations: Definitions, Distinctions, and Interconnections}}. \bibinfo{series}{Lecture Notes in Computer Science}, Vol.~\bibinfo{volume}{1404}.
\newblock \bibinfo{publisher}{Springer Berlin Heidelberg}, \bibinfo{address}{Berlin, Heidelberg}, \bibinfo{pages}{1–17}.
\newblock
\showISBNx{978-3-540-64603-7}
\href{https://doi.org/10.1007/3-540-69342-4_1}{doi:\nolinkurl{10.1007/3-540-69342-4_1}}


\bibitem[Kohl and Finkelstein(2008)]%
        {PhysRev}
\bibfield{author}{\bibinfo{person}{Patrick~B. Kohl} {and} \bibinfo{person}{Noah~D. Finkelstein}.} \bibinfo{year}{2008}\natexlab{}.
\newblock \showarticletitle{Patterns of multiple representation use by experts and novices during physics problem solving}.
\newblock \bibinfo{journal}{\emph{Phys. Rev. ST Phys. Educ. Res.}}  \bibinfo{volume}{4} (\bibinfo{date}{Jun} \bibinfo{year}{2008}), \bibinfo{pages}{010111}.
\newblock
Issue 1.
\href{https://doi.org/10.1103/PhysRevSTPER.4.010111}{doi:\nolinkurl{10.1103/PhysRevSTPER.4.010111}}


\bibitem[Koustriava et~al\mbox{.}(2025)]%
        {Koustriava_Chronopoulou_Fountouki_Papadopoulos_2025}
\bibfield{author}{\bibinfo{person}{Eleni Koustriava}, \bibinfo{person}{Elena Chronopoulou}, \bibinfo{person}{Christina Fountouki}, {and} \bibinfo{person}{Konstantinos Papadopoulos}.} \bibinfo{year}{2025}\natexlab{}.
\newblock \showarticletitle{Study of the free movement of individuals with visual impairments in a city center: Comparison with the free movement of sighted individuals}.
\newblock \bibinfo{journal}{\emph{British Journal of Visual Impairment}} (\bibinfo{date}{Aug.} \bibinfo{year}{2025}), \bibinfo{pages}{02646196251360204}.
\newblock
\showISSN{0264-6196}
\href{https://doi.org/10.1177/02646196251360204}{doi:\nolinkurl{10.1177/02646196251360204}}


\bibitem[Lahav et~al\mbox{.}(2011)]%
        {Lahav_Schloerb_Kumar_Srinivasan_2011}
\bibfield{author}{\bibinfo{person}{Orly Lahav}, \bibinfo{person}{David~W. Schloerb}, \bibinfo{person}{Siddarth Kumar}, {and} \bibinfo{person}{Mandayam~A. Srinivasan}.} \bibinfo{year}{2011}\natexlab{}.
\newblock \showarticletitle{A Virtual Map to Support People Who are Blind in Navigation through Real Spaces}.
\newblock \bibinfo{journal}{\emph{Journal of Special Education Technology}} \bibinfo{volume}{26}, \bibinfo{number}{4} (\bibinfo{date}{Dec.} \bibinfo{year}{2011}), \bibinfo{pages}{41–57}.
\newblock
\showISSN{0162-6434}
\href{https://doi.org/10.1177/016264341102600404}{doi:\nolinkurl{10.1177/016264341102600404}}


\bibitem[Li et~al\mbox{.}(2025)]%
        {Li_Pang_Labbe_Eisenberg_Hosseini_Froehlich_2025}
\bibfield{author}{\bibinfo{person}{Chu Li}, \bibinfo{person}{Rock~Yuren Pang}, \bibinfo{person}{Delphine Labb{\'e}}, \bibinfo{person}{Yochai Eisenberg}, \bibinfo{person}{Maryam Hosseini}, {and} \bibinfo{person}{Jon~E. Froehlich}.} \bibinfo{year}{2025}\natexlab{}.
\newblock \showarticletitle{Accessibility for Whom? Perceptions of Mobility Barriers Across Disability Groups and Implications for Designing Personalized Maps}. In \bibinfo{booktitle}{\emph{Proceedings of the 2025 CHI Conference on Human Factors in Computing Systems}} \emph{(\bibinfo{series}{CHI '25})}. \bibinfo{publisher}{Association for Computing Machinery}, \bibinfo{address}{New York, NY, USA}, Article \bibinfo{articleno}{44}, \bibinfo{numpages}{19}~pages.
\newblock
\showISBNx{9798400713941}
\href{https://doi.org/10.1145/3706598.3713421}{doi:\nolinkurl{10.1145/3706598.3713421}}


\bibitem[Li et~al\mbox{.}(2024)]%
        {Li_Pang_Sharif_ChhedaKothary_2024}
\bibfield{author}{\bibinfo{person}{Chu Li}, \bibinfo{person}{Rock~Yuren Pang}, \bibinfo{person}{Ather Sharif}, {and} \bibinfo{person}{Arnavi Chheda-Kothary}.} \bibinfo{year}{2024}\natexlab{}.
\newblock \showarticletitle{AltGeoViz: Facilitating Accessible Geovisualization}. In \bibinfo{booktitle}{\emph{2024 IEEE Visualization and Visual Analytics (VIS)}}. \bibinfo{publisher}{IEEE}, \bibinfo{pages}{61--65}.
\newblock
\href{https://doi.org/10.1109/VIS55277.2024.00020}{doi:\nolinkurl{10.1109/VIS55277.2024.00020}}


\bibitem[Li et~al\mbox{.}(2026)]%
        {Li_chuchulietal_2026}
\bibfield{author}{\bibinfo{person}{Chu Li}, \bibinfo{person}{Rock Yuren~Pang}, \bibinfo{person}{Arnavi Chheda-Kothary}, \bibinfo{person}{Ather Sharif}, \bibinfo{person}{Henok Assalif}, \bibinfo{person}{Jeffrey Heer}, {and} \bibinfo{person}{Jon E.~Froehlich}.} \bibinfo{year}{2026}\natexlab{}.
\newblock \showarticletitle{GeoVisA11y: An AI-based Geovisualization Question-Answering System for Screen-Reader Users}. In \bibinfo{booktitle}{\emph{Proceedings of the 2026 CHI Conference on Human Factors in Computing Systems}} \emph{(\bibinfo{series}{CHI '26})}. \bibinfo{publisher}{Association for Computing Machinery}, \bibinfo{address}{New York, NY, USA}, Article \bibinfo{articleno}{463}, \bibinfo{numpages}{17}~pages.
\newblock
\showISBNx{9798400722783}
\href{https://doi.org/10.1145/3772318.3790334}{doi:\nolinkurl{10.1145/3772318.3790334}}


\bibitem[MacEachren(2004)]%
        {MacEachren_2004}
\bibfield{author}{\bibinfo{person}{Alan~M. MacEachren}.} \bibinfo{year}{2004}\natexlab{}.
\newblock \bibinfo{booktitle}{\emph{How Maps Work: Representation, Visualization, and Design}}.
\newblock \bibinfo{publisher}{Guilford Press}.
\newblock
\showISBNx{978-1-57230-040-8}


\bibitem[Manzoni et~al\mbox{.}(2025)]%
        {Manzoni_Mascetti_Ahmetovic_Crabb_Coughlan_2025}
\bibfield{author}{\bibinfo{person}{Matteo Manzoni}, \bibinfo{person}{Sergio Mascetti}, \bibinfo{person}{Dragan Ahmetovic}, \bibinfo{person}{Ryan Crabb}, {and} \bibinfo{person}{James~M. Coughlan}.} \bibinfo{year}{2025}\natexlab{}.
\newblock \showarticletitle{MapIO: a Gestural and Conversational Interface for Tactile Maps}.
\newblock \bibinfo{journal}{\emph{IEEE Access}} (\bibinfo{year}{2025}), \bibinfo{pages}{1–1}.
\newblock
\showISSN{2169-3536}
\href{https://doi.org/10.1109/ACCESS.2025.3566286}{doi:\nolinkurl{10.1109/ACCESS.2025.3566286}}


\bibitem[Marriott et~al\mbox{.}(2018)]%
        {marriottImmersiveAnalyticsTime2018}
\bibfield{author}{\bibinfo{person}{Kim Marriott}, \bibinfo{person}{Jian Chen}, \bibinfo{person}{Marcel Hlawatsch}, \bibinfo{person}{Takayuki Itoh}, \bibinfo{person}{Miguel~A. Nacenta}, \bibinfo{person}{Guido Reina}, {and} \bibinfo{person}{Wolfgang Stuerzlinger}.} \bibinfo{year}{2018}\natexlab{}.
\newblock \showarticletitle{Immersive {Analytics}: {Time} to {Reconsider} the {Value} of {3D} for {Information} {Visualisation}}.
\newblock In \bibinfo{booktitle}{\emph{Immersive {Analytics}}}, \bibfield{editor}{\bibinfo{person}{Kim Marriott}, \bibinfo{person}{Falk Schreiber}, \bibinfo{person}{Tim Dwyer}, \bibinfo{person}{Karsten Klein}, \bibinfo{person}{Nathalie~Henry Riche}, \bibinfo{person}{Takayuki Itoh}, \bibinfo{person}{Wolfgang Stuerzlinger}, {and} \bibinfo{person}{Bruce~H. Thomas}} (Eds.). \bibinfo{publisher}{Springer International Publishing}, \bibinfo{address}{Cham}, \bibinfo{pages}{25--55}.
\newblock
\showISBNx{978-3-030-01388-2}
\href{https://doi.org/10.1007/978-3-030-01388-2_2}{doi:\nolinkurl{10.1007/978-3-030-01388-2_2}}


\bibitem[Martolini et~al\mbox{.}(2020)]%
        {Martolini_Cappagli_Luparia_Signorini_Gori_2020}
\bibfield{author}{\bibinfo{person}{Chiara Martolini}, \bibinfo{person}{Giulia Cappagli}, \bibinfo{person}{Antonella Luparia}, \bibinfo{person}{Sabrina Signorini}, {and} \bibinfo{person}{Monica Gori}.} \bibinfo{year}{2020}\natexlab{}.
\newblock \showarticletitle{The Impact of Vision Loss on Allocentric Spatial Coding}.
\newblock \bibinfo{journal}{\emph{Frontiers in Neuroscience}}  \bibinfo{volume}{14} (\bibinfo{date}{June} \bibinfo{year}{2020}), \bibinfo{pages}{565}.
\newblock
\showISSN{1662-4548}
\href{https://doi.org/10.3389/fnins.2020.00565}{doi:\nolinkurl{10.3389/fnins.2020.00565}}


\bibitem[McGill et~al\mbox{.}(2020)]%
        {McGill_Brewster_McGookin_Wilson_2020}
\bibfield{author}{\bibinfo{person}{Mark McGill}, \bibinfo{person}{Stephen Brewster}, \bibinfo{person}{David McGookin}, {and} \bibinfo{person}{Graham Wilson}.} \bibinfo{year}{2020}\natexlab{}.
\newblock \showarticletitle{Acoustic Transparency and the Changing Soundscape of Auditory Mixed Reality}. In \bibinfo{booktitle}{\emph{Proceedings of the 2020 CHI Conference on Human Factors in Computing Systems}} \emph{(\bibinfo{series}{CHI ’20})}. \bibinfo{publisher}{Association for Computing Machinery}, \bibinfo{address}{New York, NY, USA}, \bibinfo{pages}{1–16}.
\newblock
\showISBNx{978-1-4503-6708-0}
\href{https://doi.org/10.1145/3313831.3376702}{doi:\nolinkurl{10.1145/3313831.3376702}}


\bibitem[Messeri and Crockett(2024)]%
        {Messeri_Crockett_2024}
\bibfield{author}{\bibinfo{person}{Lisa Messeri} {and} \bibinfo{person}{M.~J. Crockett}.} \bibinfo{year}{2024}\natexlab{}.
\newblock \showarticletitle{Artificial intelligence and illusions of understanding in scientific research}.
\newblock \bibinfo{journal}{\emph{Nature}} \bibinfo{volume}{627}, \bibinfo{number}{8002} (\bibinfo{date}{Mar.} \bibinfo{year}{2024}), \bibinfo{pages}{49–58}.
\newblock
\showISSN{1476-4687}
\href{https://doi.org/10.1038/s41586-024-07146-0}{doi:\nolinkurl{10.1038/s41586-024-07146-0}}


\bibitem[Microsoft({[n.\,d.]})]%
        {MicrosoftSoundScape}
\bibfield{author}{\bibinfo{person}{Microsoft}.} \bibinfo{year}{[n.\,d.]}\natexlab{}.
\newblock \bibinfo{title}{Microsoft Soundscape}.
\newblock
\urldef\tempurl%
\url{https://www.microsoft.com/en-us/research/product/soundscape/}
\showURL{%
\tempurl}


\bibitem[Moore(2022)]%
        {Moore_2022}
\bibfield{author}{\bibinfo{person}{Ben Moore}.} \bibinfo{year}{2022}\natexlab{}.
\newblock \bibinfo{booktitle}{\emph{The Flâneur}}.
\newblock \bibinfo{publisher}{Palgrave Macmillan, Cham}, \bibinfo{pages}{661–666}.
\newblock
\showISBNx{978-3-319-62419-8}
\href{https://doi.org/10.1007/978-3-319-62419-8\_23}{doi:\nolinkurl{10.1007/978-3-319-62419-8\_23}}


\bibitem[Mou et~al\mbox{.}(2004)]%
        {Mou_McNamara_ChristineMValiquette_Rump_2004}
\bibfield{author}{\bibinfo{person}{Weimin Mou}, \bibinfo{person}{Timothy~P. McNamara}, \bibinfo{person}{Christine~M. Valiquette}, {and} \bibinfo{person}{Bj{\"o}rn Rump}.} \bibinfo{year}{2004}\natexlab{}.
\newblock \showarticletitle{Allocentric and Egocentric Updating of Spatial Memories}.
\newblock \bibinfo{journal}{\emph{Journal of Experimental Psychology. Learning, Memory \& Cognition}} \bibinfo{volume}{30}, \bibinfo{number}{1} (\bibinfo{date}{Jan.} \bibinfo{year}{2004}), \bibinfo{pages}{142–157}.
\newblock
\showISSN{02787393}
\href{https://doi.org/10.1037/0278-7393.30.1.142}{doi:\nolinkurl{10.1037/0278-7393.30.1.142}}


\bibitem[Oh et~al\mbox{.}(2021)]%
        {Oh_Joh_Lee_2021}
\bibfield{author}{\bibinfo{person}{Uran Oh}, \bibinfo{person}{Hwayeon Joh}, {and} \bibinfo{person}{YunJung Lee}.} \bibinfo{year}{2021}\natexlab{}.
\newblock \showarticletitle{Image Accessibility for Screen Reader Users: A Systematic Review and a Road Map}.
\newblock \bibinfo{journal}{\emph{Electronics}} \bibinfo{volume}{10}, \bibinfo{number}{8} (\bibinfo{date}{Jan.} \bibinfo{year}{2021}), \bibinfo{pages}{953}.
\newblock
\showISSN{2079-9292}
\href{https://doi.org/10.3390/electronics10080953}{doi:\nolinkurl{10.3390/electronics10080953}}


\bibitem[Ohuchi et~al\mbox{.}(2006)]%
        {Ohuchi_Iwaya_Suzuki_Munekata_2006}
\bibfield{author}{\bibinfo{person}{Makoto Ohuchi}, \bibinfo{person}{Yukio Iwaya}, \bibinfo{person}{Yoiti Suzuki}, {and} \bibinfo{person}{Tetsuya Munekata}.} \bibinfo{year}{2006}\natexlab{}.
\newblock \showarticletitle{Cognitive-Map Formation of Blind Persons in a Virtual Sound Environment}. In \bibinfo{booktitle}{\emph{Proceedings of the 12th International Conference on Auditory Display (ICAD)}}. \bibinfo{address}{London, UK}.
\newblock
\urldef\tempurl%
\url{https://repository.gatech.edu/bitstreams/a742ffbd-0fc2-4007-bed0-e1639039af5d/download}
\showURL{%
\tempurl}


\bibitem[Ottink et~al\mbox{.}(2022)]%
        {Ottink_Buimer_VanRaalte_Doeller_VanDerGeest_VanWezel_2022}
\bibfield{author}{\bibinfo{person}{Loes Ottink}, \bibinfo{person}{Hendrik Buimer}, \bibinfo{person}{Bram Van~Raalte}, \bibinfo{person}{Christian~F. Doeller}, \bibinfo{person}{Thea~M. Van Der~Geest}, {and} \bibinfo{person}{Richard~J.A. Van~Wezel}.} \bibinfo{year}{2022}\natexlab{}.
\newblock \showarticletitle{Cognitive map formation supported by auditory, haptic, and multimodal information in persons with blindness}.
\newblock \bibinfo{journal}{\emph{Neuroscience \& Biobehavioral Reviews}}  \bibinfo{volume}{140} (\bibinfo{date}{Sept.} \bibinfo{year}{2022}), \bibinfo{pages}{104797}.
\newblock
\showISSN{01497634}
\href{https://doi.org/10.1016/j.neubiorev.2022.104797}{doi:\nolinkurl{10.1016/j.neubiorev.2022.104797}}


\bibitem[Paladugu et~al\mbox{.}(2010)]%
        {Paladugu_Wang_Li_2010}
\bibfield{author}{\bibinfo{person}{Devi~Archana Paladugu}, \bibinfo{person}{Zheshen Wang}, {and} \bibinfo{person}{Baoxin Li}.} \bibinfo{year}{2010}\natexlab{}.
\newblock \showarticletitle{On presenting audio-tactile maps to visually impaired users for getting directions}. In \bibinfo{booktitle}{\emph{CHI ’10 Extended Abstracts on Human Factors in Computing Systems}} \emph{(\bibinfo{series}{CHI EA ’10})}. \bibinfo{publisher}{Association for Computing Machinery}, \bibinfo{address}{New York, NY, USA}, \bibinfo{pages}{3955–3960}.
\newblock
\showISBNx{978-1-60558-930-5}
\href{https://doi.org/10.1145/1753846.1754085}{doi:\nolinkurl{10.1145/1753846.1754085}}


\bibitem[Parente and Bishop(2003)]%
        {Parente_Bishop}
\bibfield{author}{\bibinfo{person}{Peter Parente} {and} \bibinfo{person}{Gary Bishop}.} \bibinfo{year}{2003}\natexlab{}.
\newblock \showarticletitle{BATS: The Blind Audio Tactile Mapping System}.
\newblock  (\bibinfo{year}{2003}).
\newblock


\bibitem[Parnafes and Disessa(2004)]%
        {Parnafes_Disessa_2004}
\bibfield{author}{\bibinfo{person}{Orit Parnafes} {and} \bibinfo{person}{Andrea Disessa}.} \bibinfo{year}{2004}\natexlab{}.
\newblock \showarticletitle{Relations between Types of Reasoning and Computational Representations}.
\newblock \bibinfo{journal}{\emph{International Journal of Computers for Mathematical Learning}} \bibinfo{volume}{9}, \bibinfo{number}{3} (\bibinfo{date}{Sept.} \bibinfo{year}{2004}), \bibinfo{pages}{251–280}.
\newblock
\showISSN{1573-1766}
\href{https://doi.org/10.1007/s10758-004-3794-7}{doi:\nolinkurl{10.1007/s10758-004-3794-7}}


\bibitem[Pasqualotto et~al\mbox{.}(2013)]%
        {Pasqualotto_Spiller_Jansari_Proulx_2013}
\bibfield{author}{\bibinfo{person}{Achille Pasqualotto}, \bibinfo{person}{Mary~Jane Spiller}, \bibinfo{person}{Ashok~S. Jansari}, {and} \bibinfo{person}{Michael~J. Proulx}.} \bibinfo{year}{2013}\natexlab{}.
\newblock \showarticletitle{Visual experience facilitates allocentric spatial representation}.
\newblock \bibinfo{journal}{\emph{Behavioural Brain Research}}  \bibinfo{volume}{236} (\bibinfo{date}{Jan.} \bibinfo{year}{2013}), \bibinfo{pages}{175–179}.
\newblock
\showISSN{0166-4328}
\href{https://doi.org/10.1016/j.bbr.2012.08.042}{doi:\nolinkurl{10.1016/j.bbr.2012.08.042}}


\bibitem[Poppinga et~al\mbox{.}(2011)]%
        {Poppinga_Magnusson_Pielot_Rassmus-Grohn_2011}
\bibfield{author}{\bibinfo{person}{Benjamin Poppinga}, \bibinfo{person}{Charlotte Magnusson}, \bibinfo{person}{Martin Pielot}, {and} \bibinfo{person}{Kirsten Rassmus-Gröhn}.} \bibinfo{year}{2011}\natexlab{}.
\newblock \showarticletitle{TouchOver map: audio-tactile exploration of interactive maps}. In \bibinfo{booktitle}{\emph{Proceedings of the 13th International Conference on Human Computer Interaction with Mobile Devices and Services}}. \bibinfo{publisher}{ACM}, \bibinfo{address}{Stockholm Sweden}, \bibinfo{pages}{545–550}.
\newblock
\showISBNx{978-1-4503-0541-9}
\href{https://doi.org/10.1145/2037373.2037458}{doi:\nolinkurl{10.1145/2037373.2037458}}


\bibitem[Quinones et~al\mbox{.}(2011)]%
        {Quinones_Greene_Yang_Newman_2011}
\bibfield{author}{\bibinfo{person}{Pablo-Alejandro Quinones}, \bibinfo{person}{Tammy Greene}, \bibinfo{person}{Rayoung Yang}, {and} \bibinfo{person}{Mark Newman}.} \bibinfo{year}{2011}\natexlab{}.
\newblock \showarticletitle{Supporting visually impaired navigation: a needs-finding study}. In \bibinfo{booktitle}{\emph{CHI ’11 Extended Abstracts on Human Factors in Computing Systems}}. \bibinfo{publisher}{ACM}, \bibinfo{address}{Vancouver BC Canada}, \bibinfo{pages}{1645–1650}.
\newblock
\showISBNx{978-1-4503-0268-5}
\href{https://doi.org/10.1145/1979742.1979822}{doi:\nolinkurl{10.1145/1979742.1979822}}


\bibitem[Sargsyan et~al\mbox{.}(2023)]%
        {Sargsyan_Oriola_Mace_Serrano_Jouffrais_2023}
\bibfield{author}{\bibinfo{person}{Elen Sargsyan}, \bibinfo{person}{Bernard Oriola}, \bibinfo{person}{Marc J-M Macé}, \bibinfo{person}{Marcos Serrano}, {and} \bibinfo{person}{Christophe Jouffrais}.} \bibinfo{year}{2023}\natexlab{}.
\newblock \showarticletitle{3D Printed Interactive Multi-Storey Model for People with Visual Impairments}. In \bibinfo{booktitle}{\emph{Proceedings of the 2023 CHI Conference on Human Factors in Computing Systems}} \emph{(\bibinfo{series}{CHI ’23})}. \bibinfo{publisher}{Association for Computing Machinery}, \bibinfo{address}{New York, NY, USA}, \bibinfo{pages}{1–15}.
\newblock
\showISBNx{978-1-4503-9421-5}
\href{https://doi.org/10.1145/3544548.3581304}{doi:\nolinkurl{10.1145/3544548.3581304}}


\bibitem[Schiewe(2018)]%
        {Schiewe_2018}
\bibfield{author}{\bibinfo{person}{Jochen Schiewe}.} \bibinfo{year}{2018}\natexlab{}.
\newblock \showarticletitle{Task-Oriented Visualization Approaches for Landscape and Urban Change Analysis}.
\newblock \bibinfo{journal}{\emph{ISPRS International Journal of Geo-Information}} \bibinfo{volume}{7}, \bibinfo{number}{8} (\bibinfo{date}{Aug.} \bibinfo{year}{2018}), \bibinfo{pages}{288}.
\newblock
\showISSN{2220-9964}
\href{https://doi.org/10.3390/ijgi7080288}{doi:\nolinkurl{10.3390/ijgi7080288}}


\bibitem[Schinazi et~al\mbox{.}(2016)]%
        {Schinazi_Thrash_Chebat_2016}
\bibfield{author}{\bibinfo{person}{Victor~R. Schinazi}, \bibinfo{person}{Tyler Thrash}, {and} \bibinfo{person}{Daniel‐Robert Chebat}.} \bibinfo{year}{2016}\natexlab{}.
\newblock \showarticletitle{Spatial navigation by congenitally blind individuals}.
\newblock \bibinfo{journal}{\emph{Wiley Interdisciplinary Reviews. Cognitive Science}} \bibinfo{volume}{7}, \bibinfo{number}{1} (\bibinfo{date}{Jan.} \bibinfo{year}{2016}), \bibinfo{pages}{37–58}.
\newblock
\showISSN{1939-5078}
\href{https://doi.org/10.1002/wcs.1375}{doi:\nolinkurl{10.1002/wcs.1375}}


\bibitem[Schmitz and Ertl(2012)]%
        {Schmitz_Ertl_2012}
\bibfield{author}{\bibinfo{person}{Bernhard Schmitz} {and} \bibinfo{person}{Thomas Ertl}.} \bibinfo{year}{2012}\natexlab{}.
\newblock \showarticletitle{Interactively Displaying Maps on a Tactile Graphics Display}.
\newblock  (\bibinfo{year}{2012}).
\newblock
\urldef\tempurl%
\url{http://ceur-ws.org/Vol-888/SKALID2012_Schmitz.pdf}
\showURL{%
\tempurl}


\bibitem[Setti et~al\mbox{.}(2022)]%
        {Setti_Cuturi_Cocchi_Gori_2022}
\bibfield{author}{\bibinfo{person}{Walter Setti}, \bibinfo{person}{Luigi~F. Cuturi}, \bibinfo{person}{Elena Cocchi}, {and} \bibinfo{person}{Monica Gori}.} \bibinfo{year}{2022}\natexlab{}.
\newblock \showarticletitle{Spatial Memory and Blindness: The Role of Visual Loss on the Exploration and Memorization of Spatialized Sounds}.
\newblock \bibinfo{journal}{\emph{Frontiers in Psychology}}  \bibinfo{volume}{13} (\bibinfo{date}{May} \bibinfo{year}{2022}).
\newblock
\showISSN{1664-1078}
\href{https://doi.org/10.3389/fpsyg.2022.784188}{doi:\nolinkurl{10.3389/fpsyg.2022.784188}}


\bibitem[Shimada et~al\mbox{.}(2010)]%
        {Shimada_Murase_Yamamoto_Uchida_Shimojo_Shimizu_2010}
\bibfield{author}{\bibinfo{person}{Shigenobu Shimada}, \bibinfo{person}{Haruka Murase}, \bibinfo{person}{Suguru Yamamoto}, \bibinfo{person}{Yusuke Uchida}, \bibinfo{person}{Makoto Shimojo}, {and} \bibinfo{person}{Yutaka Shimizu}.} \bibinfo{year}{2010}\natexlab{}.
\newblock \showarticletitle{Development of Directly Manipulable Tactile Graphic System with Audio Support Function}. In \bibinfo{booktitle}{\emph{Computers Helping People with Special Needs}} \emph{(\bibinfo{series}{Lecture Notes in Computer Science})}, \bibfield{editor}{\bibinfo{person}{Klaus Miesenberger}, \bibinfo{person}{Joachim Klaus}, \bibinfo{person}{Wolfgang Zagler}, {and} \bibinfo{person}{Arthur Karshmer}} (Eds.). \bibinfo{publisher}{Springer}, \bibinfo{address}{Berlin, Heidelberg}, \bibinfo{pages}{451–458}.
\newblock
\showISBNx{978-3-642-14100-3}
\href{https://doi.org/10.1007/978-3-642-14100-3_68}{doi:\nolinkurl{10.1007/978-3-642-14100-3_68}}


\bibitem[Siegel and White(1975)]%
        {Siegel_White_1975}
\bibfield{author}{\bibinfo{person}{Alexander~W. Siegel} {and} \bibinfo{person}{Sheldon~H. White}.} \bibinfo{year}{1975}\natexlab{}.
\newblock \bibinfo{booktitle}{\emph{The Development of Spatial Representations of Large-Scale Environments}}. \bibinfo{series}{Advances in Child Development and Behavior}, Vol.~\bibinfo{volume}{10}.
\newblock \bibinfo{publisher}{JAI}, \bibinfo{pages}{9–55}.
\newblock
\showISSN{0065-2407}
\href{https://doi.org/10.1016/S0065-2407(08)60007-5}{doi:\nolinkurl{10.1016/S0065-2407(08)60007-5}}


\bibitem[Simonnet and Vieilledent(2012)]%
        {Simonnet_Vieilledent_2012}
\bibfield{author}{\bibinfo{person}{Mathieu Simonnet} {and} \bibinfo{person}{Stéphane Vieilledent}.} \bibinfo{year}{2012}\natexlab{}.
\newblock \showarticletitle{Accuracy and Coordination of Spatial Frames of Reference during the Exploration of Virtual Maps: Interest for Orientation and Mobility of Blind People?}
\newblock \bibinfo{journal}{\emph{Advances in Human-Computer Interaction}} \bibinfo{volume}{2012}, \bibinfo{number}{1} (\bibinfo{year}{2012}), \bibinfo{pages}{835246}.
\newblock
\showISSN{1687-5907}
\href{https://doi.org/10.1155/2012/835246}{doi:\nolinkurl{10.1155/2012/835246}}


\bibitem[Spall(1998)]%
        {spall1998peer}
\bibfield{author}{\bibinfo{person}{Sharon Spall}.} \bibinfo{year}{1998}\natexlab{}.
\newblock \showarticletitle{Peer debriefing in qualitative research: Emerging operational models}.
\newblock \bibinfo{journal}{\emph{Qualitative inquiry}} \bibinfo{volume}{4}, \bibinfo{number}{2} (\bibinfo{year}{1998}), \bibinfo{pages}{280--292}.
\newblock


\bibitem[Stevenson(1883)]%
        {treasure}
\bibfield{author}{\bibinfo{person}{Robert~Louis Stevenson}.} \bibinfo{year}{1883}\natexlab{}.
\newblock \bibinfo{booktitle}{\emph{Treasure Island}}.
\newblock \bibinfo{publisher}{Cassell \& Company}, \bibinfo{address}{London}.
\newblock


\bibitem[Su et~al\mbox{.}(2010)]%
        {Su_Rosenzweig_Goel_DeLara_Truong_2010}
\bibfield{author}{\bibinfo{person}{Jing Su}, \bibinfo{person}{Alyssa Rosenzweig}, \bibinfo{person}{Ashvin Goel}, \bibinfo{person}{Eyal De~Lara}, {and} \bibinfo{person}{Khai~N. Truong}.} \bibinfo{year}{2010}\natexlab{}.
\newblock \showarticletitle{Timbremap: enabling the visually-impaired to use maps on touch-enabled devices}. In \bibinfo{booktitle}{\emph{Proceedings of the 12th international conference on Human computer interaction with mobile devices and services}}. \bibinfo{publisher}{ACM}, \bibinfo{address}{Lisbon Portugal}, \bibinfo{pages}{17–26}.
\newblock
\showISBNx{978-1-60558-835-3}
\href{https://doi.org/10.1145/1851600.1851606}{doi:\nolinkurl{10.1145/1851600.1851606}}


\bibitem[Sweller et~al\mbox{.}(1998)]%
        {swellerCognitiveArchitectureInstructional1998}
\bibfield{author}{\bibinfo{person}{John Sweller}, \bibinfo{person}{Jeroen J.~G. van Merrienboer}, {and} \bibinfo{person}{Fred G. W.~C. Paas}.} \bibinfo{year}{1998}\natexlab{}.
\newblock \showarticletitle{Cognitive {Architecture} and {Instructional} {Design}}.
\newblock \bibinfo{journal}{\emph{Educational Psychology Review}} \bibinfo{volume}{10}, \bibinfo{number}{3} (\bibinfo{date}{Sep.} \bibinfo{year}{1998}), \bibinfo{pages}{251--296}.
\newblock
\showISSN{1573-336X}
\href{https://doi.org/10.1023/A:1022193728205}{doi:\nolinkurl{10.1023/A:1022193728205}}


\bibitem[Taylor et~al\mbox{.}(2016)]%
        {Taylor_Dey_Siewiorek_Smailagic_2016}
\bibfield{author}{\bibinfo{person}{Brandon Taylor}, \bibinfo{person}{Anind Dey}, \bibinfo{person}{Dan Siewiorek}, {and} \bibinfo{person}{Asim Smailagic}.} \bibinfo{year}{2016}\natexlab{}.
\newblock \showarticletitle{Customizable 3D Printed Tactile Maps as Interactive Overlays}. In \bibinfo{booktitle}{\emph{Proceedings of the 18th International ACM SIGACCESS Conference on Computers and Accessibility}}. \bibinfo{publisher}{ACM}, \bibinfo{address}{Reno Nevada USA}, \bibinfo{pages}{71–79}.
\newblock
\showISBNx{978-1-4503-4124-0}
\href{https://doi.org/10.1145/2982142.2982167}{doi:\nolinkurl{10.1145/2982142.2982167}}


\bibitem[Tran et~al\mbox{.}(2024)]%
        {Tran_Bach_Tan_Kamioka_Kanamaru_2024}
\bibfield{author}{\bibinfo{person}{Chanh~Minh Tran}, \bibinfo{person}{Nguyen~Gia Bach}, \bibinfo{person}{Phan~Xuan Tan}, \bibinfo{person}{Eiji Kamioka}, {and} \bibinfo{person}{Manami Kanamaru}.} \bibinfo{year}{2024}\natexlab{}.
\newblock \showarticletitle{Enabling Self-Practice of Digital Audio–Tactile Maps for Visually Impaired People by Large Language Models}.
\newblock \bibinfo{journal}{\emph{Electronics}} \bibinfo{volume}{13}, \bibinfo{number}{12} (\bibinfo{date}{Jan.} \bibinfo{year}{2024}), \bibinfo{pages}{2395}.
\newblock
\showISSN{2079-9292}
\href{https://doi.org/10.3390/electronics13122395}{doi:\nolinkurl{10.3390/electronics13122395}}


\bibitem[Tsoupas(2025)]%
        {Tsoupas}
\bibfield{author}{\bibinfo{person}{Ioannis Tsoupas}.} \bibinfo{year}{2025}\natexlab{}.
\newblock \emph{\bibinfo{title}{Wayfinding with the Use of Tactile Maps: Egocentric and Allocentric Representations in Navigation}}.
\newblock \bibinfo{thesistype}{Master's\ thesis}. \bibinfo{school}{Utrecht University}.
\newblock


\bibitem[van~den Akker(1999)]%
        {vandenakkerPrinciplesMethodsDevelopment1999}
\bibfield{author}{\bibinfo{person}{Jan van~den Akker}.} \bibinfo{year}{1999}\natexlab{}.
\newblock \showarticletitle{Principles and {Methods} of {Development} {Research}}.
\newblock In \bibinfo{booktitle}{\emph{Design {Approaches} and {Tools} in {Education} and {Training}}}, \bibfield{editor}{\bibinfo{person}{Jan van~den Akker}, \bibinfo{person}{Robert~Maribe Branch}, \bibinfo{person}{Kent Gustafson}, \bibinfo{person}{Nienke Nieveen}, {and} \bibinfo{person}{Tjeerd Plomp}} (Eds.). \bibinfo{publisher}{Springer Netherlands}, \bibinfo{address}{Dordrecht}, \bibinfo{pages}{1--14}.
\newblock
\showISBNx{978-94-011-4255-7}
\href{https://doi.org/10.1007/978-94-011-4255-7_1}{doi:\nolinkurl{10.1007/978-94-011-4255-7_1}}


\bibitem[Walker et~al\mbox{.}(2013)]%
        {Walker_Lindsay_Nance_Nakano_Palladino_Dingler_Jeon_2013}
\bibfield{author}{\bibinfo{person}{Bruce~N. Walker}, \bibinfo{person}{Jeffrey Lindsay}, \bibinfo{person}{Amanda Nance}, \bibinfo{person}{Yoko Nakano}, \bibinfo{person}{Dianne~K. Palladino}, \bibinfo{person}{Tilman Dingler}, {and} \bibinfo{person}{Myounghoon Jeon}.} \bibinfo{year}{2013}\natexlab{}.
\newblock \showarticletitle{Spearcons (speech-based earcons) improve navigation performance in advanced auditory menus}.
\newblock \bibinfo{journal}{\emph{Human Factors}} \bibinfo{volume}{55}, \bibinfo{number}{1} (\bibinfo{date}{Feb.} \bibinfo{year}{2013}), \bibinfo{pages}{157–182}.
\newblock
\showISSN{0018-7208}
\href{https://doi.org/10.1177/0018720812450587}{doi:\nolinkurl{10.1177/0018720812450587}}


\bibitem[Wen et~al\mbox{.}(2014)]%
        {Wen_Ishikawa_Sato_2014}
\bibfield{author}{\bibinfo{person}{Wen Wen}, \bibinfo{person}{Toru Ishikawa}, {and} \bibinfo{person}{Takao Sato}.} \bibinfo{year}{2014}\natexlab{}.
\newblock \showarticletitle{Instruction of verbal and spatial strategies for the learning about large-scale spaces}.
\newblock \bibinfo{journal}{\emph{Learning and Individual Differences}}  \bibinfo{volume}{35} (\bibinfo{year}{2014}), \bibinfo{pages}{15–21}.
\newblock
\showISSN{1041-6080}
\href{https://doi.org/10.1016/j.lindif.2014.06.005}{doi:\nolinkurl{10.1016/j.lindif.2014.06.005}}


\bibitem[Wu and Balakrishnan(2003)]%
        {wubalakrishnangestures}
\bibfield{author}{\bibinfo{person}{Mike Wu} {and} \bibinfo{person}{Ravin Balakrishnan}.} \bibinfo{year}{2003}\natexlab{}.
\newblock \showarticletitle{Multi-finger and whole hand gestural interaction techniques for multi-user tabletop displays}. In \bibinfo{booktitle}{\emph{Proceedings of the 16th Annual ACM Symposium on User Interface Software and Technology}} (Vancouver, Canada) \emph{(\bibinfo{series}{UIST '03})}. \bibinfo{publisher}{Association for Computing Machinery}, \bibinfo{address}{New York, NY, USA}, \bibinfo{pages}{193–202}.
\newblock
\showISBNx{1581136366}
\href{https://doi.org/10.1145/964696.964718}{doi:\nolinkurl{10.1145/964696.964718}}


\bibitem[Yong et~al\mbox{.}(2026)]%
        {Yong_etal}
\bibfield{author}{\bibinfo{person}{Quinton Yong}, \bibinfo{person}{Miguel Nacenta}, {and} \bibinfo{person}{Anthony Estey}.} \bibinfo{year}{2026}\natexlab{}.
\newblock \showarticletitle{Characterization and Effects of CS2 Learning with GenAI, Visualization, and Human Support}. In \bibinfo{booktitle}{\emph{Proceedings of the 2026 ACM Conference on International Computing Education Research Vol. 1}} \emph{(\bibinfo{series}{ICER '26})}. \bibinfo{publisher}{Association for Computing Machinery}, \bibinfo{address}{New York, NY, USA}, \bibinfo{pages}{389–406}.
\newblock
\showISBNx{9798400722035}
\href{https://doi.org/10.1145/3765964.3811663}{doi:\nolinkurl{10.1145/3765964.3811663}}


\bibitem[Zeng et~al\mbox{.}(2015)]%
        {Zeng_Miao_Weber_2015}
\bibfield{author}{\bibinfo{person}{Limin Zeng}, \bibinfo{person}{Mei Miao}, {and} \bibinfo{person}{Gerhard Weber}.} \bibinfo{year}{2015}\natexlab{}.
\newblock \showarticletitle{Interactive Audio-haptic Map Explorer on a Tactile Display}.
\newblock \bibinfo{journal}{\emph{Interacting with Computers}} \bibinfo{volume}{27}, \bibinfo{number}{4} (\bibinfo{date}{July} \bibinfo{year}{2015}), \bibinfo{pages}{413–429}.
\newblock
\showISSN{0953-5438}
\href{https://doi.org/10.1093/iwc/iwu006}{doi:\nolinkurl{10.1093/iwc/iwu006}}


\bibitem[Zeng and Weber(2010)]%
        {Zeng_Weber_2010}
\bibfield{author}{\bibinfo{person}{Limin Zeng} {and} \bibinfo{person}{Gerhard Weber}.} \bibinfo{year}{2010}\natexlab{}.
\newblock \showarticletitle{Audio-Haptic Browser for a Geographical Information System}. In \bibinfo{booktitle}{\emph{Computers Helping People with Special Needs}} \emph{(\bibinfo{series}{Lecture Notes in Computer Science})}, \bibfield{editor}{\bibinfo{person}{Klaus Miesenberger}, \bibinfo{person}{Joachim Klaus}, \bibinfo{person}{Wolfgang Zagler}, {and} \bibinfo{person}{Arthur Karshmer}} (Eds.). \bibinfo{publisher}{Springer}, \bibinfo{address}{Berlin, Heidelberg}, \bibinfo{pages}{466–473}.
\newblock
\showISBNx{978-3-642-14100-3}
\href{https://doi.org/10.1007/978-3-642-14100-3_70}{doi:\nolinkurl{10.1007/978-3-642-14100-3_70}}


\bibitem[Zeng and Weber(2011)]%
        {Zeng_Weber_2011}
\bibfield{author}{\bibinfo{person}{Limin Zeng} {and} \bibinfo{person}{Gerhard Weber}.} \bibinfo{year}{2011}\natexlab{}.
\newblock \showarticletitle{Accessible Maps for the Visually Impaired}. In \bibinfo{booktitle}{\emph{CEUR Workshop Proceedings}}, Vol.~\bibinfo{volume}{792}.
\newblock


\bibitem[Zhao et~al\mbox{.}(2008)]%
        {Zhao_Plaisant_Shneiderman_Lazar_2008}
\bibfield{author}{\bibinfo{person}{Haixia Zhao}, \bibinfo{person}{Catherine Plaisant}, \bibinfo{person}{Ben Shneiderman}, {and} \bibinfo{person}{Jonathan Lazar}.} \bibinfo{year}{2008}\natexlab{}.
\newblock \showarticletitle{Data Sonification for Users with Visual Impairment: A Case Study with Georeferenced Data}.
\newblock \bibinfo{journal}{\emph{ACM Transactions on Computer-Human Interaction}} \bibinfo{volume}{15}, \bibinfo{number}{1} (\bibinfo{date}{May} \bibinfo{year}{2008}), \bibinfo{pages}{4:1--4:28}.
\newblock
\showISSN{1073-0516}
\href{https://doi.org/10.1145/1352782.1352786}{doi:\nolinkurl{10.1145/1352782.1352786}}


\bibitem[Zhao et~al\mbox{.}(2026a)]%
        {zhao_transform}
\bibfield{author}{\bibinfo{person}{Yichun Zhao}, \bibinfo{person}{Miguel A.~Nacenta}, \bibinfo{person}{Mahadeo A.~Sukhai}, {and} \bibinfo{person}{Sowmya Somanath}.} \bibinfo{year}{2026}\natexlab{a}.
\newblock \showarticletitle{Accessibility-Driven Information Transformations in Mixed-Visual Ability Work Teams}. In \bibinfo{booktitle}{\emph{Proceedings of the 2026 CHI Conference on Human Factors in Computing Systems}} \emph{(\bibinfo{series}{CHI '26})}. \bibinfo{publisher}{Association for Computing Machinery}, \bibinfo{address}{New York, NY, USA}, Article \bibinfo{articleno}{155}, \bibinfo{numpages}{14}~pages.
\newblock
\showISBNx{9798400722783}
\href{https://doi.org/10.1145/3772318.3790872}{doi:\nolinkurl{10.1145/3772318.3790872}}


\bibitem[Zhao et~al\mbox{.}(2024)]%
        {TADA}
\bibfield{author}{\bibinfo{person}{Yichun Zhao}, \bibinfo{person}{Miguel~A Nacenta}, \bibinfo{person}{Mahadeo~A. Sukhai}, {and} \bibinfo{person}{Sowmya Somanath}.} \bibinfo{year}{2024}\natexlab{}.
\newblock \showarticletitle{TADA: Making Node-link Diagrams Accessible to Blind and Low-Vision People}. In \bibinfo{booktitle}{\emph{Proceedings of the 2024 CHI Conference on Human Factors in Computing Systems}} (Honolulu, HI, USA) \emph{(\bibinfo{series}{CHI '24})}. \bibinfo{publisher}{Association for Computing Machinery}, \bibinfo{address}{New York, NY, USA}, Article \bibinfo{articleno}{45}, \bibinfo{numpages}{20}~pages.
\newblock
\showISBNx{9798400703300}
\href{https://doi.org/10.1145/3613904.3642222}{doi:\nolinkurl{10.1145/3613904.3642222}}


\bibitem[Zhao et~al\mbox{.}(2026b)]%
        {zhao_rep}
\bibfield{author}{\bibinfo{person}{Yichun Zhao}, \bibinfo{person}{Miguel~A. Nacenta}, \bibinfo{person}{Mahadeo~A. Sukhai}, {and} \bibinfo{person}{Sowmya Somanath}.} \bibinfo{year}{2026}\natexlab{b}.
\newblock \showarticletitle{"If We Had the Information That We Need to Interpret the World Around Us, We Wouldn't Be Disabled:" Barriers and Opportunities in Information Work among Blind and Sighted Colleagues}. In \bibinfo{booktitle}{\emph{Proceedings of the 5th Annual Symposium on Human-Computer Interaction for Work}} \emph{(\bibinfo{series}{CHIWORK '26})}. \bibinfo{publisher}{Association for Computing Machinery}, \bibinfo{address}{New York, NY, USA}, Article \bibinfo{articleno}{12}, \bibinfo{numpages}{15}~pages.
\newblock
\showISBNx{9798400724299}
\href{https://doi.org/10.1145/3808045.3808061}{doi:\nolinkurl{10.1145/3808045.3808061}}


\end{thebibliography}

\appendix

\section{Technical Details}
\label{app:tech}

MapFlâneur is a web browser-based touch and audio digital map implemented as a TypeScript single-page application using Vite, developed with GitHub Copilot. Maps are rendered with MapLibre GL JS, using OpenStreetMap(OSM)-derived geographic data in GeoJSON format. 
It is designed for various touchscreen interaction inputs. Audio output is implemented through Tone.js and the Web Audio API for non-speech sounds, and the Web Speech API for speech output. The system also includes AI-supported contextual description through the Google GenAI SDK (using Gemini 3.1 Flash Lite), with Google Search grounding used when available to enrich descriptions.  

The system can load prepared local GeoJSON files. It can also query several Overpass API endpoints for arbitrary locations to retrieve geographical features. Location data contains names, categories, coordinates, descriptions, address information, OSM identifiers, accessibility metadata, curated OSM tags, and interaction state. The system loads locations from OpenStreetMap and sends a compact candidate list to Gemini. Gemini is prompted to pick up to eight main POIs and an optional starting point for walk-around mode. For streets, it loads LineString road features, indexes normalized street names, calculates intersections using spatial partitioning, merges nearby intersection points, and derives incoming and outgoing bearings. It also calculates turn classifications such as straight, left, right, sharp turns, and U-turns. Once the data is processed, it is cached in memory and persisted to IndexedDB.

\subsection{Technical Challenges}
\label{app:techChallenges}

OpenStreetMap data can be difficult to manage. A place may be mapped as a point or an area, roads may be split into differently tagged line segments, and an address or street name may not match the corresponding road data exactly. Street segments do not necessarily form a connected route by default. MapFlâneur implements several geometric and name-based processing steps. For places, it tries to match the address to a named street, including fuzzy name matching, and then projects them onto the closest point of a suitable street segment. When a name match is unavailable, it falls back to geometric snapping. The original POI coordinates are retained separately from the adjusted snapped coordinates, so the system can use both. 
Additionally, it also calculates intersections using spatial partitioning, and derives turn options between the streets at those intersections. 
These measures make data handling more resilient.

An LLM asked to describe a street’s surroundings or atmosphere may infer details that are not present in the mapped data. MapFlâneur deals with this in four ways. 
First, prompts are engineered to be task-specific with few shot examples to define both content priorities and output format (such as sentence counts, item caps, clear and balanced phrasing, or restrictions against inventing unprovided waypoints). 
Second, it uses Google Search grounding when generating a streetscape preview, to supplement map context with information about the location. 
Third, it attaches an image of the rendered map and asks the model to check statements about landmark distribution and street layout against that image. 
Finally, the responses are restricted to JSON schemas followed by Zod parsing and additional checks; for example, validating selected landmark coordinate plausibility. This catches malformed or structurally invalid output. 
Together, these are intended to constrain generated descriptions and reduce unsupported statements.

\section{Walkthrough Scenario}
\label{app:walkthrough}

As a complement of the description in Section~\ref{sec:systemdesign}, we present the features of the system in the context of a user walkthrough scenario by a fictional person so that the reader can connect the intention and needs of the user with a plausible succession of commands and their corresponding system feedback. The same walkthrough is portrayed in the video figure in supplementary material. To facilitate reference and highlight the main elements of the system we use \textbf{boldface} to highlight feature names or key elements of the interface, \textsc{smallcaps} for gestures carried out by the user, and \textit{italics} to mark the verbal output of the system. References to features and gestures are consistent with \autoref{tab:birdseye-mode} and \autoref{tab:walkaround-mode}. The displays of \autoref{fig:threescreens} are also consistent with this scenario.

\vspace{8pt}
Alex is a blind user who plans to visit Edinburgh for the first time and wants to explore the map of central Edinburgh before the trip so that the streets and landmarks will not feel completely unfamiliar when they arrive.

\paragraph{Allocentric Overview and Inspection}
Alex begins with a \gesture{triple tap} to \feature{Prompt} \mapflaneur and says, \voice{``I want to learn about the famous attractions in Edinburgh.''} \mapflaneur opens in \feature{Bird's-eye mode} (most similar to a regular flat map representation---left screen in \autoref{fig:threescreens}), presenting a north-up overview of central Edinburgh, and provides a spatial overview in a female voice: \voice{``Bird's-eye mode. Up is north. The area features dense, historic footways and steps with a predominant east-west alignment, containing five main POIs scattered across the map. Central Edinburgh is organized around the valley of Princes Street Gardens. Waverley station is to the north-east, and the Edinburgh Castle is towards the south-west. ''} This can be replayed anytime via a \gesture{double tap} to \feature{Contextualize} the current map view. 
Curious about where these points of interest (POIs) sit in relation to one another, Alex performs a \gesture{single-finger sweep} to \feature{Explore} across the map.  Approaching a \feature{POI} such as the National Gallery or Edinburgh Castle triggers a continuous proximity tone that begins softly, becomes louder and swells as the finger moves closer, and resolves into a short bright pop directly on top of the POI, contrasting with a lower hum on \feature{streets}. 

Interested in cathedrals, Alex rests one finger on St Giles' Cathedral and taps with another (a \textsc{split tap}) to \textbf{Investigate}. The first tap identifies the venue: \textit{``POI: St Giles' Cathedral. A historic church on the Royal Mile and one of the major landmarks of Edinburgh's Old Town.''} A second \textsc{split tap} provides its spatial alignment: \textit{``On High Street, east-west bound.''}

\paragraph{Anchored Transition to Stree-Level Exploration}
Alex has now a general understanding of POIs and want to virtually walk from Edinburgh Waverley to Edinburgh Castle to understand what it is like to actually navigate the city. 
Alex holds one finger on Edinburgh Waverley as the intended starting point, and executes a \gesture{two-finger spread} to \feature{Switch} the system into \feature{Walk-around mode} (right screen in \autoref{fig:threescreens}). 
The system snaps Alex from the held landmark onto the nearest walkable \feature{street} (If Alex had not held a start point, the system would choose a default origin, such as a major transportation hub or central landmark). 
The voice changes to a \voice{male voice}, signaling the mode switch, announcing: \textit{``Walk-around mode. On Market Street, facing west, with Edinburgh Waverley located just to your right (north). St Giles' Cathedral is 180m ahead-left (southwest), offering a historic landmark destination. The Writers' Museum is 290m ahead (southwest), a great choice for cultural exploration.''}

Before moving, Alex wants to know whether the direction ahead is worth taking. Alex performs a \gesture{two-finger flick up} to \feature{Preview ahead}. The system does not move Alex; it scans the \feature{street segment} ahead until the next decision point. It plays a short sequence of \feature{beacons of places} lying ahead, then says: \voice{``Preview ahead, west, on Market Street. Travelling west along this narrow, moderately busy historic street, you will pass a vibrant mix of pubs, galleries, and hospitality spots nestled between mid-rise stone buildings.''}

Satisfied, Alex performs a \gesture{single-finger hold} to \feature{Walk}. While the finger remains down, the system moves Alex forward along Market Street. A low synthetic sound of steps begins, alternating between two subtle pitches to indicate left and right steps. As Alex passes nearby \feature{places}, the system plays distinct beacons; for example, cafe is a dining ding, gallery is a culture chime, and shop sounds like a cash register. 

Alex hears a culture chime and wants to know what it was. They lift their finger to stop walking and perform a \gesture{single tap} to \feature{Investigate}. The system retrieves the most relevant recently encountered \feature{place} and says: \voice{``Fruitmarket is a free public gallery that showcases contemporary art from both Scottish and international artists. It serves as an accessible cultural space dedicated to providing inspiration and engagement for all audiences.''} Alex then keeps tapping to continue to \feature{Investigate}, stepping through the places they just passed one item at a time.

\paragraph{Intersection Decision-Making and Local Scanning}
Continuing west, Alex approaches an \feature{intersection}. The system pauses Alex's movement for them to stop at intersection, and announces: \voice{``At Market Street intersection. Four ways to choose: right onto The Mound, turn-around onto Market Street, left onto North Bank Street, straight on Mound Place. Currently facing south towards Mound Place.''} 
Alex wants to compare the options before committing. They perform a \gesture{two-finger flick right} to \feature{Preview to the right}. The system says: \voice{``Preview right, northwest, onto The Mound. This steep, busy, and vibrant thoroughfare features mid-rise neoclassical architecture and wide sidewalks, bustling with a mix of pedestrians and city traffic as you approach the prestigious National Gallery.''} Alex then performs a \gesture{two-finger flick left} to \feature{Preview to the left}. The system says: \voice{``Preview left, southeast, onto North Bank Street. This narrow, historic street offers a vibrant mix of gardens, museums, and local shops nestled among mid-rise stone buildings, featuring sidewalks that guide pedestrians through a lively urban scene with moderate traffic.''} 

Choosing the historic corridor to explore the shops before the castle, 
Alex executes a \gesture{single-finger flick left} to \feature{Turn left}. The system rotates the walk-around view and confirms: \voice{``Left, southwest, onto North Bank Street.''} Alex then resumes walking with another \gesture{single-finger hold}. 

As Alex later reaches Lawnmarket, they want more than immediate spatial information. Alex performs a \gesture{double tap} to \feature{Contextualize} the current location with adaptive broader context. The system first gives spatial orientation: \voice{``You are on Lawnmarket, heading west toward Castlehill. St Giles' Cathedral is behind you to the east. Turn around (east) to revisit the Writers' Museum and the historic Old Town; or continue to Edinburgh Castle, ahead to the west''} and then adds non-spatial grounding: \voice{``That is the iconic fortress dominating the city skyline. You are moving toward the historic heart of the Royal Mile with shops and heavy pedestrian activity.''} 

Before continuing, Alex also wants to understand what exactly surrounds them. They conduct a \gesture{two-finger rotation} like a dial to \feature{Directional scan}. The system announces: \voice{``Directional scan.''} As the virtual gaze sweeps around Alex, the system plays \feature{beacons of places} in the dial direction of nearby places and their names. Alex can lift the second finger and perform a \gesture{single tap} to \feature{Investigate} any of the places. 

Alex continues west along Castlehill using another \gesture{single-finger hold} to \feature{Walk}. When Alex reaches Edinburgh Castle, its associated beacon and the announced name confirm arrival.

\paragraph{Path Review}
Having reached the castle, Alex wants to review the route as a whole. They do a \gesture{two-finger pinch} to return to \feature{Bird's-eye mode}. During the transition, the system creates a path from the \feature{walked path}, encountered \feature{places}, \feature{turns}, and final \feature{destination}. The voice returns to the \voice{female voice} and says: \voice{``Bird's-eye mode. Path summary: from Edinburgh Waverley, west along Market Street, then southwest toward Lawnmarket and Castlehill, ending near Edinburgh Castle.''}

Alex places one finger on the route and performs a \gesture{single-finger follow} to \feature{Explore walked path} (middle screen in \autoref{fig:threescreens}). As Alex follows the traced \feature{path}, the system plays a continuous triangle-wave fuzz tone whose pitch rises from the \feature{start} near Edinburgh Waverley toward the \feature{end} near Edinburgh Castle. Along the trace, the system speaks concise descriptions for the \feature{start}, \feature{turns}, \feature{overlapping segments}, and \feature{end of path}. Previously investigated places from the walk, such as the National Gallery, St Giles' Cathedral, and Edinburgh Castle, remain available as remembered landmarks rather than anonymous points and their beacons are replayed.

\section{Study Procedure Details} 
\label{app:study}

Here we provide additional details about the user study procedure. 

\subsection{Preamble Interview Questions (15 minutes)}

\begin{itemize}
    \item What tools or resources do you rely on when building an understanding of a new area? 
    \item When you’re trying to learn an area (openly), what information is most important (e.g., landmarks, distances, transit stops, building entrances)? 
    \item What information is often missing that leaves you unsure or hesitant, so that if you had it it would be helpful? 
    \item Is it important to build an understanding / model of the space you are trying to explore? How do you do it? 
\end{itemize}

\subsection{Tutorial Blocks (25-35 minutes)} 

Each block followed a standardized structure: 1) learning about system mappings (gesture-to-audio/verbal feedback), 2) guided hands-on practices with researcher, and 3) independent exercises.

\begin{enumerate}
    \item Block 1: Initial Bird-Eye Mode. 
    \begin{enumerate}
        \item Exercise 1.1: Discover main POIs, and learn more about the Court Hall. 
        \item Exercise 1.2: Describe the general city layout and density. 
    \end{enumerate}

    \item Block 2: Perspective Transition. 
    \begin{enumerate}
        \item Exercise 2: Teleport to the historic gate at the map edge into walk-around mode, contexualize your new location, and confirm new heading. 
    \end{enumerate}

    \item Block 3: Walk-Around Mode. 
    \begin{enumerate}
        \item Exercise 3.1: Perform a preview ahead.
        \item Exercise 3.2: Walk a corridor and stop at the first dining establishment upon hearing its beacon. 
    \end{enumerate}

    \item Block 4: Intersection Navigation. 
    \begin{enumerate}
        \item Exercise 4: At an intersection, preview all cross-street options, identify the street containing a specific landmark (e.g., local butcher), turn to it, and verify.
    \end{enumerate}

    \item Block 5: Path Retracing. 
    \begin{enumerate}
        \item Exercise 5: Trace the route from start to end. Use split-tap to be guided back if off-path. 
    \end{enumerate}

\end{enumerate}

\subsection{Free Exploration (20-25 minutes)}

There are four maps for participants to select one (which has to be unfamiliar to them): 
\begin{itemize}
    \item Calgary (Downtown), Canada: Structured cardinal grid layout.
    \item Chinatown, Singapore: Organic street network that is not strictly a grid.
    \item Mount Gambier, Australia: Linear layout centering around a railway line and sinkhole garden.
    \item St Andrews, UK: Historic coastal town layout.
\end{itemize}

\subsection{Debrief Interview Questions (30-40 minutes)} 

\begin{itemize}
    \item Describe what you have found from the neighbourhood you just explored. (e.g., arrangement, what places there are) 
    \item Did you feel you were able to build a mental model of the area during exploration? 
    \item During your exploration, what kind of goals did you find yourself wanting to do or not to do? 
    \item What parts of the system did you find most useful for getting a structured understanding of the overall space? 
    \item Did switching views help clarify things that one view alone couldn't? Or was it confusing? 
    \item How did you experience the audio descriptions while interacting with the system? Did the flow of information feel well-organized, or did it feel crowded at times?
    \item Were the gestures and controls beneficial in helping you explore? How or how not? 
    \item Reflecting on your exploration experience, would you prefer more flexibility in deciding where to go next, or would you have preferred more structured guidance on where to go?
    \item Imagine using this system to prepare yourself before travelling to a real city area. Do you see yourself using it as part of your travel prep? If so, which specific features would be most useful for that purpose?
    \item What extra value do you feel this system provides compared to the map tools or methods you currently use in your daily life?
    \item In general, which parts of the system did you like? And why? Which did you not like? What would you change?

\end{itemize}


\end{document}